\documentclass[aps,prd,10pt,superscriptaddress,onecolumn,notitlepage,nofootinbib]{revtex4-2}
\pdfoutput=1
\usepackage{aas_macros}
\usepackage[normalem]{ulem}
\usepackage[utf8]{inputenc}
\usepackage[english]{babel}
\usepackage{amsmath}
\usepackage{amsfonts}
\usepackage{amssymb}
\usepackage{listings}
\usepackage{lipsum}
\usepackage{multirow}
\usepackage{datetime}
\usepackage{graphicx}
\usepackage{mathtools}
\usepackage{mathrsfs}
\usepackage{dcolumn}
\usepackage{comment}
\usepackage{physics}
\usepackage{orcidlink}
\usepackage{bbold}

\usepackage{longtable}

\usepackage{color}
\usepackage{xcolor}

\usepackage{hyperref}
\hypersetup{
    colorlinks=true,
    pdfborder = {0 0 0.5 [3 3]},
    anchorcolor=black,
    citecolor=blue,
    linktoc=page,
    linkcolor=red,
	urlcolor=blue
}
\definecolor{darkgreen}{rgb}{0,0.5,0}

\newcommand{\vect}[1]{\boldsymbol{\mathbf{#1}}}

\newcommand{\dpm}{\mu}
\newcommand{\vlos}{v_{\rm los}}
\newcommand{\taumin}{\tau_{\rm min}}
\newcommand{\taumax}{\tau_{\rm max}}

\newcommand{\tausr}{\tau_{\rm SR}}
\newcommand{\taugw}{\tau_{\rm GW}}

\newcommand{\CERN}{Theoretical Physics Department, CERN, 1211 Geneva 23, Switzerland}

\newcommand{\UW}{Physics Department, University of Washington, Seattle, Washington 98195-1560, USA}

\usepackage{enumitem}
\setlist{nosep,leftmargin=1.5em}
\usepackage{float}

\begin{document}

\title{Constraints on dark photons from continuous wave superradiance searches}

\author{Masha Baryakhtar\,\orcidlink{0000-0002-7631-2604}}\email[]{mbaryakh@uw.edu}\affiliation{\UW}
\author{Ella Henry\,\orcidlink{0009-0007-2579-6382}}\email[]{ech43@uw.edu}\affiliation{\UW}
\author{Cristina Mondino\,\orcidlink{0000-0002-8058-4055}}\email[]{cristina.mondino@cern.ch}\affiliation{\CERN}

\date{\today}

\begin{abstract}
Continuous, quasi-monochromatic gravitational waves provide a direct probe of ultralight bosons through black hole superradiance. Vector clouds around Galactic stellar-mass black holes produce loud, robust, and individually resolvable signals already within the sensitivity of current interferometers. We compute the effects of the cloud's own gravity and find that, unlike for scalars, it leaves the fastest-growing vector cloud unaffected and shortens, but does not eliminate, the signal from the next, slower-growing cloud. We develop a semi-analytical framework to predict the joint strain and frequency distribution of resolvable signals from the first two superradiant levels, accounting for the effects of self-gravity and kinetic mixing on the cloud evolution. Translating the strain upper limits from existing LIGO-Virgo-KAGRA searches into constraints on fundamental boson parameters is hindered by black hole population uncertainties, but we find that signals from vector clouds remain observable even for pessimistic population assumptions. Applying our pipeline to existing searches, we exclude nearly a decade of vector masses around $10^{-13}\,\mathrm{eV}$ for kinetic mixing smaller than $10^{-8}$, extending up to $4\times10^{-7}$ for a subset of masses, assuming $10^8$ Galactic black holes with flat spins up to 0.1 and power-law masses up to $20\, M_\odot$. Continuous wave searches thus provide an independent test of the constraints on ultralight bosons derived from black hole spin measurements. Our pipeline is publicly available to facilitate interpretation of future searches and reassessment of the results with improved understanding of the Galactic black hole population.

\end{abstract}

\maketitle
\tableofcontents

\section{Introduction}
\label{sec:intro}

Ultralight bosonic fields---including axions~\cite{Peccei:1977hh, Weinberg:1977ma, Wilczek:1977pj}, scalars, and spin-1 vectors~\cite{Okun:1982xi, Holdom:1985ag}---often arise as signatures of high-scale new physics~\cite{Svrcek:2006yi, Arvanitaki:2009fg, Damour:1994ya}; they can be remnants of extra dimensions~\cite{Arkani-Hamed:1998jmv} or mediators in hidden sectors~\cite{Abel:2008ai, Arvanitaki:2009hb, Goodsell:2009xc, Camara:2011jg}. These fields typically have minuscule interactions with the Standard Model, making them extremely difficult to produce and detect. However, the bosonic nature of these fields allows for enhanced processes, especially in extreme astrophysical systems. Black hole superradiance~\cite{Zeldovich:1971ffh, Misner:1972kx, Starobinskii:1973vzb, Damour:1976kh, Zouros:1979iw, Detweiler:1980uk} is one such process~\cite{Arvanitaki:2009fg, Arvanitaki:2010sy}: the occupation number of a cloud of bosons around a rotating black hole grows exponentially when the boson's Compton wavelength is of the order of the black hole horizon size, extracting the energy and angular momentum of the black hole and reaching occupation numbers of order $10^{77}$ particles for stellar-mass black holes~\cite{Arvanitaki:2010sy, East:2017ovw, East:2018glu}. These huge occupation numbers in turn can give rise to observable effects, including black hole spin-down~\cite{Arvanitaki:2010sy, Arvanitaki:2014wva, Baryakhtar:2017ngi, Aswathi:2025nxa, LIGOScientific:2026hex, Ning:2026ebu, Hoof:2024quk}, gravitational wave (GW) emission~\cite{Arvanitaki:2010sy, Yoshino:2013ofa, Arvanitaki:2014wva}, and effects on binary inspirals~\cite{Baumann:2018vus, Zhang:2018kib, Baumann:2019ztm, Baumann:2021fkf} and tidal disruption events~\cite{Du:2022trq}; see Ref.~\cite{Brito:2015oca} for a review.

Dark vectors are interesting targets and can lead to rich dynamics at high occupation number. When the dark photon mass arises from a dark Higgs mechanism, high-density states can fragment into vortex strings~\cite{East:2022ppo, East:2022rsi}. This can disrupt superradiance clouds as well as dark photon dark matter, which collapses into a cosmic string network in minimal production scenarios unless the dark sector is non-minimal or very weakly coupled~\cite{East:2022rsi, Cyncynates:2023zwj, Cyncynates:2024yxm}. It is crucial then to search for new ultralight particles, and especially vectors, in the purely gravitational regime and independently of a cosmological abundance. Black hole superradiance, which relies purely on gravity and requires no initial abundance, is therefore a leading probe of new vector bosons.

From the other direction, vector bosons are a particularly exciting target for black hole superradiance searches: they have shorter growth times, louder gravitational wave signals, and more robust bound states than scalars~\cite{Pani:2012vp, East:2017mrj, Baryakhtar:2017ngi, Siemonsen:2019ebd}. Massive spin-2 fields can grow even faster~\cite{Brito:2013wya, Brito:2020lup, Dias:2023ynv}, but it is difficult to obtain a controlled, isolated bound state~\cite{Brito:2020lup, East:2023nsk, May:2025arz}. The faster growth of vector clouds also makes them feasible to simulate in the time domain including fully nonlinear evolution through growth, saturation, and GW emission~\cite{East:2017ovw, East:2017mrj, East:2018glu}, enabling relativistic waveform models~\cite{Siemonsen:2019ebd, Siemonsen:2022yyf, May:2024npn}.

The faster growth of vector clouds has a simple origin~\cite{Baryakhtar:2017ngi}. In the non-relativistic regime, when the gravitational coupling $\alpha \equiv GM\mu\ll1$ (with $\mu$ the boson mass, $M$ the black hole mass and $G$ Newton's constant), bosons form hydrogen-atom type states with non-zero angular momentum around the black hole, characterized by quantum numbers $n\ell j m$, where $n$ denotes the principal quantum number, $\ell$ the orbital angular momentum, $j$ the total angular momentum, and $m$ the azimuthal quantum number. The $e$-folding growth (or decay) rate for scalar and vector clouds scales as~\cite{Baryakhtar:2017ngi, Baumann:2019eav}
\begin{equation}
\label{eq:Gamma_SR_scaling}
    \Gamma_{\rm SR}^{n\ell jm} \propto(m\Omega_{\rm BH} - \omega_{n\ell jm})\,\alpha^{2\ell+2j+5},
\end{equation}
where $\Omega_{\rm BH}$ is the angular velocity of the black hole horizon and $\omega_{n\ell jm}\simeq\mu$ is the frequency of the level. A level grows when the superradiance condition $m\Omega_{\rm BH} > \omega_{n\ell jm}$ is satisfied, and decays back into the black hole otherwise. The superradiance rate is directly set by the absorption of the field onto the horizon, which at leading order depends both on the amplitude of the boson's wavefunction at the origin (set by orbital angular momentum $\ell$, as in the $r^\ell$ scaling of the hydrogen orbitals) and the absorption rate of a bosonic field onto a rotating black hole, set by the black hole conservation laws that depend only on total angular momentum $j$~\cite{Page:1976df, Page:1976ki, Endlich:2016jgc, Baryakhtar:2017ngi}. Since superradiance requires non-zero total angular momentum to proceed, vector bosons can have states with lower orbital angular momentum than scalars: the fastest-growing level for scalars is $2111$ (more commonly written as $211$, dropping the redundant $j=\ell$) with rate $\Gamma\propto \mu \alpha^8$, while for vectors it is $1011$ with leading-order rate $\Gamma\propto \mu \alpha^6$.\footnote{For $\alpha\ll1$, $\Omega_{\rm BH}\propto \mu/\alpha$.}

The fact that the growth---or decay---rate of a state depends on the combination of angular momenta $j+\ell \geq 1$ for a spin-1 field also makes this fastest-growing level more robust to perturbations. For example, a companion in a binary system can introduce an additional external gravitational potential, leading to level mixing~\cite{Arvanitaki:2014wva, Baumann:2018vus, Baumann:2019ztm}. If the growing level on which observations are relying mixes with a faster-decaying level, superradiant growth can be slowed down or shut off completely. However, for a vector field, this does not occur since there is no faster-decaying level: the growing level and the fastest-decaying level carry the same suppression, $\Gamma\propto \mu\,\alpha^6$ [compared to $\mu\,\alpha^8$ and $\mu\,\alpha^5$ for the fastest-growing and fastest-decaying ($m=0$) scalar levels, respectively]. The fast growth and robustness of the lowest-lying level make black hole spin measurements for vectors particularly powerful~\cite{Baryakhtar:2017ngi, Aswathi:2025nxa, LIGOScientific:2025brd, LIGOScientific:2026hex}.

Furthermore, the existence of an $s$-type $\ell=0$ orbital for vectors leads to louder gravitational wave signals. The bulk of the cloud is non-relativistic (even without the hydrogenic approximation, the typical velocity is of order $\alpha/n<1/2$ due to the superradiance condition). Thus the emission of relativistic gravitational wave radiation is suppressed by the small support of the stress-energy tensor of the cloud at momenta of order the particle mass $k\sim \mu$. This results in a gravitational wave power which scales as 
\begin{equation}
\label{eq:P_GW_scaling}
    P_{\rm ann}^{\rm GW} \propto \frac{\alpha^{4\ell+10}}{G} \frac{M_c^2}{M^2},
\end{equation}
where $M_c$ is the mass of the cloud and $\ell$ is the orbital angular momentum of the annihilating level~\cite{Baryakhtar:2017ngi, Siemonsen:2019ebd}. The $\ell=0$ vector level therefore radiates with $P^{\rm GW}_{\rm ann}\propto\alpha^{10}$, compared to $\alpha^{14}$ for the $\ell=1$ scalar level. This makes vectors a prime target for gravitational wave searches: follow-up searches after mergers can reach farther distances~\cite{Arvanitaki:2016qwi, Baryakhtar:2017ngi, Siemonsen:2019ebd, Jones:2024fpg}, with LIGO-Virgo-KAGRA (LVK) searches recently constraining parameter space for the first time~\cite{LIGOScientific:2026hex}; stochastic~\cite{Tsukada:2020lgt} and continuous wave searches are sensitive to smaller values of $\alpha$, allowing us to reach populations of lower-spinning black holes. These searches can cross-check black hole spin constraints, as they have completely independent systematics~\cite{Aswathi:2025nxa, LIGOScientific:2025brd, LIGOScientific:2026hex,Reynolds:2020jwt, Zdziarski:2025ozs}, may extend sensitivity to higher boson masses, and would provide a clean signal in case of a detection.

Finally, it was pointed out recently~\cite{Foster:2026nuz, Boskovic:2026boh} that the gravity of the cloud can itself provide a perturbation analogous to self-interactions~\cite{Baryakhtar:2020gao}, causing mixing between levels, growth of higher levels, and scalar wave emission due to gravity alone. For scalars, this effect can severely suppress continuous gravitational wave signals at late times, as the power is dominantly lost to scalar instead of gravitational waves~\cite{Foster:2026nuz, Boskovic:2026boh, Zhong:2026hci}, while leaving spin-down constraints from the lowest level essentially unchanged; constraints relying on higher levels may be modified~\cite{Foster:2026nuz, Boskovic:2026boh}. For vectors, however, we show that the dominant 1011 level is unaffected by self-gravity, while the signals from the next level, 2122, fall faster with time but are not eliminated. Vectors therefore remain a clean target for continuous wave searches.

Continuous wave searches have largely focused on scalars to date~\cite{Arvanitaki:2014wva, Arvanitaki:2016qwi, Brito:2017wnc, Brito:2017zvb, Isi:2018pzk, DAntonio:2018sff, Palomba:2019vxe, Sun:2019mqb, Zhu:2020tht, LIGOScientific:2021rnv, Collaviti:2024mvh, Tsukada:2018mbp}. For vector bosons, continuous wave searches have so far been limited to directed searches targeting merger remnants~\cite{Jones:2024fpg, LIGOScientific:2025csr, LIGOScientific:2026hex}, the black hole in Cygnus X-1~\cite{Jones:2023fzz, LIGOScientific:2025csr}, and searches targeting pulsar-like candidates for luminous, kinetically mixed dark photon clouds~\cite{Mirasola:2025car}, with projections for future searches and detectors given in Ref.~\cite{Blas:2026jza}. The stochastic gravitational wave background from vector clouds around extragalactic black holes has also been searched for in LIGO data~\cite{Tsukada:2020lgt}. No all-sky continuous wave search has been interpreted in terms of vector superradiance in the Galactic black hole population. This is the focus of this paper.

In this work, we carry out the first study of continuous GW signals from vector superradiance clouds around the Galactic black hole population, and use existing all-sky searches on LVK O3 and O4a data~\cite{Steltner:2023cfk, McGloughlin:2025eso, KAGRA:2022dwb, LIGOScientific:2026plm} to constrain vector boson parameters. Our efficient and flexible semi-analytical framework allows us to easily scan over boson parameters and test a variety of black hole population models. We also provide a public repository \href{https://github.com/crimondino/SRCWsignals}{\texttt{SRCWsignals}}, allowing any continuous wave search to map its results onto dark photon parameter space. 

The structure of this paper is as follows. We first set notation and compute the rates of self-gravity-mediated transitions between vector superradiance levels in the Newtonian approximation (Sec.~\ref{sec:auger_vector}). We find that these transitions are too slow to affect the fastest-growing $1011$ level, while they cause the second level, $2122$, to be depleted by self-gravity transitions on timescales parametrically similar to its GW emission timescale. After reviewing the signal model and the existing continuous wave searches (Secs.~\ref{sec:CWsuperrad} and~\ref{sec:CWtemplates}), we describe our pipeline, which evolves superradiance clouds around a synthetic population of Galactic black holes and predicts the distribution of continuous wave strains and frequencies today, including the contributions of both the $m=1$ and $m=2$ levels (Secs.~\ref{subsec:BHpopulation} and~\ref{subsec:strain_and_freq_dist}). Comparing the expected number of signals to the strain upper limits of all-sky searches on LVK data, we derive constraints on the vector boson mass, extend them to kinetically mixed vectors with finite coupling, and discuss their dependence on the assumed black hole population and their complementarity with black hole spin measurements (Sec.~\ref{sec:results}). We conclude in Sec.~\ref{sec:conclusions}. The appendices provide details on the calculation of the self-gravity transition rates (App.~\ref{app:auger_rates}), the resulting time evolution (App.~\ref{app:time-evolution}), the GW waveforms (App.~\ref{app:higher_multipoles}), the merging black hole populations used (App.~\ref{app:BBH_mergers}), and the effect of varying black hole parameters (App.~\ref{app:bhpop_comp}).

We use natural units, $\hbar=c=1$, with Newton's constant $G=M_{\rm Pl}^{-2}$.

\section{The weak self-gravity effect in vector superradiance}
\label{sec:auger_vector}

In the minimal gravitational picture of black hole superradiance, the evolution goes as follows. The black hole forms, either from collapse or a merger. In the Newtonian limit, the bosons occupy hydrogenic bound states, with three spin-polarization components for vectors~\cite{Rosa:2011my, Baryakhtar:2017ngi}. The fastest-growing level $a\equiv n\ell jm$ that satisfies the superradiance condition, $m\Omega_{\rm BH} > \omega_{n\ell jm}$, starts to grow from quantum fluctuations,
\begin{equation}
\label{eq:Ndot_SR}
    \dot{N}_a \supset \Gamma_{\rm SR}^{a} (N_a+1),
\end{equation}
at a rate of~\cite{Baryakhtar:2017ngi, Baumann:2019eav}\footnote{This rate was first computed for vectors in the slow-rotation limit~\cite{Pani:2012vp, Pani:2012bp} and numerically in the relativistic regime~\cite{East:2017mrj}.}
\begin{equation}
\label{eq:Gamma_SR_vector_nljm}
    \Gamma_{\rm SR}^{n\ell j m} \simeq 4 \tilde r_+  C_{n\ell j}\, g_{j m}(\chi, \alpha, \omega)\, (m \Omega_{\rm BH} - \omega_{n \ell j m})\, \alpha^{2\ell + 2j + 5},
\end{equation}
where $\chi = J/(GM^2)$ is the dimensionless black hole spin, $\Omega_{\rm BH} = \chi/(2 \tilde r_+ GM)$ with $\tilde r_+ = 1+\sqrt{1-\chi^2}$ the outer horizon radius in units of $GM$, and the coefficients $C_{n\ell j}$ and $g_{jm}$ are given in Eq.~\eqref{eq:instability_rate}. The fastest-growing $m=1$ and $m=2$ vector levels, 1011 and 2122, grow at
\begin{equation}
\label{eq:Gamma_SR_1011_2122}
    \Gamma_{\rm SR}^{1011} \simeq 4\chi\,\mu\alpha^6\,, \qquad \Gamma_{\rm SR}^{2122} \simeq 10^{-2}\,\chi(1+3\chi^2)\,\mu\alpha^{10}\,.
\end{equation}
The level saturates after $\ln N^s \approx 170$--$180$ e-folds, once the black hole spin drops to $\chi_f \simeq 4\alpha/m$ and the level reaches the maximum occupation number set by the angular momentum extracted from the black hole~\cite{Arvanitaki:2009fg, Arvanitaki:2010sy, East:2017ovw},
\begin{equation}
\label{eq:N_sat_intro}
    N^s \simeq \frac{G M^2 \Delta\chi}{m} \approx  10^{77}\, \frac{1}{m}\left(\frac{M}{10\,M_\odot}\right)^2 \left(\frac{\Delta\chi}{0.1}\right),
\end{equation}
where $\Delta\chi$ is the change in black hole spin. The energy density in the cloud sources gravitational waves through boson annihilation, which dominates the evolution on longer timescales, depleting the cloud on a typical timescale of~\cite{Siemonsen:2022yyf}
\begin{equation}
\label{eq:tau_GW_intro}
    \taugw = \frac{1}{2\Gamma^{\rm GW} N^s} \simeq \frac{m\, GM}{2\, c_{\rm gw}\, \alpha^{4\ell+11}\, \Delta\chi} \approx 0.1\,{\rm yr} \left(\frac{M}{10\,M_\odot}\right) \left(\frac{0.1}{\alpha}\right)^{11} \left(\frac{0.1}{\Delta\chi}\right) \quad \text{(vector 1011)},
\end{equation}
where $\Gamma^{\rm GW}$ is the annihilation rate and $c_{\rm gw}$ a level-dependent coefficient. At yet longer times, the level with the next-highest angular momentum begins to grow significantly, further spinning down the black hole, and the sequence continues until the relevant timescales become longer than the age of the black hole.

In the presence of additional interactions, more complex dynamics can take place. For example, additional emission channels can open up, decreasing the total amount of power going into gravitational waves, or even preventing the efficient spin-down of the black hole. This can happen if scalar self-interactions cause scalar wave emission to infinity~\cite{Baryakhtar:2020gao} (see also Refs.~\cite{Witte:2024drg, Cannizzaro:2026qgf}), or if kinetic mixing of a dark photon with the Standard Model photon accelerates electrons in the black hole's environment, producing a charged plasma that emits large amounts of electromagnetic radiation~\cite{Siemonsen:2022ivj}. This can produce exciting new signals~\cite{Baryakhtar:2020gao, Gavilan-Martin:2026zzw, Siemonsen:2022ivj, Mirasola:2025car} while limiting the search power of gravitational wave searches alone.

Even in the absence of such particle interactions, gravity itself can lead to additional dynamics. As pointed out in Refs.~\cite{Foster:2026nuz, Boskovic:2026boh}, self-gravity of the cloud mixes the levels of a superradiance cloud (also referred to as the gravitational Auger effect~\cite{Foster:2026nuz}): mediated by the cloud's own gravitational potential, two bosons scatter into a different bound level and a driven wave that is either absorbed by the black hole or escapes to infinity. In Ref.~\cite{Baryakhtar:2020gao}, the weakly self-interacting regime in which the minimal gravitational picture described above holds was delineated by two comparisons: first, whether the self-interaction rate of populating the next level from the first one is fast enough for this to occur within the black hole lifetime, and second, whether the second level is populated before the first is depleted by GWs. Self-gravity means that scalar clouds are never in this regime~\cite{Foster:2026nuz, Boskovic:2026boh}. This is the case because, even though the gravitational effects are mediated by a scale $M_{\rm Pl}$ much larger than the axion decay constant $f_a$, the clouds are fluffy---extended over a radius $a_0 \equiv 1/(\alpha\mu) \gg 1/\mu$---and non-relativistic, and therefore the low-momentum exchange of massless gravitons can dominate over the contact interaction of a quartic $\lambda\phi^4/4!$, with $\lambda \sim \mu^2/f_a^2$. Parametrically, comparing the self-gravity and quartic potential energies per particle in a cloud of $N$ particles,
\begin{equation}
\label{eq:SG_vs_quartic}
    \frac{V_{\rm SG}}{V_{\lambda}} \sim \frac{G\mu^2 N/a_0}{N/(f_a^2 a_0^3)} = \left(\frac{f_a}{\alpha M_{\rm Pl}}\right)^2,
\end{equation}
so that gravity dominates for $f_a \gtrsim \alpha M_{\rm Pl}$; a careful comparison of the transition rates gives $f_a \gtrsim 6\times 10^{16}\,{\rm GeV}$ $\times\,(\alpha/0.1)$ for the first superradiant level~\cite{Foster:2026nuz, Boskovic:2026boh}.
Gravitational self-interaction places scalars in the moderate self-interaction regime, where the cloud achieves its maximum allowed occupation number but is depleted predominantly by scalar waves rather than gravitational waves.

However, this conclusion does not apply to vectors, for two reasons. First, the self-gravity transitions that deplete the lowest level are suppressed by a larger angular momentum barrier at the origin: there is no driven wave with both orbital and total angular momentum equal to zero (Sec.~\ref{subsec:selection_rules}), so that the leading self-gravity absorption processes for vectors are suppressed by two additional powers of $\alpha$ relative to the scalar:
\begin{equation}
\label{eq:auger_intro_scaling}
    \Gamma_{211\times 211}^{322\times {\rm BH}} \propto \frac{\alpha^7\mu}{(GM^2)^2} \quad \text{(scalar)}, \qquad \qquad \Gamma_{1011\times 1011}^{2122\times {\rm BH}} \propto \frac{\alpha^9\mu}{(GM^2)^2} \quad \text{(vector)}.
\end{equation}
Second, the power emitted in gravitational waves is larger than for a scalar state with the same total angular momentum, since the $j=1$ vector level has $\ell=0$ [cf.\ Eq.~\eqref{eq:P_GW_scaling}],
\begin{equation}
\label{eq:GW_intro_scaling}
    \Gamma^{\rm GW}_{211\times 211} \propto \frac{\alpha^{14}\mu}{GM^2} \quad \text{(scalar)}, \qquad \qquad \Gamma^{\rm GW}_{1011\times 1011} \propto \frac{\alpha^{10}\mu}{GM^2} \quad \text{(vector)}.
\end{equation}
Both of these are due to the additional spin degree of freedom for vectors, which decouples the total and orbital angular momentum. As a result, the time needed for self-gravity to populate the next level exceeds the GW depletion time of the 1011 level by a factor $\approx 5\times 10^4\,(\alpha/0.1)(0.5/\Delta\chi)$ (Sec.~\ref{subsec:rates_and_evolution}), and the dominant vector level is depleted by GWs well before self-gravity can affect it. Note that the self-gravity rates in Eq.~\eqref{eq:auger_intro_scaling} enter the single-particle time evolution equations with one more power of the total boson number $N\lesssim N^s \sim \mathcal{O}(GM^2)$ than the gravitational wave rates, so the processes in Eqs.~\eqref{eq:auger_intro_scaling} and~\eqref{eq:GW_intro_scaling} can compete with one another, as we will see in Sec.~\ref{subsec:rates_and_evolution}.

In this section, we compute the rates of self-gravity mixing for vector clouds and their effect on the cloud evolution. We first derive the selection rules for self-gravity transitions between spin-1 levels and compute the leading absorption and emission rates (Sec.~\ref{subsec:selection_rules}). We then solve for the coupled evolution of the levels including GW emission (Sec.~\ref{subsec:rates_and_evolution}): the 1011 level is unaffected by self-gravity, while the 2122 level equilibrates with 3233 and is depleted by self-gravity transitions on a timescale parametrically similar to its GW emission timescale. We discuss vector bosons with kinetic mixing in Sec.~\ref{sec:kinetic_mixing}, and comment on higher levels and open questions in Sec.~\ref{subsec:higher_levels}.

\subsection{Spin-1 self-gravity: selection rules and rates}
\label{subsec:selection_rules}

We consider a vector cloud with a populated level $a\equiv n_a\ell_a j_a m_a$; particles from this level and (potentially the same) populated level $b\equiv n_b\ell_b j_b m_b$ scatter into another bound state level $b'\equiv n_{b'}\ell_{b'} j_{b'}m_{b'}$ and a non-relativistic driven state $X$ through the cloud's own gravitational interactions. This driven state can be a bound state which is absorbed into the black hole or a free one which is emitted to infinity. In this subsection we consider the quantum numbers of the initial state and the potential to derive the selection rules for the final bound and driven wave states and compute the resulting rates.

For a vector field $A^{\mu}$ satisfying the Proca equations on a Kerr background, its non-relativistic expansion is $A^\nu = \nobreak (2\mu)^{-1/2} \left[ \psi^\nu(t, \vect{r}) e^{-i\mu t} + \rm c.c. \right]$, with $\nabla_\nu A^\nu = 0$. At leading order in $\alpha$, each spatial component of the vector field obeys a Schrödinger equation with $H_0=-\nabla^2/(2\mu)-\alpha/r$.\footnote{The Lorenz condition fixes $\psi^0 \simeq -(i/\mu)\nabla\cdot\boldsymbol\Psi$, which is suppressed by $\mathcal{O}(\alpha)$ relative to the spatial components.} The cloud's self-gravity adds a 
small time-dependent correction $V(t,\mathbf r)$ to $H_0$, which allows for mixing between the eigenstates of the unperturbed Hamiltonian~\cite{Baryakhtar:2020gao, Foster:2026nuz, Boskovic:2026boh}. These eigenstates are of the form
\begin{equation}
  \label{eq:levels}
  \vect{v}_{n \ell jm}(\vect{r}) =  R_{n \ell}(r) \vect{Y}_{\ell, j m}(\theta, \phi ),
  \qquad
  \mathbf Y_{\ell,jm}=\sum_{m_s}\langle1,m_s;\ell,m-m_s|j,m\rangle\,\boldsymbol\xi^{m_s}\,Y_{\ell,m-m_s},
\end{equation}
with hydrogenic $R_{n\ell}$, vector spherical harmonics $\mathbf Y_{\ell,jm}$ and constant spherical basis polarization vectors
$\boldsymbol\xi^{\pm1} = \mp(\hat{\mathbf x}\pm i\hat{\mathbf y})/\sqrt2$ and
$\boldsymbol\xi^0=\hat{\mathbf z}$, and $|\ell-1|\le j\le\ell+1$. Each level $n\ell jm$
oscillates with angular frequency $\omega_{n\ell jm}\simeq\mu\,[1-\alpha^2/(2n^2)]$; with the rest-mass oscillation $e^{-i\mu t}$ factored out, the non-relativistic field $\boldsymbol\Psi \equiv (\psi^x,\psi^y,\psi^z)$ oscillates at $E_{n\ell jm} \equiv \omega_{n\ell jm}-\mu \simeq -\mu\alpha^2/(2n^2)$. The full solution for the cloud is a superposition of bound states,
\begin{equation}
\label{eq:cloud_superposition}
    \vect{\Psi}(t, \vect{r}) = \sum_{n\ell j m} c_{n\ell j m} e^{-iE_{n\ell jm}t} \vect{v}_{n \ell j m}(\vect{r}) \ ,
\end{equation}
where the hydrogenic wavefunctions are unit-normalized, $\int d^3r\, |\mathbf{v}_{n\ell jm}|^2 = 1$, so that $|c_{n\ell jm}|^2 = N_{n\ell jm}$ is the occupation number of the level. The self-gravity potential energy of the cloud is~\cite{Foster:2026nuz, Boskovic:2026boh}
\begin{equation}
  V(t,\mathbf r)=\mu\left[\Phi_{\rm SG}(t,\mathbf r)-\mathbf r\cdot\nabla\Phi_{\rm SG}(t,0)\right],
  \qquad
  \nabla^2\Phi_{\rm SG}=4\pi G\mu\,\boldsymbol\Psi^\dagger\!\cdot\boldsymbol\Psi,
  \label{eq:VSG_main}
\end{equation}
where the second term in $V$ accounts for the recoil of the black hole, which falls in the cloud's field~\cite{Foster:2026nuz, Boskovic:2026boh, Baumann:2018vus}, and the self-gravity potential $\Phi_{\rm SG}$ is sourced by the cloud's non-relativistic energy density. 

We first determine which transitions are allowed. Two properties of $V$ fix which transitions occur. The first property is that the potential energy $V$ oscillates in time. The cloud is a superposition of levels [Eq.~\eqref{eq:cloud_superposition}], and the density that sources $V$ [given in the Poisson equation in Eq.~\eqref{eq:VSG_main}] is quadratic in the fields:
\begin{equation}
\label{eq:cloud_density}
 \mu  \vect{\Psi^\dagger} \cdot \vect{\Psi} =  \mu \sum_{b,b'}c_bc_{b'}^* \vect{v}_{b'}^\dagger\vect{v}_{b}e^{-i(E_b-E_{b'})t}.
\end{equation}
The diagonal terms $b=b'$ are the static densities of the individual levels and shift their energies~\cite{Baryakhtar:2017ngi, Baryakhtar:2020gao, May:2024npn}. On the other hand, a cross-term $b\neq b'$ oscillates or `beats' at a frequency $E_b-E_{b'} = \omega_b-\omega_{b'}$. When the beat between $b$ and $b'$ acts on an occupied level $a$, the product
$V\boldsymbol\Psi$ contains a term proportional to $c_a c_b c_{b'}^*$~\cite{Foster:2026nuz, Boskovic:2026boh}. This
term acts as a source that drives a mode $X$ with energy 
\begin{equation}
E_x = E_a + E_b-E_{b'}.
  \label{eq:auger_process}
\end{equation}
The driven mode escapes to infinity if $E_x>0$ and is bound to the black hole if $E_x<0$. For $a\neq b$, processes with $a\leftrightarrow b$ drive the same mode, given the invariance of the frequency in Eq.~\eqref{eq:auger_process}, and need to be added coherently. 

The second property that fixes the allowed transitions is that the perturbing potential $V$ is a scalar quantity. It therefore
conserves the spin projection $m_s$ of $\boldsymbol\Psi$, so that the driven state $X$ inherits the spin polarization of
the level $a$ from which it is scattered.
Expanding $V$ in spherical harmonics, we find that the beat between $b$ and $b'$ contains only multipoles $LM$ such that
\begin{equation}
  \ell_b+\ell_{b'}+L\ \text{even},\qquad M=m_b-m_{b'},\qquad
  |\ell_b-\ell_{b'}|\le L\le\ell_b+\ell_{b'},\qquad |j_b-j_{b'}|\le L\le j_b+j_{b'} .
  \label{eq:sel_beat}
\end{equation}
 For the detailed derivation of these selection rules and a comparison to the scalar superradiance case, see App.~\ref{app:auger_rates}. Some examples of allowed potential multipoles are listed in the third column of Tab.~\ref{tab:auger_vector_selection_rules} for different combinations of the first few vector bound states. 

We are now equipped to determine the allowed driven states $X$. The Hamiltonian for the driven state includes the Newtonian $1/r$ potential as well as the self-gravity potential, which we treat as a perturbation. In sourcing the driven state $X$, the beat multipole $Y_{LM}$ multiplies the initial state $\vect{v}_a$, as can be seen explicitly from the Schrödinger equation, expanded to leading order in the perturbation~\cite{Foster:2026nuz, Boskovic:2026boh},
\begin{equation}
\label{eq:inhomogeneous_X}
    (E_x - H_0) X(\vect{r}) = S^{b'b}_a(\vect{r}) + (1-\delta_{ab})S^{b'a}_b(\vect{r}),
\end{equation}
where the source term is ${S^{b'b}_a(\vect{r}) = V^{b' b}(\vect{r}) \vect{v}_a(\vect{r})}$, and $V^{b' b}(\vect{r})$ is the spatial part of the potential energy beat, including the black hole recoil term (see App.~\ref{subsec:SGpot_selection_rules}). Projecting the source onto the angular part of the driven mode $\mathbf Y_{\ell_x,j_xm_x}$ gives the channels allowed for $X$:
\begin{equation}
  \ell_a+L+\ell_x\ \text{even},\qquad
  |\ell_a-L|\le\ell_x\le \ell_a+L,\qquad
  |j_a-L|\le j_x\le j_a+L,\qquad
  m_x=m_a+M .
  \label{eq:sel_X}
\end{equation}
Here, the quantum numbers for the $b$ and $b'$ source states enter in determining the allowed values of $L$ and $M$ via the selection rules of Eq.~\eqref{eq:sel_beat}. The detailed derivation of these rules is in App.~\ref{app:auger_rates}. The open channels for the driven state $X$ are shown in the fourth column of Tab.~\ref{tab:auger_vector_selection_rules}. Dropping the condition on $j$, these reduce to the scalar conditions~\cite{Baryakhtar:2020gao}.
 
\begin{table}[t]
\centering\small\setlength{\tabcolsep}{4pt}
\begin{tabular}{|c|c|c|c|c|}
\hline
Initial $a$ & Beat $b\times b'^*$ & $\text{Potential} \ (L,M)$ & $X$ channels $(\ell_x,j_x,m_x)$ & $E_x/(\mu\alpha^2)$\\
\hline
$1011$ & $1011\times 2122^*$ & $(1,-1)$ & $\mathbf{(1,0,0)},\ (1,1,0),\ (1,2,0)$ & $-7/8$\\
$1011$ & $1011\times3233^*$ & $(2,-2)$ & $\mathbf{(2,1,-1)},\ (2,2,-1),\ (2,3,-1)$ & $-17/18$\\
$2122$ & $2122\times1011^*$ & $(1,+1)$ & $(2,3,3)$ & $+1/4$\\
$2122$ & $2122\times3233^*$ & $(1,-1),\ (3,-1)$ & $\mathbf{(0,1,1)},\ (2,1,1),\ (2,2,1),$ & $-7/36$\\
       &                    &                  & $(2,3,1),\ (4,3,1),\ (4,4,1),\ (4,5,1)$ & \\
\hline
\end{tabular}
\caption{Allowed potential multipoles $LM$ [see Eq.~\eqref{eq:sel_beat}] sourced by a density beat of states $b, b'$ that, given an incoming bound state $a$, drive an outgoing state $X$ [see Eq.~\eqref{eq:sel_X}], which either escapes the system if $E_x > 0$, or is absorbed at the black hole horizon if $E_x < 0$ (and $m_x \Omega_{\rm BH} < \omega_x$).  Bold entries for absorption processes denote the channel with the most efficient $\alpha$-scaling [see Eqs.~\eqref{eq:absorption_rate_all} and~\eqref{eq:absorption_rate_generic}] for each ordered combination of $a,b,b'$. We list the processes for the lowest vector superradiance levels here; transitions involving some of the higher levels are listed in Tab.~\ref{tab:auger_rates}.}
\label{tab:auger_vector_selection_rules}
\end{table}

Having established the selection rules for the driven mode $X$, the rates for self-gravity-mediated transitions are computed in two steps~\cite{Baryakhtar:2020gao, Witte:2024drg, Foster:2026nuz, Boskovic:2026boh}. First, the profile of the driven wave is found by solving the radial part of Eq.~\eqref{eq:inhomogeneous_X}. Second, the rates are computed from the energy flux either at large distances from the black hole, for emission, or through the black hole outer horizon, for absorption. The calculation is presented in detail in App.~\ref{app:auger_rates} for a generic process that scatters a state $a$ on a density beat $b\times b'$ to drive $X$, which we denote as $a + b \rightarrow b' + X$, with corresponding rate $\Gamma_{a \times b}^{b' \times X}$.\footnote{We use $\Gamma$ to refer to the rate stripped of its dependence on the occupation number of incoming and outgoing states; we restore the scaling with occupation number in the time evolution Eq.~\eqref{eq:Ndot_2levels}.} The rate in the case of emission, denoted with $X=\infty$, is (see App.~\ref{app:auger_emission}) 
\begin{equation}
\label{eq:emission_rate_generic}
    \Gamma_{a\times b}^{b' \times \infty} \simeq c_{\rm em}\, \frac{\mu \alpha^4}{(GM^2)^2},
\end{equation}
where $c_{\rm em}$ is a process-specific numerical coefficient that depends on the radial overlap between the source and the emitted wave; it is defined in App.~\ref{app:auger_emission}. For example, in the Newtonian approximation, for $2122{+}2122\to 1011{+}\infty$, $c_{\rm em} \simeq 3\times 10^{-3}$, while for $3233{+}3233\to 2122{+}\infty$, $c_{\rm em} \simeq 5.6 \times 10^{-3}$. 

\begin{figure}[t!]
    \centering
    \includegraphics[width=0.5\textwidth]{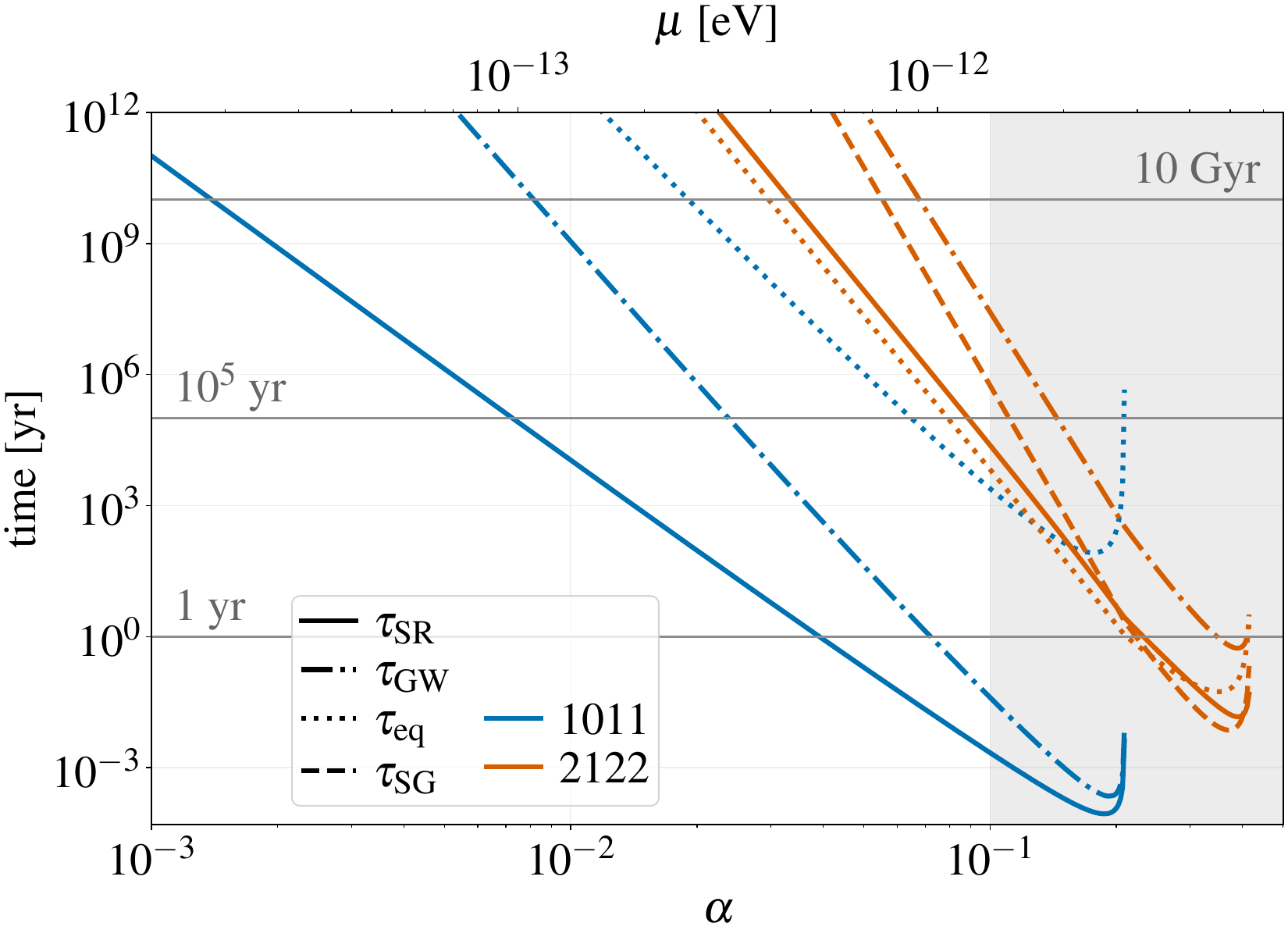}
    \caption{Characteristic timescales of the vector $1011$ and $2122$ levels as functions of the gravitational coupling $\alpha$ (the corresponding boson mass $\mu$ on the top x-axis), for a black hole with $M=10\,M_\odot$ and $\chi=0.7$; all scale approximately linearly with $M$. For each level, we show the time to reach superradiant saturation ($\tau_{\rm SR}$), the GW depletion time at saturation ($\tau_{\rm GW}$), the time from saturation to self-gravity equilibrium with the next level ($\tau_{\rm eq}$), and the depletion time due to self-gravity transitions during equilibrium ($\tau_{\rm SG}$), as defined in Sec.~\ref{subsec:rates_and_evolution}. For $1011\leftrightarrow2122$, $\tau_{\rm eq} \gg \tau_{\rm GW}$, so equilibrium is never reached and $\tau_{\rm SG}$ is not shown. The self-gravity timescales use non-relativistic rates, which could receive important corrections in the gray shaded region, $\alpha > 0.1$ (see Sec.~\ref{subsec:higher_levels}). The curves end at the largest $\alpha$ allowed by the superradiance condition. Horizontal lines mark an observing run ($1\,{\rm yr}$), the typical minimum lifetime of merging black holes ($10^5\,{\rm yr}$), and the maximum age of Galactic black holes ($10\,{\rm Gyr}$).}
    \label{fig:time_scales}
\end{figure}

Absorption at the black hole horizon is given by (see App.~\ref{app:auger_absorption})
\begin{equation}
\label{eq:absorption_rate_all}
    \Gamma_{a\times b}^{b' \times {\rm BH}} \simeq c_{\rm abs}\, \frac{\tilde r_+\,\mu\,\alpha^{2j_x+2\ell_x+7}}{(GM^2)^2}.
\end{equation}
Compared to the superradiance rate of a driven mode with the same angular quantum numbers, Eq.~\eqref{eq:Gamma_SR_scaling}, this absorption rate carries an extra factor $\alpha^2/(GM^2)^2$: the ratio of the self-gravity potential of a single boson to its gravitational binding energy $\sim\mu\alpha^2$ to the black hole, squared. In the evolution of the levels, the occupation numbers $N\lesssim GM^2\Delta\chi/m$ compensate the factor $1/(GM^2)^2$, but the $\alpha^2$ suppression remains since the cloud mass is set by the angular momentum extracted from the black hole. Therefore, the leading-order absorption process comes from a driven mode with the smallest accessible $\ell_x, j_x$ values: ($\ell_x, j_x$) = (0,1) and (1,0) (see Tab.~\ref{tab:auger_vector_selection_rules}). The rate is labeled with $X={\rm BH}$ and is 
\begin{equation}
\label{eq:absorption_rate_generic}
    \Gamma_{a\times b}^{b' \times {\rm BH}}\Big|_{\ell_x+j_x=1} \simeq c_{\rm abs}\, \frac{\tilde r_+\,\mu\,\alpha^{9}}{(GM^2)^2},
\end{equation}
where $c_{\rm abs}$ is a process-specific numerical coefficient defined in App.~\ref{app:auger_absorption}. Note that $c_{\rm abs}$ has a mild dependence on $\alpha$ and the black hole spin $\chi$. At $\alpha=0.1$, $c_{\rm abs} \simeq 5.3 \times 10^{-3}$ for the $1011{+}1011\to2122{+}\mathrm{BH}$ process and $c_{\rm abs} \simeq 3.5 \times 10^{-2}$ for the $2122{+}2122\to 3233{+}\mathrm{BH}$ process.\footnote{In both cases we took the black hole spin close to the value at saturation of the parent state for $\alpha=0.1$: $\chi=0.38$ for 1011 and $\chi=0.19$ for 2122. In Fig.~\ref{fig:time_scales} we use the full $\alpha$-dependent expression for $c_{\rm abs}$.}

The relevant timescales for the processes described so far are shown in Fig.~\ref{fig:time_scales} for the first two vector levels, 1011 and 2122. We compare the timescales for superradiance growth, GW emission, equilibration through self-gravity, and depletion. These quantities depend on the rates of the various processes, given above, as well as the cloud's level occupation number. Their exact definitions are given in the following subsection, which studies the potential effect of self-gravity transitions on the cloud evolution. We focus first on the two lowest vector superradiance levels, 1011 and 2122, which are the most interesting for the phenomenology of continuous GW signals presented in Sec.~\ref{sec:CWs}. For black holes that live long enough, higher levels could also be populated; their self-gravity mixing is discussed in Sec.~\ref{subsec:higher_levels}.

\subsection{Time evolution of the first two levels}
\label{subsec:rates_and_evolution}

In this subsection, we consider the time evolution of the first two vector superradiance levels, 1011 and 2122, which we also label by their azimuthal quantum number $m$, 1 and 2, for short. The evolution of 2122 is coupled by self-gravity processes to level 3233, here denoted as 3. After a spinning black hole is born, the lowest $m=1$ level can form quickly on a timescale
\begin{equation}
    \label{eq:tauSR1}
    \tau_{{\rm SR},1}
    \simeq \frac{\ln N_{1}^s}{\Gamma_{{\rm SR},1}}
    \simeq 14.6\,{\rm hr}
    \left(\frac{M}{10\,M_\odot}\right)
    \left(\frac{0.1}{\alpha}\right)^7
    \left(\frac{0.5}{\Delta\chi}\right)
    \left(\frac{\ln N_{1}^s}{180}\right),
\end{equation}
spinning down the black hole to $\chi_{f,1} \simeq 4\alpha$. After saturation, vector bosons start annihilating into GWs at a rate~\cite{Siemonsen:2022yyf}
\begin{equation}
\label{eq:Gamma_GW_1011}
    \Gamma_{1\times 1}^{\rm GW} \simeq c_{{\rm gw},1}\, \mu\, \alpha^{10}/(G M^2),
\end{equation}
at leading order in $\alpha$, with $c_{{\rm gw},1} \simeq 7.1\, (8.3)$ from the \texttt{SuperRad} relativistic (non-relativistic) model~\cite{Siemonsen:2022yyf, May:2024npn}.\footnote{The GW emission coefficient $c_{\rm gw}$ in the relativistic model depends on $\alpha$ and is evaluated here at $\alpha=0.1$, for reference. For the results in this section and the rest of the paper we use the \texttt{SuperRad} relativistic model~\cite{Siemonsen:2022yyf, May:2024npn}. For the self-gravity rates we use the Newtonian approximation and comment on the size of relativistic corrections in Sec.~\ref{subsec:higher_levels}.}

The decay into GWs potentially competes with self-gravity-mediated transitions that mix the $m=1$ level with the lowest $m=2$ one, while transitions into other levels are comparatively suppressed. For the lowest $m=1$ scalar state (211), it has been shown that self-gravity transitions with the $m=2$ level (322) indeed dominate over GW emission~\cite{Foster:2026nuz, Boskovic:2026boh}. The evolution of the two states' occupation numbers, $N_1$ and $N_2$, can be tracked with the system of coupled equations~\cite{Baryakhtar:2020gao, Foster:2026nuz, Boskovic:2026boh}
\begin{align}
\label{eq:Ndot_2levels}
    \dot{N}_1 & = - 2 \Gamma_{1\times 1}^{2\times {\rm BH}} N_1^2 (N_2 + 1) + \Gamma_{2\times 2}^{1\times \infty} N_2^2 (N_1 + 1) - 2\Gamma_{1\times 1}^{\rm GW} N_1^2 \nonumber \\
    \dot{N}_2 & = \Gamma_{1\times 1}^{2\times {\rm BH}} N_1^2 (N_2 + 1) - 2\Gamma_{2\times 2}^{1\times \infty} N_2^2 (N_1 + 1), 
\end{align}
with self-gravity transition rates given in Eqs.~\eqref{eq:emission_rate_generic} and~\eqref{eq:absorption_rate_generic}. The corresponding terms are $\propto N^3$, since self-gravity mixing involves three bosonic states. Annihilation into GWs, on the other hand, requires two incoming bosons and is therefore $\propto N^2$. The initial conditions for Eq.~\eqref{eq:Ndot_2levels} are saturation of the $m=1$ level and empty $m=2$ level, $N_1(t=0) = N_{1}^{s}$ and $N_2(t=0)=0$. The equations for the occupation numbers are accompanied by the evolution equation for the black hole mass, $\dot{M} = \mu\, \Gamma_{1\times 1}^{2\times {\rm BH}}N_1^2 (N_2 + 1)$. For an analogous two-level system involving levels $2$ and $3$, the absorbed mode has $m_x=1$, affecting also the black hole spin $ \dot{J} = \Gamma_{2\times 2}^{3\times {\rm BH}}N_2^2 (N_3 + 1)$. We neglect these changes in the analytical treatment presented here, which we also use to model the time evolution of 2122 for its contribution to the continuous wave ensemble signals of Sec.~\ref{subsec:strain_and_freq_dist}. We checked numerically that, for 2122, the fixed black hole mass and spin solution underpredicts the $N_2$ occupation number by at most $\sim 10\%$--$20\%$ in the relevant period of time.

Quantum fluctuations seed the exponential growth of $N_2$, with e-folding rate of $\Gamma_{1\times 1}^{2\times {\rm BH}} (N_{1}^{s})^2$. An equilibrium is potentially reached if the absorption and emission rates start to compensate each other, leading to $\dot{N}_2 = 0$. Assuming $N_1$ does not decrease significantly below $N_{1}^s$ due to GW emission, equilibrium is reached at
\begin{equation}
    N_2^{\rm eq}
    = N_1^s
      \frac{\Gamma_{1\times 1}^{2\times{\rm BH}}}
           {2\Gamma_{2\times 2}^{1\times\infty}}
    \simeq 1.7\,\alpha^5 N_{1}^s,
\end{equation}
on a timescale
\begin{align}
\label{eq:1_2_equilibrium}
    \tau_{\rm eq}^{1 \leftrightarrow 2}
    &\simeq
    \frac{\ln N_2^{\rm eq}}
         {\Gamma_{1\times 1}^{2\times{\rm BH}}(N_{1}^s)^2}
    \simeq 10^3\,{\rm yr}
    \left(\frac{M}{10\,M_\odot}\right)
    \left(\frac{0.1}{\alpha}\right)^{10}
    \left(\frac{0.5}{\Delta\chi}\right)^2
    \left(\frac{2}{\tilde r_+}\right)
    \left(\frac{\ln N_2^{\rm eq}}{168}\right).
\end{align}
However, in vector clouds, the $m=1$ level does not remain at saturation for long enough and instead decays into GWs on a much shorter timescale of 
\begin{align}
    \tau_{{\rm GW},1}
    &= \frac{1}{2\Gamma_{1\times1}^{\rm GW}N_{1}^s}
    \simeq 8\,{\rm days}
    \left(\frac{M}{10\,M_\odot}\right)
    \left(\frac{0.1}{\alpha}\right)^{11}
    \left(\frac{0.5}{\Delta\chi}\right)
    \left(\frac{7.1}{c_{{\rm gw},1}}\right) \ll \tau_{\rm eq}^{1\leftrightarrow 2}.
\end{align}
Therefore, self-gravity-mediated depletion of the fastest-growing vector superradiance level is never realized. In fact, $\tau_{\rm eq}^{1 \leftrightarrow 2} \sim \tau_{{\rm GW},1}$ is achieved only at $\alpha \sim 10^{-6}$, at the benchmark parameters used above; at such small $\alpha$ the superradiance growth time is much longer than the age of the Universe. The absorption and emission rates in the time evolution Eq.~\eqref{eq:Ndot_2levels} can be neglected, and we recover the power law~\cite{Arvanitaki:2014wva}
\begin{equation}
\label{eq:N1_GW_only}
    N_{1}(t) = \frac{N_{1}^s}{1+\frac{t}{\tau_{{\rm GW},1}}}.
\end{equation}

If the black hole lives long enough, the $m=2$ level can grow from superradiance on a timescale
\begin{align}
    \label{eq:tauSR2}
    \tau_{{\rm SR},2}
    &\simeq \frac{\ln N_{2}^s}{\Gamma_{{\rm SR},2}}
    \simeq 3.08\times10^4\,{\rm yr}
    \left(\frac{M}{10\,M_\odot}\right)
    \left(\frac{0.1}{\alpha}\right)^{11}
    \left(\frac{0.1}{\Delta\chi}\right)
    \left(\frac{\ln N_{2}^s}{180}\right)
\end{align}
and start mixing with the most efficient self-gravity partner at $m=3$. Level-2 upscattering into 3 can also start during its superradiance growth, but its backreaction is negligible: even accounting for the slowing of superradiant growth near saturation, level 3 undergoes only $\mathcal{O}(10)$ e-folds of growth by the time level 2 reaches its saturation occupation, well below the $\ln N_3^{\rm eq}\simeq167$ required to reach equilibrium~\cite{Baryakhtar:2020gao, Foster:2026nuz}. Therefore, we take into account self-gravity processes only after 2122 saturation.

The coupled evolution of 2 and 3 is described by a system of equations equivalent to Eq.~\eqref{eq:Ndot_2levels}, replacing $1 \rightarrow 2$ and $2 \rightarrow 3$. Equilibrium between the two is potentially achieved when the occupation number of the $m=3$ level reaches
\begin{equation}
   N_3^{\rm eq} = N_{2}^s
      \frac{\Gamma_{2\times 2}^{3\times{\rm BH}}}
           {2\Gamma_{3\times 3}^{2\times\infty}}
    \simeq 6.2\,\alpha^5 N_{2}^s.  
\end{equation}
In the small-$\alpha$ limit, the 3233 bosons therefore constitute only a small fraction of the cloud, $N_3^{\rm eq} \ll N_2^s$. Notice that this suppression is parametrically stronger than in the equilibrium phase between the 211 and 322 levels of a scalar cloud~\cite{Foster:2026nuz, Boskovic:2026boh}, where the analogous ratio of absorption to emission rates yields $N_{322}^{\rm eq} \simeq 12\, \alpha^3 N_{211}^s$. The fractional depletion of the 2122 level due to the population of the 3233 level during equilibration is thus parametrically smaller than in the scalar case. The timescale to reach equilibrium is
\begin{align}
\label{eq:2_3_equilibrium}
    \tau_{\rm eq}^{2\leftrightarrow 3} & \simeq \frac{1}{\Gamma_{2\times 2}^{3\times {\rm BH}} (N_{2}^{s})^2} \ln N_3^{\rm eq} \simeq 1.5\times 10^{4}\,{\rm yr}\ \left(\frac{M}{10\,M_\odot}\right)\left(\frac{0.1}{\alpha}\right)^{10}  \left(\frac{0.1}{\Delta \chi} \right)^2 \left(\frac{2}{\tilde r_+} \right) \left(\frac{\ln N_3^{\rm eq}}{167}\right).
\end{align}
In this case, $\tau_{\rm eq}^{2\leftrightarrow 3} \simeq 5.5\times 10^{-4}\tau_{{\rm GW},2}$, with $c_{{\rm gw},2} \simeq 5.71\times 10^{-4}$ from the \texttt{SuperRad} relativistic model at $\alpha=0.1$~\cite{Siemonsen:2022yyf, May:2024npn}. We now find that self-gravity equilibrium is reached well before the $m=2$ level depletes into GWs; this is the case because its orbital angular momentum $\ell=1$ makes it less efficient at GW emission [see Eq.~\eqref{eq:P_GW_scaling}].

However, for self-gravity effects to play a role in vector superradiance clouds, a black hole has to live longer than $(\tau_{{\rm SR},2} + \tau_{\rm eq}^{2 \leftrightarrow 3}) \simeq 4.6\times10^4\,{\rm yr}$, for the benchmark parameters used in this section. Targeted searches of merger events~\cite{Jones:2024fpg, LIGOScientific:2025csr, LIGOScientific:2026hex}, which look for signals right after the black hole is formed, are therefore never affected. On the other hand, Galactic black holes might have formed up to about 10 Gyr ago~\cite{Olejak:2019pln, Sweeney:2022fxx}; for a roughly constant formation rate and large retention fraction, the vast majority are much older than $10^5$ yr. To correctly predict the continuous wave signals emitted by these old systems, therefore, we need to properly account for the evolution of the $m=2$ level including self-gravity mixing.

After $2 \leftrightarrow 3$ equilibrium is established, we can simply track the evolution of $N_2$, taking $N_2, N_3 \gg 1$,
\begin{align}
\label{eq:Na_dot}
    \dot{N}_2 & = - \frac{3(\Gamma_{2\times 2}^{3\times {\rm BH}})^2}{4\Gamma_{3\times 3}^{2\times \infty}}N_2^3 - 2\Gamma_{2\times 2}^{\rm GW} N_2^2 \equiv - \frac{N_2^3}{\tau_{\rm SG} (N_{2}^s)^2} - \frac{N_2^2}{\tau_{{\rm GW},2} N_{2}^s},    
\end{align}
while $N_3$ approximately tracks $N_2$ according to $N_3 \simeq 6.2\, \alpha^5\, N_{2}$. Since a very small fraction of the saturation occupation number is removed between level-2 saturation and the onset of self-gravity balance, we can take the initial condition for this equation to be $N_2^s$ at the initial time $\tau_{\rm eq}^{2\leftrightarrow 3}$. Two forms of depletion of level-$2$ bosons appear on the right-hand side: self-gravity processes on a timescale $\tau_{\rm SG}$ and GW emission on a timescale $\tau_{{\rm GW},2}$, which, at leading order, have the same $\alpha$ scaling
\begin{align}
    \tau_{\rm SG} &  \simeq 10^6\,{\rm yr} \left(\frac{M}{10\,M_\odot}\right) \left(\frac{0.1}{\alpha}\right)^{15} \left(\frac{0.1}{\Delta\chi}\right)^2 \left(\frac{2}{\tilde r_+}\right)^2 \nonumber \\
    \tau_{{\rm GW},2} & \simeq 2.7\times 10^7\,{\rm yr} \left(\frac{M}{10\,M_\odot}\right) \left(\frac{0.1}{\alpha}\right)^{15} \left(\frac{0.1}{\Delta\chi}\right).
\end{align}
Due to the different scaling in powers of the occupation number of the two removal rates---cubic for self-gravity and quadratic for GW---the cloud is predominantly depleted by self-gravity mixing as long as $N_2 \gtrsim N_2^s\, (\tau_{\rm SG}/\tau_{{\rm GW},2})$, while eventually GW emission takes over. The full solution to Eq.~\eqref{eq:Na_dot} can be written in terms of a special function or as an implicit solution and is given in App.~\ref{app:2122-time-evolution}. For $\tau_{\rm SG}\ll\tau_{{\rm GW},2}$, the post-balance evolution
has two asymptotic regimes,
\begin{alignat}{2}
    N_2(t) &\simeq N_2^s\sqrt{\frac{\tau_{\rm SG}}{2t}},
    &\qquad &\tau_{\rm SG}\ll t\ll
        \frac{\tau_{{\rm GW},2}^2}{\tau_{\rm SG}},
    \nonumber\\
    N_2(t) &\simeq N_2^s\frac{\tau_{{\rm GW},2}}{t},
    &\qquad &t\gg\frac{\tau_{{\rm GW},2}^2}{\tau_{\rm SG}}.
\end{alignat}

\begin{figure}[t!]
    \centering
    \includegraphics[width=\textwidth]{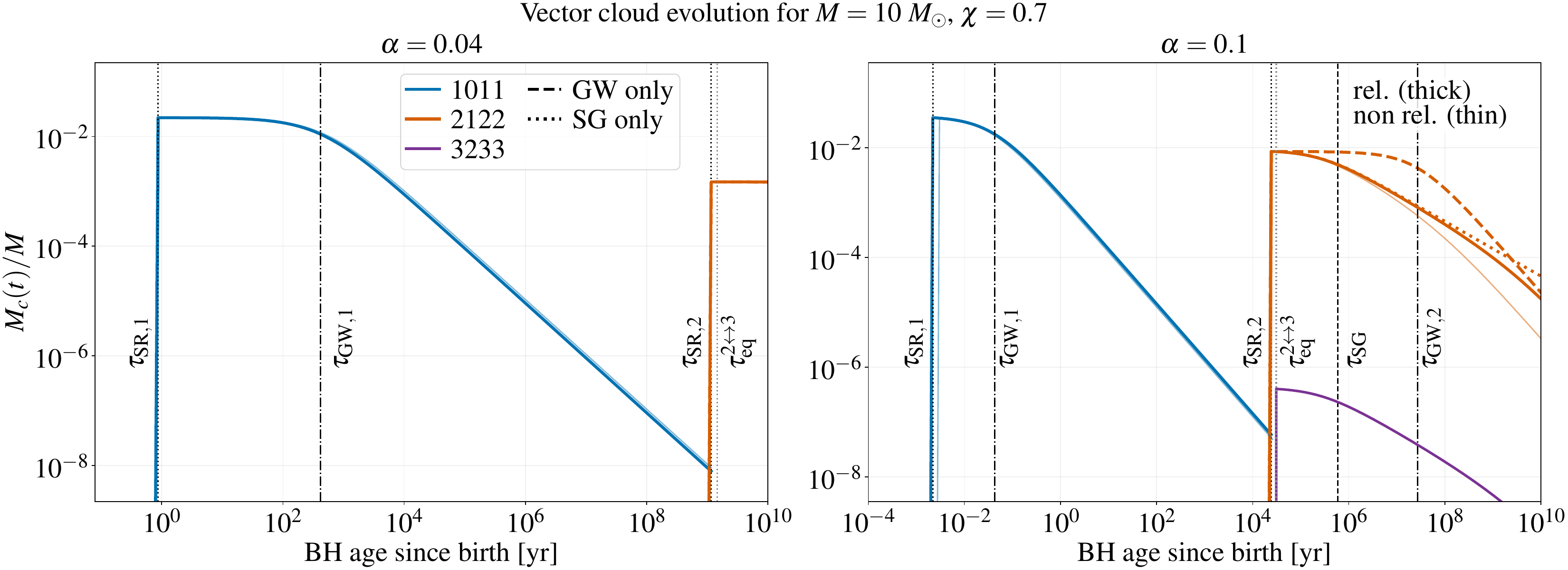}
    \caption{Evolution of the vector cloud mass in units of the initial black hole mass as a function of black hole age, for a black hole born with $M=10\,M_\odot$ and $\chi=0.7$, for $\alpha=0.04$ (left) and $\alpha=0.1$ (right). The $1011$ level (blue) grows first and decays through GW emission, until the $2122$ level (orange) saturates, spinning down the black hole further and reabsorbing 1011 bosons. The 2122 evolution includes both GW emission and self-gravity mixing with $3233$ (purple), which follows 2122 during self-gravity balance. Thick and thin curves use relativistic (\texttt{SuperRad}~\cite{Siemonsen:2022yyf, May:2024npn}) and non-relativistic rates for superradiance and GW emission, respectively. The dashed and dotted orange curves show the $2122$ evolution with depletion by GW emission alone and by self-gravity alone, respectively. Vertical lines mark the saturation of each level, the onset of self-gravity equilibrium, and the GW and self-gravity decay timescales, all measured from black hole birth (in the text, the last three are defined relative to saturation).
    }
    \label{fig:time_evolution}
\end{figure}

The equilibrium phase between the two states ends when the superradiance growth of level $3$ catches up with the self-gravity pumping. Assuming that this occurs at late times $t\gg \tau_{{\rm GW},2}^2/\tau_{\rm SG}$,
\begin{align}
\label{eq:tauend_2-3}
    \tau_{\rm end}^{2\leftrightarrow 3} & \sim \sqrt{\frac{\Gamma_{2\times 2}^{3\times{\rm BH}}}{\Gamma_{{\rm SR},3}}}\, N_{2}^s\, \tau_{{\rm GW},2}  \simeq 2.2 \times 10^{11}\, {\rm yr},
\end{align}
for the same benchmark parameters used before, much longer than the age of the Universe, so that the equilibrium phase never ends for these parameters. The time evolution of a vector superradiance cloud is shown in Fig.~\ref{fig:time_evolution} for $\alpha=0.04$ and $0.1$, representative of the values of $\alpha$ that contribute to the continuous wave signals (see Sec.~\ref{subsec:higher_levels}).

Self-gravity also does not affect the black hole spin-down by vector clouds: self-gravity transitions are too slow to affect the growth of the 1011 level, and although they deplete the 2122 level after saturation, they do not truncate its growth, so that the spin extracted by both the $m=1$ and $m=2$ levels is unchanged. This is in contrast with scalars, for which spin-down by the higher modes begins earlier and proceeds more slowly~\cite{Foster:2026nuz}, and for which, at small $\alpha \lesssim 0.03$, quartic self-interactions can limit the mass of the 211 cloud below its saturation value by populating the ground state, potentially weakening spin-down~\cite{Bottaro:2026lcm}.

So far we have focused on massive vector bosons that only couple to gravity. We consider the effect of additional interactions in the next subsection.

\subsection{Vector bosons with kinetic mixing}
\label{sec:kinetic_mixing}

New spin-1 fields naturally acquire non-gravitational interactions, most notably a direct coupling to the Standard Model electromagnetic sector, through kinetic mixing with the photon~\cite{Okun:1982xi, Holdom:1985ag}. In this scenario, the new vector field is usually referred to as a dark photon, with Lagrangian
\begin{equation}
\label{eq:L_kinetic_mixing}
    \mathcal{L} = -\frac{1}{4} F_{\mu\nu}F^{\mu\nu} - \frac{1}{4} F'_{\mu\nu}F'^{\mu\nu} + \frac{1}{2}\mu^2 A'_\nu A'^\nu + \frac{\varepsilon}{2} F_{\mu\nu}F'^{\mu\nu} - e\, J^\mu_{\rm EM} A_\mu\,,
\end{equation}
where $A_\mu$ ($A'_\mu$) and $F_{\mu\nu}$ ($F'_{\mu\nu}$) are the photon (dark photon) field and field strength, and $J^\mu_{\rm EM}$ is the Standard Model electromagnetic current. Even small amounts of mixing can give rise to interesting signatures in the laboratory and in cosmological and astrophysical environments, allowing for photon--dark photon oscillations in the presence of plasma, for example; see Refs.~\cite{Caputo:2021eaa, Antypas:2022asj} for recent reviews.  Even at very small kinetic mixing values, this interaction is known to cause dark photon superradiance clouds to emit large amounts of electromagnetic radiation~\cite{Caputo:2021efm, Siemonsen:2022ivj}. Such a new energy-loss channel can compete with the gravity-mediated process and disrupt the gravitational evolution of the cloud.

For $\varepsilon$ as small as $10^{-11}$--$10^{-10}$, a vector superradiance cloud reaches large enough visible electric fields to support a cascade production of charged particles, leading to the formation of an $e^{\pm}$-plasma~\cite{Siemonsen:2022ivj}. The charged particles screen the cloud electric field and generate a turbulent magnetic field configuration that is expected to emit radiation. Resistive magnetohydrodynamic simulations predict the total luminosity across the electromagnetic spectrum to be~\cite{Siemonsen:2022ivj}
\begin{equation}
    \label{eq:EM_lum}
    L_{\rm EM} \simeq \varepsilon^2 (0.131\,\alpha - 0.188\,\alpha^2)\frac{M_c}{GM},
\end{equation}
for the 1011 level, from a numerical fit calibrated for $0.1 \leq \alpha \leq 0.4$, and extrapolated to smaller $\alpha$ values. This emission leads to depletion of the cloud through electromagnetic radiation on a timescale $\tau_{\rm EM}(\varepsilon)=M_c/L_{\rm EM}$ and modifies the occupation number evolution to
\begin{equation}
\label{eq:Mceq_finiteeps}
    \dot{N}_1 = -\frac{N_1^2}{\tau_{{\rm GW},1} N_1^s} - \frac{N_1}{\tau_{\rm EM}},
\end{equation}
with explicit solution~\cite{Jones:2024fpg}
\begin{equation}
\label{eq:Mcevo_finiteeps}
    N_1(\varepsilon, t) = \frac{N_1^s}{e^{t/\tau_{\rm EM}} + \frac{\tau_{\rm EM}}{\tau_{{\rm GW},1}}(e^{t/\tau_{\rm EM}}-1)},
\end{equation}
which reduces to Eq.~\eqref{eq:N1_GW_only} in the limit $\tau_{\rm EM} \rightarrow \infty$. Note that for $\varepsilon \lesssim 10^{-11}$--$10^{-10}$, the cloud never develops a plasma of charged particles and the GW-only evolution of 1011 is automatically recovered. For the 2122 level, a full magnetohydrodynamic simulation to predict the electromagnetic emission has not been performed and we cannot equivalently apply Eq.~\eqref{eq:EM_lum}. We instead impose a much stronger (and conservative) condition and require a kinetic mixing small enough not to trigger pair production at saturation (see Sec.~IV of Ref.~\cite{Siemonsen:2022ivj}). 

\subsection{Higher levels and open questions}
\label{subsec:higher_levels}

So far, we have focused on the leading dynamics of the lowest-lying levels, 1011 and 2122, which are most important for gravitational wave phenomenology. For higher levels, we can ask whether self-gravity becomes even more important by understanding how quickly an $m\geq 3$ level would begin to populate higher levels. Absorption is fastest when the driven wave carries as little angular momentum as possible, providing the most favorable scaling for absorption onto the horizon due to the smallest angular momentum barrier; see the discussion before Eq.~\eqref{eq:absorption_rate_generic}. For scalars, higher levels with $\ell\geq 2$ most efficiently transition to a bound state $b'$ which absorbs all the azimuthal angular momentum, so that the driven mode $X$ has $(\ell_x, m_x) = (0, 0)$~\cite{Baryakhtar:2020gao, Foster:2026nuz, Boskovic:2026boh}. For vectors, the spin-1 nature of the field means that the driven wave cannot have both $\ell_x=0$ and $j_x=0$, so its barrier is always one unit higher than in the scalar case, and the best scaling is achieved with driven modes of $(\ell_x, j_x, m_x) = (1, 0, 0)$ or $(0, 1, 1)$ (see Tab.~\ref{tab:auger_rates}). This occurs for transitions $\ell \rightarrow 2\ell$, with driven mode $(0, 1, 1)$ and absorption rate $\Gamma_{a\times a}^{b' \times {\rm BH}} \propto \alpha^9$, with the normalization of Eq.~\eqref{eq:auger_intro_scaling}. The same $\alpha$ scaling is also given by transitions $\ell \rightarrow (2\ell+1)$ through the driven mode $(1, 0, 0)$, which for $\ell=0$ is the $1011+1011\to 2122+X$ process considered above.  Transitions to the adjacent level, $\ell \rightarrow \ell+1$, for $\ell\geq 1$, instead drive a mode $(\ell-1, \ell, \ell)$, with absorption rate $\Gamma_{a\times a}^{b' \times {\rm BH}} \propto \alpha^{4\ell+5}$. The $\alpha^9$ channels therefore dominate for $\ell > 1$, while all are equivalent for $\ell = 1$.

This most favorable channel exists for every level. The self-gravity absorption rate therefore has the same $\alpha$ scaling for higher-level transitions. For GW emission, on the other hand, annihilating bosons from higher-$\ell$ levels radiate through higher multipoles, resulting in higher powers of the small cloud velocity $v\sim\alpha$ [see Eq.~\eqref{eq:P_GW_scaling}]. The comparison between the two processes then gives
\begin{alignat}{3}
\label{eq:GW_auger_ratio_higher}
\frac{\Gamma^{\rm GW}_{a\times a} }{\Gamma_{a\times a}^{b'\times {\rm BH}}} &\propto \frac{\alpha^{4\ell+10}/(GM^2)}{\alpha^{7}/(GM^2)^2} = GM^2\alpha^{4\ell+3}  &\quad (\alpha^7 \ \text{for 211}) , &\quad &\text{(scalar)} \\
\frac{\Gamma^{\rm GW}_{a\times a} }{\Gamma_{a\times a}^{b'\times {\rm BH}}} &\propto \frac{\alpha^{4\ell+10}/(GM^2)}{\alpha^{9}/(GM^2)^2} = GM^2\alpha^{4\ell+1} &\quad  (\alpha \ \text{for 1011}) , &\quad &\text{(vector)} ,
\end{alignat}
where we took $a=n\ell m$ with $m=\ell$ and $\ell_{b'}=m_{b'}=2\ell$ for the scalar, and $a=n\ell jm$ with $j=m=\ell+1$ and $\ell_{b'}=2\ell$, $j_{b'}=m_{b'}=2\ell+1$ for the vector. As shown in Sec.~\ref{subsec:rates_and_evolution}, self-gravity processes already affect the evolution of the 2122 vector level, but they do not quench superradiance growth and do not completely dominate over GW emission. For 3233 and higher levels, instead, we expect mixing from self-gravity to dominate and potentially limit the growth of the cloud: the higher the level, the more the cloud behaves as if it were strongly self-interacting through gravity alone. Vector levels with $m \geq 3$ likely lie in the `large self-interaction regime' of Ref.~\cite{Baryakhtar:2020gao}, with potentially slowed extraction of the black hole angular momentum. Spin bounds which rely on vector levels above $m=2$ would therefore need to be revisited.

In general, transitions to the lowest possible principal quantum number $n$ proceed fastest, since more extended final states overlap less with the compact cloud; for example, the rate of $1011+1011\to n122+X$ falls as $n^{-3}$, as for the analogous scalar processes~\cite{Baryakhtar:2020gao}. We checked that transitions to higher levels do not significantly affect the self-gravity equilibrium between $2122$ and $3233$ described in Sec.~\ref{subsec:rates_and_evolution}. In particular, $2122$ transitions to $4233$ proceed at about $30\%$ of the rate for $3233$; however, $4233$ is efficiently depleted through $4233+3233\to2122+\infty$ while $3233$ is in equilibrium. The same behavior is found for the higher radial excitations $n233$ and the $4344$ and $5344$ levels, justifying the two-level approximation adopted here. Whether the system stays closed beyond the levels checked here remains to be seen (see Refs.~\cite{Baryakhtar:2020gao, Witte:2024drg, Cannizzaro:2026qgf} for the evolution of many levels coupled by quartic self-interactions). 

Furthermore, we have taken the Newtonian approximation when computing the self-gravity mixing and the resulting absorption or emission. We can take some guidance about the potential size of the effects in a relativistic calculation from previous work on scalars and the relativistic superradiance rate corrections for vectors. A full calculation for relativistic vector self-gravity rates is beyond the scope of this work. 
 
 For scalar self-interactions due to the quartic, a fully relativistic calculation can start to have important effects on the rate of absorption into the black hole at $\alpha$ as small as 0.1, increasing the rate by up to a factor of $\sim 5$ at $\alpha\approx 0.15$--$0.2$~\cite{Baryakhtar:2020gao, Witte:2024drg}. For emission to infinity, the relativistic corrections are less important, at the tens of percent level~\cite{Baryakhtar:2020gao, Witte:2024drg}. There are several places where relativistic corrections can enter [see Eq.~\eqref{eq:inhomogeneous_X}]: the corrections to the source itself, the propagation of the resulting wave to the black hole or to infinity, and the absorption rate into the black hole. In Ref.~\cite{Baryakhtar:2020gao}, it was shown that for the quartic self-interaction of scalars, the dominant effect comes from the change of the absorption into the horizon. That is, the change to the absorption rate is well captured by the change to the decay or superradiance rate of a bound state with the same angular quantum numbers as the driven wave, while the corrections to the source and propagation are subleading~\cite{Baryakhtar:2020gao, Boskovic:2026boh}. Further confirming this is the fact that Ref.~\cite{Boskovic:2026boh} finds very similar relativistic corrections to the self-gravity absorption rate, as a function of $\alpha$, to those found in earlier work on absorption due to quartic self-interactions~\cite{Baryakhtar:2020gao, Witte:2024drg}.

This argument fails if the driven wave is close to resonance with a nearby on-shell state, as pointed out for some scalar processes in Ref.~\cite{Baryakhtar:2020gao}: small relativistic shifts of the energy levels can then move the process on or off resonance, as seen in the relativistic rates computed in Ref.~\cite{Witte:2024drg}. This is not the case for the vector processes considered here: the driven wave of $1011+1011\to 2122+X$ has $E_x = -7\mu\alpha^2/8$, below all bound states with $(\ell_x, j_x) = (1,0)$, and that of $2122+2122\to 3233+X$ has $E_x = -7\mu\alpha^2/36$, well between the $n=1$ and $n=2$ states with $(\ell_x, j_x) = (0,1)$ at $-\mu\alpha^2/2$ and $-\mu\alpha^2/8$.

To summarize, we expect the leading relativistic corrections to be due to the change of the rate of absorption of the driven wave onto the horizon. As in the appendix of Ref.~\cite{Baryakhtar:2020gao}, this can be estimated by taking the ratio of the relativistic superradiance rates to the leading-order rates for states with the same angular quantum numbers as the driven wave. Doing so with \texttt{SuperRad} rates~\cite{Siemonsen:2022yyf, May:2024npn}, the vector corrections appear likely to be smaller than the scalar corrections: for the $m=2$ process, whose driven wave has the angular quantum numbers of the 1011 level, the ratio is $\simeq 1.2$--$1.4$ at $\alpha = 0.1$, compared to $\simeq 2.3$ for the corresponding 211 scalar process~\cite{Baryakhtar:2020gao}. We estimate the error on signal rates by varying the self-gravity absorption rate upward by a factor of 2, which only affects the $m=2$ level, and comment on it in Sec.~\ref{subsec:setting_constraints}. The $m=2$ signals are dominated by $\alpha\approx 0.04$--$0.08$, where the ratio is $\lesssim 1.3$, so that a factor of 2 is conservative; for the $m=1$ level, self-gravity remains negligible even for corrections of a factor of several. 

The GW rates in our calculations include the relativistic corrections. Technically, this seems inconsistent with modeling self-gravity in the Newtonian limit, but it is motivated by the following arguments: the relativistic corrections in the two cases come from different effects, and we choose to take a conservative approach, which uses the lower GW rates (the relativistic correction decreases the rates) in order not to overestimate the effect of GW emission compared to self-gravity.

\section{Continuous wave signals}
\label{sec:CWs}

Following superradiant saturation, the 1011 and 2122 vector clouds emit long-lasting, quasi-monochromatic GWs. Such signals are known as continuous waves and are routinely searched for in LVK data~\cite{Riles:2022wwz, Wette:2023dom, Tenorio:2021wmz, KAGRA:2022dwb, Steltner:2023cfk, LIGOScientific:2026plm}. The superradiance signals have a leading-order frequency $f_\mu=\mu/\pi$ and can fall within the sensitivity band of existing GW detectors for stellar-mass black holes. The analysis pipelines that were originally developed to look for standard astrophysical sources, such as rotating nonaxisymmetric neutron stars as reviewed in Refs.~\cite{Lasky:2015uia, Sieniawska:2019hmd, Riles:2022wwz}, have thus also been applied to search for bosonic superradiance clouds~\cite{Isi:2018pzk, Dergachev:2019wqa, Dergachev:2019oyu, Palomba:2019vxe, Sun:2019mqb, Zhu:2020tht, LIGOScientific:2021rnv, KAGRA:2022osp, Jones:2023fzz, LIGOScientific:2025csr, Mirasola:2025car}. 

The ensemble signal from scalar clouds around Galactic isolated black holes, including its strain and frequency distribution, was characterized in Ref.~\cite{Zhu:2020tht}. The goal for the remainder of this work is to predict the ensemble signal of continuous waves from vector superradiance clouds around isolated Galactic black holes. As we will see, even for conservative black hole population assumptions wherein the maximum natal spin does not exceed 0.1, up to about 500 events are expected to be above the strain sensitivity of existing continuous wave searches for a vector boson mass just above $\mu \sim 10^{-13}$ eV. We then use these results to place constraints on vector boson parameters in Sec.~\ref{sec:results}.

This section first reviews the properties of continuous wave signals from superradiance in Sec.~\ref{sec:CWsuperrad}, then summarizes existing continuous wave search approaches and their assumptions in Sec.~\ref{sec:CWtemplates}. Sec.~\ref{subsec:BHpopulation} reviews the distributions of Galactic black holes and defines the populations considered in this study, while Sec.~\ref{subsec:strain_and_freq_dist} derives the joint strain and frequency distribution of continuous wave signals.

\subsection{Continuous waves from superradiance}
\label{sec:CWsuperrad}

The superradiance continuous wave frequency emitted at the source is given by 
\begin{equation}
\label{eq:f_emission}
    f_e = f_\mu\left[1-\Delta_{\rm BH} -\Delta_c(t)\right],
\end{equation}
where $\Delta_{\rm BH} \simeq \alpha^2/(2n^2)$ is the hydrogenic correction from the gravitational potential of the black hole and $\Delta_c$ is the slowly varying correction coming from the cloud self-energy.\footnote{In our calculations we compute the frequency corrections $\Delta_{\rm BH}$ and $\Delta_c$ with \texttt{SuperRad}~\cite{Siemonsen:2022yyf}, which includes the relativistic corrections to the cloud self-energy of Ref.~\cite{May:2024npn} for the 1011 level, but we keep only the Newtonian limit term, $\Delta_c \simeq (5/8)\,\alpha^2 M_c/M$, neglecting the $\propto M_c^2$ correction; for the 2122 level we use the Newtonian expression.} The frequency measured by the observer is additionally Doppler shifted due to the relative motion between source and observer along the line of sight, $\vlos$, leading to
\begin{equation}
    \label{eq:freqevo}
    \bar{f}(\vec{r}) = f_e(t)\left[1 + \vlos \right],
\end{equation}
with velocity given in units of the speed of light. For the LVK searches that will be used in this work the observer's reference frame will be the Solar System Barycenter (SSB). The corrections to $f_\mu$ are generally small~\cite{Zhu:2020tht}, with the frequency spread of the observable signals typically $\lesssim 1$ Hz below about $500$ Hz and increasing to a few Hz, reaching up to about 10 Hz at the highest frequencies --- see Fig.~\ref{fig:strain_freq_dist}.

We focus on continuous wave signals from the first two vector levels, 1011 and 2122. The strain amplitude emitted by each of the levels is proportional to its cloud's mass, whose time evolution after saturation can be generically parametrized as
\begin{equation}
\label{eq:define_mass_F}
    M_c(t) = \frac{M_c^s}{F(t)},
\end{equation}
where $F(t)$ increases monotonically with time, with $t=0$ set at the time that each cloud reaches saturation (or self-gravity equilibrium for 2122). The strain amplitude measured at the detector at a distance $d$ from the source is, therefore,
\begin{equation}
    \label{eq:strainevo}
    \bar{h}(t, d) = \frac{h_{\rm ref}^s}{F(t)}\frac{r_{\rm ref}}{d},
\end{equation}
where we introduced for later convenience the strain at $t=0$ measured at some reference distance $r_{\rm ref}$, $h_{\rm ref}^s$. Notice that for typical systems that contribute to the ensemble signal, this time evolution is slow compared to the about year-long observation time, and we assume the strain amplitude to be constant during the measurement.\footnote{Here $t$ describes the secular evolution of the cloud,
whereas $t_d$ and $t_{\rm SSB}$ in the next section denote signal arrival times at
the detector and the SSB, respectively
(see App.~\ref{app:CWtemplate_details}).}

Due to the cloud's mass self-energy correction to the frequency $f_e(t) \supset -f_\mu\Delta_c(t)$, the continuous wave frequency slowly grows over time as the cloud's mass decreases~\cite{Baryakhtar:2017ngi, Baryakhtar:2020gao, Isi:2018pzk, May:2024npn}. The intrinsic spin-up rate at the source is 
\begin{equation}
    \label{eq:fdotevo}
    \dot{f}_e(t) = -f_\mu\Delta_c^s\frac{\dot M_c(t)}{M_c^s} = f_\mu\Delta_c^s\frac{\dot F(t)}{F(t)^2},
\end{equation}
with spin-up rate at saturation of $\dot f^s=f_\mu\Delta_c^s\dot F(0)$. The apparent frequency drift measured at the SSB also includes additional corrections from the Doppler shift, the line-of-sight acceleration, and the transverse motion---which could have either positive or negative sign contributions~\cite{Freire:2017mgu}. However, for isolated sources in the Galactic disk, these corrections are much smaller than the frequency derivative threshold that the searches are sensitive to, and we simply take Eq.~\eqref{eq:fdotevo} to be the frequency drift measured by the observer.

When the boson has only gravitational interactions, the $1011$ cloud decays predominantly through GW emission after saturation, so that in that case $F(t)=1+t/\taugw$ [see Eq.~\eqref{eq:N1_GW_only}]. The cloud mass, strain, and frequency drift then simply evolve as
\begin{equation}
    \label{eq:1011ev_no_kineticmix}
    M_c(t)=\frac{M_c^s}{1+t/\taugw}, \qquad
    \bar h(t,d)=\frac{h_{\rm ref}^s}{1+t/\taugw}\frac{r_{\rm ref}}{d}, \qquad
    \dot f_e(t)=\frac{\dot f^s}{(1+t/\taugw)^2}.
\end{equation}
For the 2122 level, we use the time evolution that also accounts for self-gravity-mediated processes (see Sec.~\ref{subsec:rates_and_evolution} and App.~\ref{app:2122-time-evolution}). For dark photon vector clouds with finite kinetic mixing coupling, we account for power emitted into electromagnetic radiation (see Sec.~\ref{sec:kinetic_mixing} and App.~\ref{app:kinetic_mixing-time-evolution}). Both of these change the evolution and cause the signal to drop faster with time.

\subsection{Waveform templates}
\label{sec:CWtemplates}

Continuous wave searches achieve their strong sensitivity by accumulating the signal over long observation spans, typically about a year of data; in all-sky searches, the data are divided into segments of tens of minutes to days that are analyzed coherently and then combined semi-coherently~\cite{Riles:2022wwz, Wette:2023dom}. Tracking the signal phase within each segment makes these searches very sensitive to small frequency drifts, to loss of signal coherence, and, through the Earth's motion, to the sky position of the source. Because all-sky searches scan a multidimensional parameter space of frequencies, frequency derivatives and sky positions, they also suffer from a large look-elsewhere effect: the trials factor degrades their strain sensitivity relative to targeted searches for known pulsars, and candidate outliers must be followed up~\cite{Riles:2022wwz, Wette:2023dom}. The Doppler modulation from the Earth's motion also distinguishes a real signal from terrestrial detector artifacts~\cite{Zhu:2017ujz}. The waveform template capturing the detector response $h(t_d)$ to a continuous wave signal accounts for frequency and amplitude modulation due to the Earth's motion, the source's position and orientation, and mild intrinsic frequency evolution. The resulting detector waveform is given by~\cite{Jaranowski:1998qm, Jaranowski:1999pd, Jaranowski:2010rn}
\begin{equation}
    \label{eq:CWtemplate}
    h(t_d) = F_{+} (\hat{n}, \psi; t_d) h_+(h_0, \iota)\cos \Phi(t_d) + F_{\times} (\hat{n}, \psi; t_d) h_\times(h_0, \iota) \sin \Phi(t_d),
\end{equation}
where $F_{+, \times} (\hat{n}, \psi; t_d)$ are the beam pattern functions that characterize the detector response as a function of time for each source position $\hat{n}$ and polarization angle $\psi$ (see App.~\ref{app:CWtemplate_details}). The amplitude of the individual polarization matched filters, $h_{+, \times}(\iota)$, depends on the orientation of the total angular momentum of the source with respect to the line of sight, $\iota$. Typical continuous wave searches assume that the source radiates with a characteristic GW amplitude $h_0$ and quadrupolar angular pattern
\begin{align}
    \label{eq:pol_templ}
    h_+(h_0, \iota) & = \frac{h_0}{2}(1+\cos^2 \iota) , \nonumber \\
    h_\times(h_0, \iota) & = h_0 \cos \iota.     
\end{align}
Finally, in Eq.~\eqref{eq:CWtemplate}, $\Phi(t_d)$ denotes the phase of the GW at the arrival time of the wave front at the detector, $t_d$. In modeling this phase time evolution, the continuous wave signal is not assumed to be perfectly monochromatic: a small frequency derivative at the source, $\dot{f}_0$, either intrinsic or from a possible local acceleration, and both non-relativistic and relativistic corrections due to signal propagation from the source to the observer are taken into account (App.~\ref{app:CWtemplate_details}). The frequency $f_0$ refers to the frequency measured at the SSB, which represents the source's intrinsic GW frequency with a Doppler shift correction due to the source--Sun relative motion.

Overall, for unknown sources, the continuous wave template of Eq.~\eqref{eq:CWtemplate} has eight free parameters. Four of them control the GW phase evolution, $\lbrace f_0, \dot{f}_0, \hat{n} \rbrace$, and determine how the data are processed in the analysis, either through matched filters or Fourier decompositions. The remaining four parameters are intrinsic characteristics of the emitter, $\lbrace h_0, \iota, \psi, \Phi_0\rbrace$, and can be estimated from the measured observables---typically the two polarization amplitudes---in case of a positive detection. Superradiance signals are well described by such templates: $f_0$ is primarily determined by the boson mass, with a Doppler shift due to the source's line-of-sight motion that is approximately constant over the observation time, while the cloud's intrinsic spin-up rate typically falls within the range of $\dot{f}_0$ covered by the searches. In our analysis, we impose a uniform upper limit of $\dot{f}_{\rm max}=10^{-12}\,\mathrm{Hz\,s^{-1}}$, well within the range explored by all the searches considered here.

Furthermore, blind searches do not assume a specific ratio between the amplitude of the $+$ and $\times$ channels and are therefore also sensitive to signals that differ from the quadrupolar pattern of Eq.~\eqref{eq:pol_templ}. This is important for searches for continuous waves emitted by black hole superradiance clouds because only the first superradiance level (in the small-$\alpha$ limit) emits quadrupolar continuous waves. Higher superradiance levels emit at higher multipoles, but could still be picked up by existing searches, allowing them to probe a broader range of boson masses. In App.~\ref{app:higher_multipoles} we review the predicted emission for the $m=1$ and $m=2$ superradiance levels; in Apps.~\ref{app:waveform_mismatch} and~\ref{app:UL_interpretation} we show how the standard continuous wave template of Eq.~\eqref{eq:CWtemplate} is also sensitive to non-quadrupolar superradiance emission, to within a few percent for the $m=2$ events of interest.

Existing continuous wave searches have so far ruled out any outlier found in the data as a real signal of astrophysical origin and have therefore been used to set stringent upper limits on the loudest possible signals. Typically, the derived upper limits are given in terms of the minimum detectable amplitude, $h_0^{\rm CL}$, in a set of signal frequency bins, $\Delta f_0$, at a given confidence level (CL), determined either by injecting simulated signals~\cite{KAGRA:2022dwb, Steltner:2023cfk} or from an analytical estimate based on the noise power spectral density~\cite{Astone:2014esa, LIGOScientific:2021rnv}. This limit is derived by integrating over the remaining source parameters, which are usually assumed to be uniformly distributed, with $|\cos\iota | \leq 1$, $|\psi| \leq \pi/4$, $0 \leq \Phi_0 < 2\pi$, random sky position $\hat{n}$, and $\dot{f}_0$ uniformly or log-uniformly distributed in a small range around 0~\cite{KAGRA:2022dwb, Steltner:2023cfk}.

Recently, the authors of Refs.~\cite{Dergachev:2022lnt, Dergachev:2025hwp} also started providing results of continuous wave searches in terms of a frequency-resolved atlas on the sky, with the latest release based on LIGO O3 public data and covering frequencies from 20 to 1700 Hz. Since these upper limits do not vary significantly over the sky~\cite{Dergachev:2022lnt}, we use only sky-averaged upper limits, which are also more robust to the unknown spatial distribution of isolated black holes; once more data are available on this population (see Sec.~\ref{subsec:BHpopulation}), it would be very interesting to pursue a sky-location-dependent analysis.

In this work, we combine strain upper limits from several of the most sensitive all-sky searches for continuous waves in LVK O3 and early O4 (O4a) data. The Einstein@Home searches cover the frequency ranges $[20,800]$~Hz~\cite{Steltner:2023cfk} and $[800,1686]$~Hz~\cite{McGloughlin:2025eso}, while the LVK all-sky search for isolated neutron stars provides upper limits over a broader frequency range, $[10,2048]$~Hz, using several analysis pipelines~\cite{KAGRA:2022dwb}. The recent O4a PowerFlux search~\cite{LIGOScientific:2026plm} further improves the upper limits above approximately $1700$~Hz. At each frequency, we adopt the strongest available population-averaged 95\% CL upper limit among the two Einstein@Home searches, the FrequencyHough~\cite{Astone:2014esa} and SkyHough~\cite{Krishnan:2004sv} pipelines of Ref.~\cite{KAGRA:2022dwb}, and the O4a PowerFlux pipeline~\cite{LIGOScientific:2026plm}. Although these searches cover different ranges of frequency derivatives, we impose the same conservative spin-up cut at $10^{-12}\,\mathrm{Hz\,s^{-1}}$ throughout. Other existing searches, including the Falcon all-sky searches~\cite{Dergachev:2019wqa, Dergachev:2020fli} and the first O4a all-sky searches for neutron stars in binaries~\cite{LIGOScientific:2025ouy}, would provide similar bounds. Searches targeting boson clouds specifically include an all-sky search for scalar clouds~\cite{LIGOScientific:2021rnv}, a search toward the Galactic Center~\cite{KAGRA:2022osp}, directed searches for vector clouds around merger remnants~\cite{LIGOScientific:2025csr, LIGOScientific:2026hex} and Cyg X-1~\cite{LIGOScientific:2025csr}, and searches for the stochastic background~\cite{Tsukada:2020lgt, KAGRA:2025swt, Virgo:2025aai}. 

To translate these strain upper limits into constraints on vector boson parameters, we first need to model the Galactic black hole population, whose properties we discuss next.

\subsection{Galactic black hole population}
\label{subsec:BHpopulation}

Stellar-mass black holes with masses between about $3$--$5\ M_\odot$ and $150\ M_\odot$ are expected to form from the collapse of massive stars, following a violent explosion that ejects part of the original stellar mass. For stars with masses $\gtrsim 20\ M_\odot$, the remnant is heavier than $\sim 3\ M_\odot$, the maximum mass that can support a neutron star, and the collapse results in the formation of a black hole. Stellar evolution studies~\cite{Timmes:1995kp, Olejak:2019pln} suggest that a total of $10^8$--$10^9$ black holes should have formed in the Milky Way, with the vast majority being isolated. Only $\lesssim 10\%$ are expected to be in binary systems, since a sizable fraction of massive stars are isolated to start with and the potential companion is often lost before or during the formation of the black hole~\cite{Olejak:2019pln, Wagg:2026ynv}. Among the total of $\sim 10^8$ isolated black holes, Ref.~\cite{Olejak:2019pln} finds that about $83\%$ are in the disk (thin + thick disk components), about $14\%$ are in the bulge and $3\%$ in the halo. The black hole spatial and velocity distributions are also uncertain and are affected by the natal kick velocity that the supernova explosion can impart to the compact remnant. Black holes are expected to receive smaller kicks than the lighter neutron star remnants, both because the same momentum gives a smaller velocity to a heavier remnant and because black hole formation involves weaker or failed explosions with substantial fallback, reducing the asymmetric ejecta that drive the kick~\cite{Fryer:2011cx, Janka:2016nak, Mandel:2020qwb}. Ref.~\cite{Sweeney:2022fxx} finds that a small fraction of black holes gain enough velocity to escape the Galactic potential and that the spatial distribution of black holes is more centrally concentrated compared to the neutron stars, although more dispersed in the vertical direction compared to visible stars.

Directly observing and measuring black hole properties is notoriously hard. Despite the large number of black holes expected in the Milky Way, only about a hundred have been observed. The largest fraction (about 75 candidates) is in low-mass X-ray binaries~\cite{Corral-Santana:2015fud, Fortin:2024siz}, of which about 20 are dynamically confirmed~\cite{Marcel:2026srb}. On the other hand, the number of black holes in wide non-interacting binaries measured astrometrically is growing rapidly, with about 30 candidates, 26 of which were detected with Gaia DR4~\cite{El-Badry:2022zih, 2023MNRAS.521.4323E, Gaia:2024ggk, 2026arXiv261204279G} and one with HST and JWST astrometry in $\omega$~Centauri~\cite{2026ApJ..1006L...1W}. Finally, there is one confirmed isolated black hole, detected through photometric and astrometric microlensing by combining ground-based surveys such as OGLE with HST astrometry~\cite{OGLE:2022gdj, Lam:2022vuq, 2025ApJ...983..104S}, together with a growing list of candidate microlensing events, including 11 from Gaia DR4~\cite{Kaczmarek:2024dmp, 2026arXiv260928420H, 2026arXiv261204044W}. Population models with $N_{\rm BH}\sim 10^8$ reproduce the observed microlensing event rates and the single confirmed isolated black hole~\cite{Lam:2019lza, Lam:2022vuq, 2026arXiv260928420H}; however, current data cannot yet distinguish between such models~\cite{Rose:2022xdu}.

At the same time, the growing LVK Gravitational-Wave Transient Catalog (GWTC) allows us to study the population properties of extragalactic binary black hole (BBH) mergers. A recent analysis of nearly 300 mergers~\cite{LIGOScientific:2026ctl} suggests the existence of multiple populations with different formation channels, with evidence of a subpopulation of rapidly spinning black holes, consistent with signatures of hierarchical mergers. The majority of primary black holes in existing catalogs have moderate-to-low spins, with $\sim 80\%$ at $\chi < 0.5$ in the latest LVK GWTC-5.0 population study~\cite{LIGOScientific:2026ctl} and a tail extending to $\chi > 0.8$. BBH mergers also leave behind a guaranteed population of rapidly spinning remnants: using the GWTC-2 population, Ref.~\cite{Doctor:2021qfn} infers a local density of $\sim 660\ {\rm Mpc^{-3}}$ merger remnants, with masses starting at $\sim 10\,M_\odot$ and falling exponentially with a $\sim 15\,M_\odot$ scale and spins sharply peaked at $\chi\approx 0.7$, corresponding on average to $\sim 6\times 10^4$ remnants produced per Milky Way-like galaxy. The mostly low LVK spins are somewhat discrepant with spin measurements from X-ray binaries, many of which report rapidly spinning black holes. This discrepancy could be attributed to systematic errors in X-ray binary spin measurements~\cite{Zdziarski:2025ozs} or different populations and selection effects~\cite{Fishbach:2021xqi}.

We model the distribution of black holes as a function of the Galactocentric position of the black hole $\vec{r}$, its line-of-sight velocity relative to the SSB $\vlos$, its natal mass $M$ and spin $\chi$, and its age in the Galactic clock $\tau$,
\begin{align}
    \label{eq:BH_dist}
    \frac{\dd n_{\rm BH}}{\dd \vec{r}\ \dd \vlos\ \dd M\, \dd \chi\, \dd \tau}(\vec{r}, \vlos, M, \chi, \tau),
\end{align}
normalized to the total number of black holes, $N_{\rm BH}$. For concreteness, we assume that most of the black hole properties are uncorrelated, giving a factorized distribution
\begin{equation}
     \frac{\dd n_{\rm BH}}{\dd \vec{r}\ \dd \vlos\ \dd M \dd \chi \dd \tau} = \frac{\dd n}{\dd \vec{r}}(\vec{r}) \frac{\dd f_v}{\dd \vlos}(\vlos, \vec{r}) \frac{\dd f_{\chi M} }{\dd M \dd \chi} \frac{\dd f_\tau}{\dd \tau},
\end{equation}
allowing for mass--spin correlation and a position-dependent velocity. We take a constant black hole formation rate, which gives a uniform age distribution between $\taumin=0$ and $\taumax=10\,{\rm Gyr}$, appropriate for the disk black hole population~\cite{Olejak:2019pln, Sweeney:2022fxx}. In general, these distributions are correlated: in population-synthesis models the black hole mass depends on the progenitor metallicity, which correlates with age and position in the Galaxy, and mass-dependent natal kicks correlate the spatial and velocity distributions with the black hole mass, with the most massive black holes concentrated closest to the Galactic plane~\cite{Olejak:2019pln, Sweeney:2022fxx, Wagg:2026ynv}. We neglect these correlations here; however, the treatment presented can also be applied to correlated distributions. 

Tab.~\ref{tab:bh_pop_parameters} summarizes the mass and spin distributions
used in our analysis. For analytic benchmarks, we assume independent
masses and spins, with a Salpeter mass distribution proportional to
$M^{-2.35}$~\cite{Salpeter:1955it, Bastian:2010di} and a uniform spin
distribution. We fix the lower and upper mass cutoffs to $M_{\mathrm{min}}=5\, M_{\odot}$ and $M_{\mathrm{max}} = 20\, M_{\odot}$. Recent astrometric binary detections of black holes above $30\, M_{\odot}$~\cite{Gaia:2024ggk,2026arXiv261204279G} suggest that heavier black holes might be common; larger masses are included in our second model. For the range of spin values, we take $\chi_{\rm min}=0$ and vary $\chi_{\rm max} = 0.1, 0.5, 1$ (with additional tests for $\chi_{\rm max} = 0.05, 0.2, 0.3$ in App.~\ref{app:bhpop_comp}). 

As a second example, we consider a model based on the spin and mass distribution inferred from LVK BBH merger events in GWTC-5.0~\cite{LIGOScientific:2026ctl} (see also Ref.~\cite{LIGOScientific:2025pvj}). The two types of distributions tested are described in more detail in App.~\ref{app:BBH_mergers}: the `Default BBH' model with uncorrelated mass and spin distributions (see Fig.~\ref{fig:default_bbh_mass_spin}) and the `Isolated Peak' model, which includes two subpopulations, one with primary mass peaked at $10\,M_\odot$ and one with a broader primary mass distribution, each with its corresponding spin distribution (see Fig.~\ref{fig:isopeak_bbh_mass_spin}). In both cases, we extract a combined black hole mass distribution by combining the differential merger rate as a function of the primary mass and the mass ratio. Finally, in App.~\ref{app:bhpop_comp} we also show results for a population of $4\times 10^4$ black holes produced from mergers, estimated from the LVK merger rate with a Milky-Way equivalent galaxy density~\cite{Doctor:2021qfn}, assuming a $\sim 60\%$ retention fraction. Black hole merger remnants are expected to be born with spins around $\chi\simeq 0.7$~\cite{Buonanno:2007sv,Doctor:2021qfn}, so we use a flat natal spin distribution with $[\chi_{\rm min}, \chi_{\rm max}] = [0.6, 0.8]$.

\begin{table}[t]
    \centering
    \setlength{\tabcolsep}{5pt}
    \renewcommand{\arraystretch}{1.2}
    \begin{tabular}{|l|c|c|c|}
    \hline
    Population & Tot. number & Mass distribution & Spin distribution \\
    \hline
    Salpeter & $8.5\times10^7$ & $\propto M^{-2.35}$, $[5,20]\,M_\odot$ &
    \begin{tabular}{@{}c@{}}Uniform $[0,\chi_{\max}]$\\
    $\chi_{\max}=0.05,0.1,0.2,0.3,0.5,1$\end{tabular} \\
    \hline
    GWTC-5.0~\cite{LIGOScientific:2026ctl} & $8.5\times10^7$ &
    Default BBH, $p_M(M)$ [Eq.~\eqref{eq:avg_mass_prob}] &
    Default BBH, $p_\chi(\chi)$ [Eq.~\eqref{eq:normalized_merger_rate}] \\
    \cline{3-4}
    & & \multicolumn{2}{c|}{Isolated Peak, $p(M,\chi)$ [Eq.~\eqref{eq:isopeak_mass_spin}]} \\
    \hline
    \end{tabular}
    \caption{Black hole population models considered in this work. For all of them, we take a spatial distribution following the Galactic disk [Eq.~\eqref{eq:spatial_disk}], a uniform age distribution up to $10$\,Gyr, and a line-of-sight velocity distribution following the Galactic disk bulk motion [Eq.~\eqref{eq:vel_dist_disk}]. We vary the mass and spin distributions as shown. For clarity, in the main text we show only results for the Salpeter populations with $\chi_{\rm max} = 0.1, 0.5, 1$ and the GWTC-5.0 Default BBH model, which already capture most of the spread in our predictions. The results for the remaining models are given in App.~\ref{app:bhpop_comp}, together with an additional simple toy model for merger remnant black holes.}
    \label{tab:bh_pop_parameters}
\end{table}

We focus on black holes in the disk, which are more abundant and form throughout the Galactic evolution. We do not account for additional signals that could be coming from black holes in the bulge, in the halo, or in dwarf galaxies and globular clusters of the Milky Way. These populations are expected to give a subdominant contribution compared to the disk because they are less abundant, and they mostly formed in the early stages of the Galaxy. Superradiance clouds formed around older black holes have had more time to deplete, producing weaker emission today.

\subsubsection{Disk black holes}
\label{sec:disk_dist}

We take the spatial and velocity distributions of black holes from an analytical model of the Galactic disk population~\cite{Zhu:2020tht},
\begin{align}
    \label{eq:spatial_disk}
    \frac{\dd n_{\rm disk}}{\dd \vec{r}}(\rho, z) & = \frac{x_{\rm disk} \,N_{\rm BH}}{4\pi \,z_{\rm max} \,r_{d}^2}\, e^{-\rho/r_d} \,\Theta(z_{\rm max}-|z|) \ ,
\end{align}
where $\lbrace \rho, \varphi, z \rbrace$ denote the cylindrical coordinates relative to the Galactic Center, $x_{\rm disk}=0.85$ is the assumed fraction of Galactic black holes residing in the disk~\cite{Olejak:2019pln}, $z_{\rm max}$ is the disk half-height, and the disk scale length is $r_d = 2.15$ kpc. We will work in the thin-disk approximation and take $z_{\rm max} \rightarrow 0$, commenting on the negligible effect of finite thickness and disk size variations in Sec.~\ref{subsec:final_strainfreq_dist}. Galactic black hole simulations find that compact remnants today have a substantially thicker disk compared to the stellar population, primarily due to natal kicks~\cite{Sweeney:2022fxx,Wagg:2026ynv}.

Disk black holes have a bulk motion due to their rotation in the plane, with azimuthal velocity modeled as a piecewise function of their distance from the Galactic Center, $\rho$ (in kpc)~\cite{Irrgang:2012fw, Zhu:2020tht} 
\begin{align}
\langle v_\varphi \rangle ({\rm km/s}) = 
    \begin{cases}
        265 - 1875(\rho-0.2)^2 \ \ \ \ \ & \rho < 0.2 \\
        225 + 15.625 (\rho -1.8)^2 \ \ \ \ & 0.2 < \rho < 1.8 \\
        225 + 3.75 (\rho -1.8) \ \ \ \ & 1.8 < \rho < 5.8 \\
        240 \ \ \ \ & \rho > 5.8 \\
    \end{cases}.
\end{align}
The line-of-sight velocity relative to the observer, $\vlos \equiv (\vec{v}_{\rm BH} - \vec{v}_\odot)\cdot (\vec{r}_{\odot}-\vec{r})/|\vec{r}_{\odot}-\vec{r}|$ (with $r_{\odot} \simeq 8$ kpc), of interest for the Doppler correction of the continuous gravitational wave signal, is 
\begin{equation}
\label{eq:mean_los_vel}
    \langle \vlos \rangle(\vec{r}) = \frac{\langle v_\varphi \rangle_{\odot} \rho -\langle v_\varphi \rangle r_{\odot} }{d}\sin\varphi,
\end{equation}
where $d \equiv \sqrt{ \rho^2 + r_{\odot}^2 +  z^2 - 2 \rho\ r_{\odot} \cos\varphi }$ is the distance between the SSB and the black hole. On top of this bulk motion, we add a random velocity component drawn from a 3D Maxwell--Boltzmann distribution with mean $\langle v \rangle_{\rm 3D} = 50$ km/s, equivalent to a line-of-sight velocity spread of $\sigma_v = \sqrt{\pi/8}\, \langle v \rangle_{\rm 3D}$, giving
\begin{equation}
    \label{eq:vel_dist_disk}
    \frac{\dd f_v^{\rm disk}}{\dd\vlos}(\vlos, \vec{r}) = \frac{1}{\sqrt{2\pi} \sigma_v} e^{-\frac{(\vlos - \langle \vlos \rangle)^2}{2\sigma^2_v}}.
\end{equation}
The next subsection presents our semi-analytical framework for predicting the distribution of continuous wave signals from the black hole population described above. We generalize the method developed in Ref.~\cite{Mirasola:2025car} to interpret targeted continuous wave searches for luminous dark photon clouds, allowing for generic cloud evolution and accounting for the frequency spread of the signals. Our approach is also analogous to earlier semi-analytical estimates of the number of detectable signals from scalar and vector superradiance clouds~\cite{Arvanitaki:2014wva, Baryakhtar:2017ngi}, and to the population-synthesis study of scalar clouds around Galactic isolated black holes in Ref.~\cite{Zhu:2020tht}, whose Galactic disk model we adopt above.

\subsection{Strain and frequency distribution}
\label{subsec:strain_and_freq_dist}

For a vector boson with mass $\dpm$ and kinetic mixing coupling $\varepsilon$, the density distribution of a GW signal with strain $h$ and frequency $f$ --- which correspond to the continuous wave template parameters $\lbrace h_0, f_0 \rbrace$ from Sec.~\ref{sec:CWtemplates} --- is obtained by integrating over the black hole distribution of Eq.~\eqref{eq:BH_dist} to get 
\begin{equation}
    \label{eq:dfdhdf}
    \frac{\dd n_{h}}{\dd h\, \dd f}(h, f |\ \dpm, \varepsilon) = \int \dd^3 \vec{r}\ \dd \vlos \dd M \dd \chi \dd \tau \frac{\dd n_{\rm BH}}{\dd \vec{r}\ \dd \vlos \dd M \dd \chi \dd \tau}\ \delta\left[\bar{h}(M, \chi, t, d |\ \dpm, \varepsilon) - h\right] \delta\left[\bar{f}(M, \chi, t, d,v_{\rm los}|\ \dpm, \varepsilon)-f \right].
\end{equation}
For a source at distance $d$, the black hole age at emission of a signal reaching the SSB today is $\tau_e=\tau-d$. Additionally, the continuous wave signals are not emitted during the entire life of the black hole, but only within the lifetime of the specific superradiance cloud level considered, between an initial and final black hole age, $\tau_i$ and $\tau_f$. During this interval, the signal strain, $\bar{h}$, and frequency, $\bar{f}$, time evolutions are given in Eqs.~\eqref{eq:strainevo} and~\eqref{eq:freqevo}, respectively, generically parametrized by a monotonic function of time $F(t)$, with $t=\tau_e-\tau_i=\tau-d-\tau_i$, and $0 \leq t < (\tau_f - \tau_i)$.

The time-evolution function $F(t)$ and the contributing interval $[\tau_i,\tau_f)$ depend on the cloud state and the dominant depletion mechanisms. For negligible kinetic mixing, we consider the 1011 cloud with GW emission only and the 2122 cloud with both GW emission and
self-gravity-mediated transitions. For finite kinetic mixing, we consider the 1011 cloud with both GW and EM emission. Tab.~\ref{tab:vector-emission-intervals} summarizes $F(t)$ and the black hole age interval relevant for continuous wave emission in each case.

We neglect signals emitted between 2122 saturation and the onset of self-gravity equilibrium with 3233, in the interval $[\tausr^{2122},\tausr^{2122}+\tau_{\rm eq}^{2\leftrightarrow 3})$, during which the 2122 cloud depletes predominantly through GW emission. This phase gives a negligible additional contribution due to its short duration compared to the subsequent evolution (see Fig.~\ref{fig:time_evolution}).

In the remainder of this section, we simplify Eq.~\eqref{eq:dfdhdf} by first integrating over the black hole age and velocity in Secs.~\ref{subsec:BHageint} and~\ref{subsec:bhvel_int}, respectively, and then presenting the final resulting signal distribution in Sec.~\ref{subsec:final_strainfreq_dist}.

\begin{table}[t]
\centering
\renewcommand{\arraystretch}{1.6}
\begin{tabular}{|c|c|c|c|}
\hline
Level & Depletion process & Evolution $F(t)$ & Emission age $\tau_e \in [\tau_i, \tau_f)$ \\
\hline
$1011$ & GW & $1+t/\taugw$ & $[\tausr^{1011},\tausr^{2122})$ \\
\hline
$1011$ & GW + EM & $e^{t/\tau_{\rm EM}}+\frac{\tau_{\rm EM}}{\taugw}(e^{t/\tau_{\rm EM}}-1)$ & $[\tausr^{1011},\tausr^{2122})$ \\
\hline
$2122$ & GW + self-gravity & \renewcommand{\arraystretch}{1.4}\begin{tabular}{@{}c@{}}\rule{0pt}{18pt}$\sqrt{2t/\tau_{\rm SG}}$ for $\tau_{\rm SG}\ll t\ll\taugw^2/\tau_{\rm SG}$,\\ $t/\taugw$ for $t\gg\taugw^2/\tau_{\rm SG}$ \rule[-9pt]{0pt}{9pt}\end{tabular} & $[\tausr^{2122}+\tau_{\rm eq}^{2\leftrightarrow 3},\tausr^{2122}+\tau_{\rm end}^{2\leftrightarrow 3})$ \\
\hline
\end{tabular}
\caption{Vector levels included in our continuous wave signal predictions, with their time evolution $F(t)$ [Eq.~\eqref{eq:define_mass_F}] and emission intervals in terms of black hole age. The elapsed time $t$ is measured from the start of the corresponding interval, and $\taugw$ in each row refers to the emitting level. For the 2122 level, we show the two limiting cases of the evolution (see Sec.~\ref{subsec:rates_and_evolution}); the full solution is given in Eq.~\eqref{eq:scalar_auger_implicit}.}
\label{tab:vector-emission-intervals}
\end{table}

\subsubsection{Integrating over the black hole age}
\label{subsec:BHageint}

The first $\delta$-function in Eq.~\eqref{eq:dfdhdf} can be used to perform the integral over the black hole age. We recall that the strain amplitude received by the observer is 
\begin{equation}
    \bar{h}(\tau) = \frac{h_{\rm ref}^s}{F[t(\tau)]}\frac{r_{\rm ref}}{d}, 
\end{equation}
where $h_{\rm ref}^s$ denotes the initial strain at $t=0$, evaluated at a reference distance $r_{\rm ref}$, and $t(\tau)=\tau - d - \tau_i$. Introducing $d_h \equiv r_{\rm ref} h_{\rm ref}^s/h$, the distance at which the initial cloud would produce a strain $h$, the integral over the black hole age gives
\begin{equation}
\label{eq:Itau}
    \int \dd \tau \left[ ...  \right]\delta (\bar{h} - h)= \frac{1}{h\ \dot F(\bar t)} \frac{d_h}{d} \left[ ...  \right]_{\bar{\tau}},
\end{equation}
where $\left[ ...  \right]$ denotes the $\tau$-dependent part of the integrand and the $\delta$-function selects $\bar{t}$ that satisfies $F(\bar{t}) = d_h/d$. For monotonic $F$, there is a unique solution $\bar{t} = F^{-1}(d_h/d)$, fixing the black hole age to  $\bar{\tau} = \bar{t} + d + \tau_i$. For a non-vanishing contribution, $\bar{\tau}$ needs to fall within the boundary of integration. There are multiple conditions on the range of black hole ages that contribute to the ensemble signal, as follows:
\begin{enumerate}
    \item The emission time is limited by the cloud's lifetime, as described in the previous section, $\tau_i \leq \tau_e < \tau_f$.
    \item Recently formed clouds can have a large spin-up rate, outside the range of sensitivity of continuous wave searches. A cutoff on the frequency derivative, $\dot f_e(t) \leq \dot f_{\rm max}$, effectively puts a lower bound on the youngest age of the superradiance clouds that can contribute, 
    \begin{equation}
        \frac{\dot F(t)}{F(t)^2}
        \leq \frac{\dot f_{\rm max}}{f_\mu\Delta_c^s},
        \qquad t=\tau_e-\tau_i,    
    \end{equation}
    where we used $\dot f_e(t)=f_\mu\Delta_c^s\,\dot F(t)/F(t)^2$. This requirement also preferentially removes young clouds whose strain amplitude evolves rapidly over the observation time.
    \item The black hole age is limited by the duration of the black hole formation mechanism, $\taumin \leq \tau \leq \taumax$.
\end{enumerate}
These conditions on the black hole age can be translated into a range of distances at which the black hole can contribute to a given signal strain $h$, via the solution $F(\bar t) = d_h/d$. The first condition is easily imposed, as $0 \leq \bar{t} < (\tau_f - \tau_i)$, giving 
\begin{equation}
    \frac{d_h}{F(\tau_f - \tau_i)} < d \leq d_h,
\end{equation}
where we used $F(0)=1$. The second condition on the maximum spin-up rate imposes an upper limit on the distance
\begin{equation}
    d \sqrt{\dot F(\bar{t})} \leq d_h \sqrt{\frac{\dot f_{\rm max}}{f_\mu\Delta_c^s}} \ ,
\end{equation}
which, for all three cloud evolutions considered here, defines a unique upper distance cut, $d \leq d^{\dot{f}_{\rm max}}$. In the GW-only case, ${d^{\dot{f}_{\rm max}}= d_h\, [\dot f_{\rm max} \tau_{\rm GW}/(f_\mu\Delta_c^s)]^{1/2}}$, while the GW+EM and GW+self-gravity cases have slightly more complicated expressions given in Apps.~\ref{app:kinetic_mixing-time-evolution} and~\ref{app:2122-time-evolution}, respectively. Finally, the requirement $\taumin \leq \tau \leq \taumax$ translates into
\begin{equation}
    \taumin \leq F^{-1}\!\left(\frac{d_h}{d}\right) + d + \tau_i \leq \taumax,
\end{equation}
which can be satisfied in one or multiple distance intervals, here denoted as $[d_{\rm min}, d_{\rm max}]$, for simplicity. For GW emission only, the solutions can be found analytically, with a single interval when $\taumin=0$ and two disjoint intervals for $\taumin>0$. For other cloud evolutions, we determine the allowed distances numerically.

Putting all the time limits together, the range of distances of black holes that contribute to signals at a given strain $h$ is therefore
\begin{equation}
\label{eq:d_range}
    {\rm max} \left\lbrace \frac{d_h}{F(\tau_f - \tau_i)}, d_{\rm min}\right\rbrace \leq d < {\rm min} \left\lbrace d_h, d_{\rm max}, d^{\dot{f}_{\rm max}}\right\rbrace.
\end{equation}
Sources that are too close, below this range, would need to be too old, while sources that are farther, above this range, would need to be too young, to produce the required strain $h$.

\subsubsection{Integrating over the black hole velocity}
\label{subsec:bhvel_int}

We use the second $\delta$-function in Eq.~\eqref{eq:dfdhdf} to integrate over the source's line-of-sight velocity. From Eq.~\eqref{eq:freqevo}, the observed frequency $f$ fixes the relative velocity to
\begin{equation}
    \bar{v}_{\rm los}(\bar t) = \frac{f}{f_e(\bar t)}-1.
\end{equation}
If $\bar{v}_{\rm los}(\bar t)$ lies outside the integration limits, the integral vanishes. Otherwise, we obtain
\begin{equation}
    \label{eq:Ivlos}
    \int_{-v_{\rm esc}-v_{\odot,n}}^{v_{\rm esc}-v_{\odot,n}} \dd\vlos\, [\ldots]\,\delta(\bar f-f) = \frac{1}{f_e(\bar t)}[\ldots]_{\bar v_{\rm los}},
\end{equation}
where $[\ldots]$ denotes the velocity-dependent part of the integrand in Eq.~\eqref{eq:dfdhdf}. For a black hole bound to the Galaxy, the line-of-sight component of its Galactocentric velocity must satisfy $|\vlos+v_{\odot,n}|\leq v_{\rm esc}$, where $v_{\rm esc}$ is the local escape speed and $v_{\odot,n}\equiv\vec v_\odot\cdot(\vec r_\odot-\vec r)/d$ is the Sun's velocity projected along the same direction. We truncate the Gaussian distribution in Eq.~\eqref{eq:vel_dist_disk} using a constant Galactic escape speed of $550$~km/s~\cite{Roche:2024gcl}. However, this cut has a negligible effect.

At fixed strain $h$ and black hole mass and spin, the source distance determines the emitted frequency. Using $F(\bar t)=d_h/d$ and $\Delta_c(t)=\Delta_c^s/F(t)$, Eq.~\eqref{eq:f_emission} becomes
\begin{equation}
    f_e[\bar{t}(d)] = f_\mu\left[1-\Delta_{\rm BH} -\Delta^s_{\rm c} \frac{d}{d_h}\right].
\end{equation}
This relation is independent of the cloud evolution law $F(t)$, which still determines the allowed distance intervals through Eq.~\eqref{eq:d_range}. We evaluate $f_e[\bar t(d)]$ at the endpoints of each interval and account for Doppler broadening and the range of black hole masses and spins to set the frequency grid for the joint strain and frequency distribution.

\subsubsection{Final result for the frequency-strain distribution}
\label{subsec:final_strainfreq_dist}

After the integration over black hole age and velocity as described above, the signal strain-frequency distribution from Eq.~\eqref{eq:dfdhdf} reduces to
\begin{equation}
\label{eq:dfdhdf_2}
    \frac{\dd n_{h}}{\dd \log h\ \dd f}(h,f \mid \dpm,\varepsilon)
    = \int \dd\vec{r}\,\dd M\,\dd\chi\;
    \frac{d_h}{d}
    \frac{1}{f_e(\bar t) \,\dot F(\bar t)}
    \left.
    \frac{\dd n_{\rm BH}}
         {\dd^3\vec{r}\,\dd\vlos\,\dd M\,\dd\chi\,\dd\tau}
    \right|_{\tau=\bar\tau,\,\vlos=\bar v_{\rm los}} ,
\end{equation}
where the volume integral is limited to the allowed range of distances according to Eq.~\eqref{eq:d_range}. This result applies to a generic black hole distribution, where various parameters could be correlated. For concreteness here we will take the population of isolated stellar-mass Galactic black holes described in Sec.~\ref{subsec:BHpopulation}, focusing on the ones in the Galactic disk, which are the most abundant and are still forming in the most recent stages of Galactic evolution and therefore dominate the ensemble signal.

We now specialize to the disk spatial distribution given in Eq.~\eqref{eq:spatial_disk}. To perform the volume integral over black hole position $\vec{r}$, it is convenient to use a frame centered at the SSB and work in spherical coordinates with radius $d$, polar angle $\theta$ and azimuthal angle $\phi$ (measured from the direction pointing away from the Galactic Center). The Galactocentric cylindrical coordinates are related to the SSB-centric coordinates by
\begin{equation}
    \rho = \sqrt{d^2\sin^2\theta + 2 d r_{\odot} \sin\theta\cos\phi + r^2_{\odot}} \qquad \qquad \tan \varphi = \frac{d \sin\theta \sin\phi}{d\sin\theta \cos\phi + r_\odot} \ ,
\end{equation}
and the mean line-of-sight velocity can be rewritten as
\begin{equation}
\label{eq:mean_los_vel_SSB}
    \langle \vlos \rangle(\vec{r}) = \left[ \langle v_\varphi \rangle_{\odot} - \frac{ \langle v_\varphi \rangle r_{\odot} }{\rho} \right]\sin\theta\sin\phi.
\end{equation}
For independent black hole spin and mass distributions $\dd f_\chi/\dd \chi$ and $\dd f_M/\dd M$ respectively, and taking the spatial and velocity distributions from black holes in the disk from Sec.~\ref{sec:disk_dist}, Eq.~\eqref{eq:dfdhdf_2} becomes
\begin{align}
\label{eq:dfdhdf_disk_SSB}
\frac{\dd n_h^{\rm disk}}{\dd \log h\,\dd f}
    &= \frac{x_{\rm disk} N_{\rm BH}\,r_d}{\pi\, z_{\rm max}}
    \int \dd M\,\dd\chi\,
    \frac{\dd f_\chi}{\dd \chi}  \frac{\dd f_M}{\dd M} \frac{\dd f_\tau}{\dd\tau}\, \tilde{d}_h
    \int  \dd\tilde{d}\,
    \frac{\tilde{d}}{f_e(\bar{t})\,\dot{F}(\bar{t})}
    \int_0^{\cos\theta_{\rm m}}
    \dd \cos\theta
    \int_0^\pi \dd\phi\,
    e^{-\tilde{\rho}}
    \left.\frac{\dd f_v^{\rm sym}}{\dd\vlos}
    \right|_{\bar{v}_{\rm los}(\bar{t})} \ ,
\end{align}
assuming black hole spin, mass, and age distributions that are constant in time. Here, $\tilde{d}\equiv d/r_d$, $\tilde{d}_h\equiv d_h/r_d=h_{\rm ref}^s/h$, and $\tilde{\rho}\equiv\rho/r_d$, with $r_{\rm ref}=r_d$ for the disk population. The distance integral extends over the distances allowed by Eq.~\eqref{eq:d_range}, while $\cos\theta_{\rm m} = \min\{1,\,z_{\rm max}/(r_d\tilde{d})\}$. We have used the symmetry of the integrand under $\theta \to \pi - \theta$ to restrict the integral to $\theta < \pi/2$. The mean line-of-sight velocity of Eq.~\eqref{eq:mean_los_vel_SSB} changes sign under $\phi \to 2\pi-\phi$, $\langle \vlos\rangle \to -\langle \vlos\rangle$, while the rest of the integrand is symmetric. We have therefore reduced the integration range over $\phi$ to $[0,\pi)$ by introducing the symmetrized velocity distribution,
\begin{equation}
    \label{eq:vel_dist_disk_sym}
    \frac{\dd f^{\rm sym}_v}{\dd \vlos}(\vlos, \vec{r}) \equiv \frac{1}{2}\left[\frac{\dd f_v^{\rm disk}}{\dd\vlos}(\vlos, \vec{r}) + \frac{\dd f_v^{\rm disk}}{\dd\vlos}(-\vlos, \vec{r}) \right]
    = \frac{1}{2\sqrt{2\pi}\,\sigma_v}\left[e^{-\frac{(\vlos - \langle \vlos \rangle)^2}{2\sigma^2_v}} + e^{-\frac{(\vlos + \langle \vlos \rangle)^2}{2\sigma^2_v}}\right].
\end{equation}
At each distance, the observed strain fixes $\bar{t}=F^{-1}(d_h/d)$ [see the discussion below Eq.~\eqref{eq:Itau}], while the observed frequency fixes the line-of-sight velocity to $\bar{v}_{\rm los}(\bar{t})=f/f_e(\bar{t})-1$.

In the thin-disk approximation, $z_{\rm max} \ll r_d$ and $\theta \simeq \pi/2$, the integral further simplifies to
\begin{align}
\label{eq:dfdhdf_disk_2_SSB}
    \frac{\dd n_h^{\rm disk}}{\dd \log h\,\dd f}
    &= \frac{x_{\rm disk} N_{\rm BH}}{\pi}
    \int \dd M\,\dd\chi\,
    \frac{\dd f_\chi}{\dd \chi}  \frac{\dd f_M}{\dd M} \frac{\dd f_\tau}{\dd\tau}\,\tilde{d}_h
    \int \dd\tilde{d}\,
    \frac{1}{f_e(\bar{t})\,\dot{F}(\bar{t})}
    \int_0^\pi \dd\phi\,
    e^{-\tilde{\rho}}
    \left.\frac{\dd f_v^{\rm sym}}{\dd\vlos}
    \right|_{\bar{v}_{\rm los}(\bar{t})}.
\end{align}

\begin{figure}[t!]
    \centering
    \includegraphics[width=\textwidth]{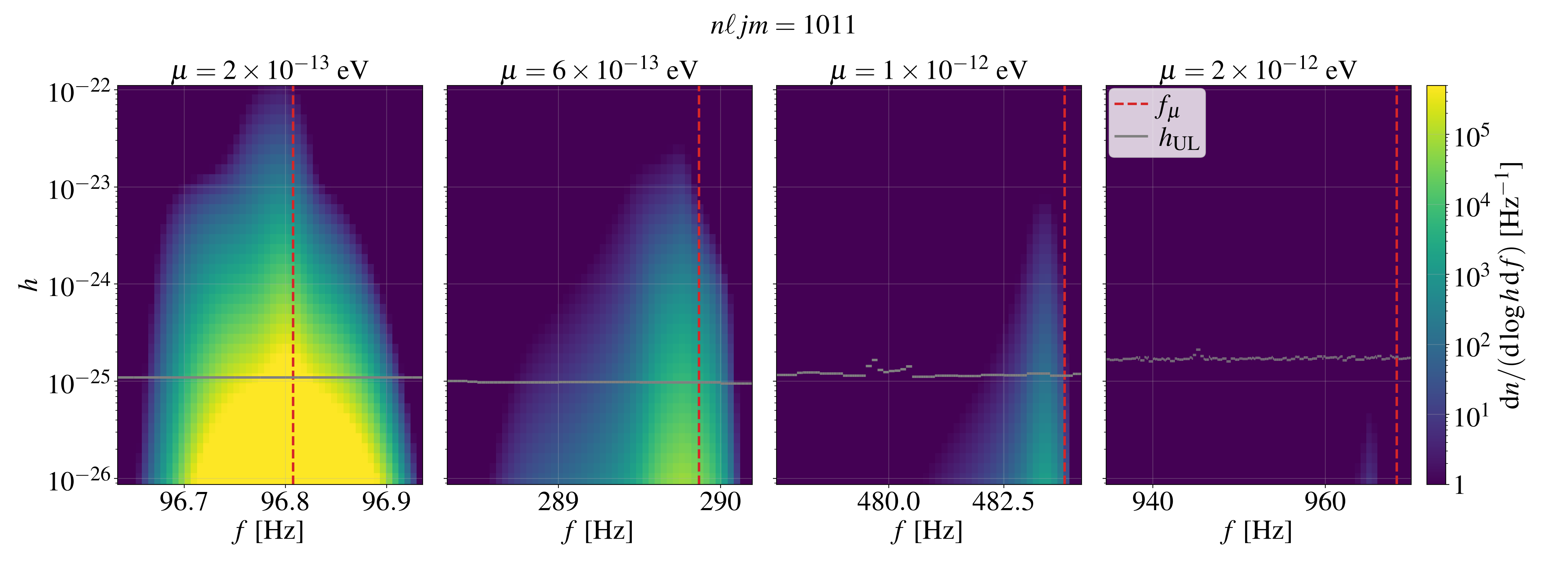}
    \includegraphics[width=\textwidth]{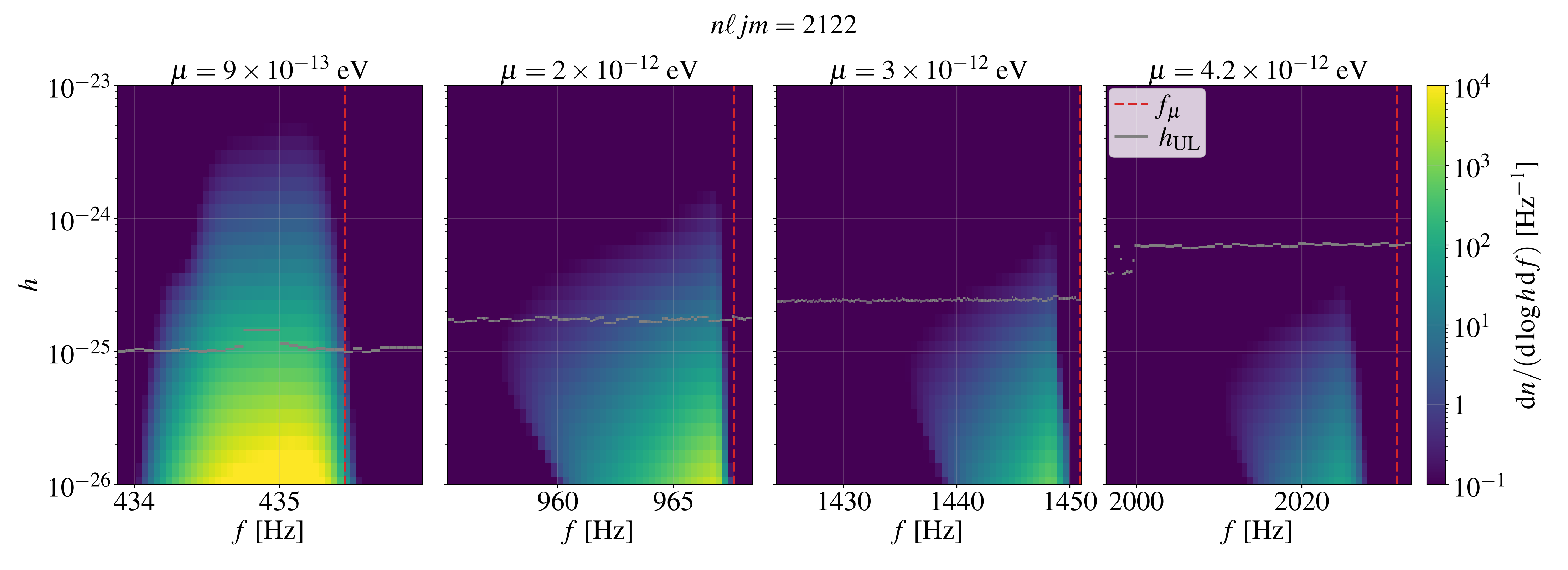}
    \caption{Expected event number density distributions as a function of strain $h$ and frequency $f$ [Eq.~\eqref{eq:dfdhdf_disk_2_SSB}] for 1011 (top row) and 2122 (bottom row) clouds, each for four vector boson masses. For illustration, we use the Salpeter black hole population with $\chi_{\rm max} = 1$ (see Tab.~\ref{tab:bh_pop_parameters}). The 2122 distributions include depletion by self-gravity; kinetic mixing is not included. Notice the different $h$ and color-bar ranges, as well as the different choice of masses in the two rows, since the two levels contribute at different values of $\alpha$. The vertical red dashed line denotes the bare frequency $f_\mu = \mu/\pi$, while the horizontal gray segments indicate the strongest strain upper limit in each frequency bin. At fixed boson mass, the frequency spread arises from both Doppler broadening and gravitational corrections to the boson's energy. The latter increase with $\alpha$, so that lower frequencies preferentially probe heavier black holes. See the main text for a discussion of the shape of these distributions.}
    \label{fig:strain_freq_dist}
\end{figure}

Fig.~\ref{fig:strain_freq_dist} shows the expected 2d event density distribution of Eq.~\eqref{eq:dfdhdf_disk_2_SSB} for a Salpeter black hole population with $\chi_{\rm max} = 1$ and only gravitational coupling, for the $m=1$ and $m=2$ levels and for four choices of vector boson masses each. The same result but for the GWTC-5.0 Default BBH population is shown in Fig.~\ref{fig:strain_freq_dist_lvk} in App.~\ref{app:bhpop_comp}. The signal spread in frequency is not centered at the bare frequency $f_{\mu}$ set by the boson mass (red vertical line in the figure), because the gravitational binding energy of the clouds always shifts it to smaller values, while the Doppler correction can take either sign. This displacement increases with boson mass for a fixed black hole mass distribution, as larger values of $\alpha$ enhance the gravitational frequency shift relative to Doppler broadening. For the 2122 signal distributions, shown in the bottom row of Fig.~\ref{fig:strain_freq_dist}, the signal density decreases at small $h$, particularly toward lower frequencies. This is due to the finite duration of the self-gravity equilibrium phase. At fixed boson mass, heavier black holes preferentially contribute at lower frequencies and produce more strongly bound clouds with shorter equilibrium lifetimes.
Consequently, reaching smaller strains before the end of equilibrium requires increasingly large source distances, where the Galactic black hole density is exponentially suppressed. In this low-strain regime, below current detector sensitivity, extragalactic sources could provide a comparatively larger contribution~\cite{Blas:2026jza}. 

\begin{figure}[t!]
    \centering
    \includegraphics[width=\textwidth]{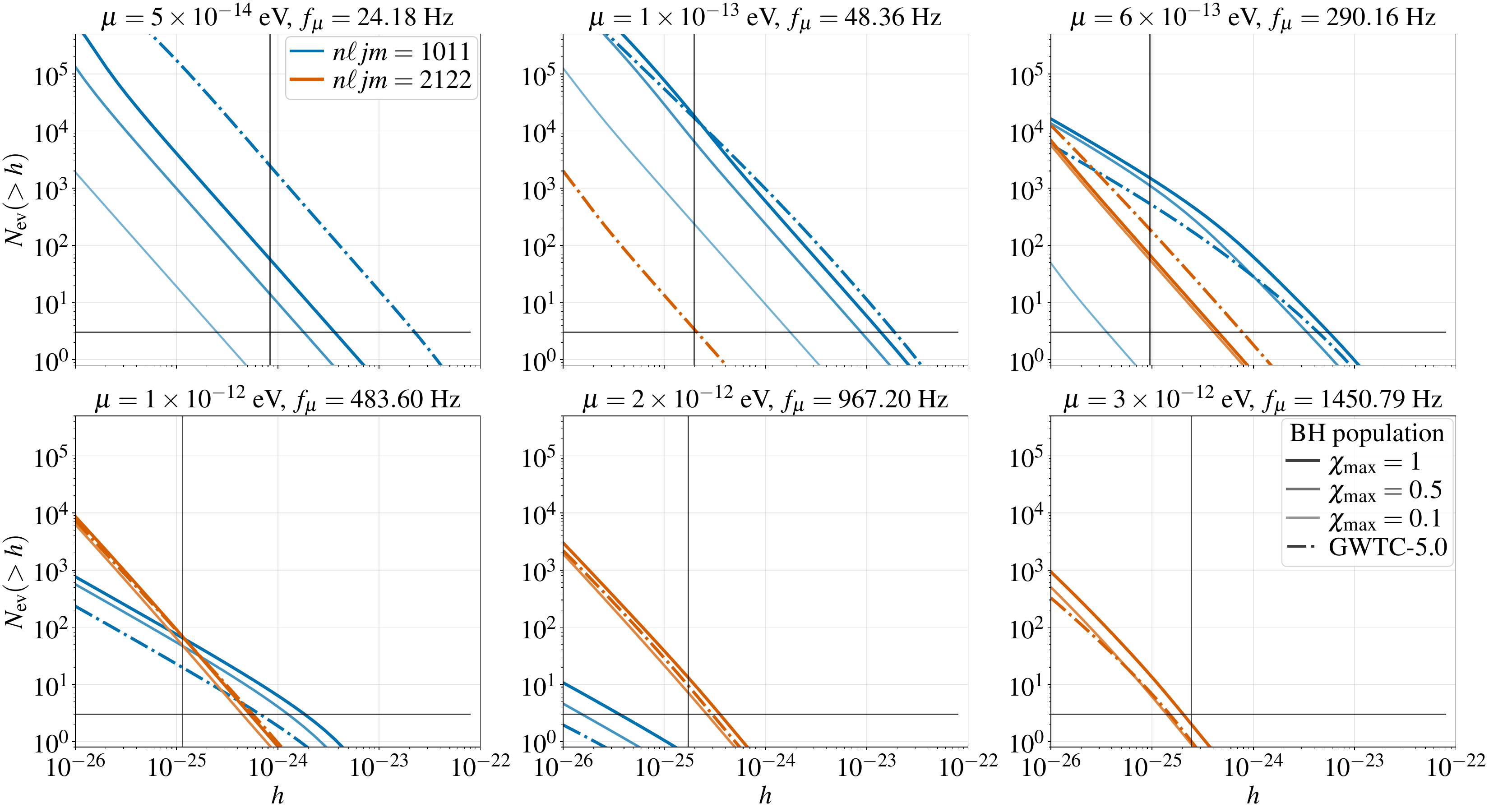}
    \caption{Expected number of events above a given strain $h$ for a dark photon with negligible kinetic mixing, assuming all signals are at the bare frequency $f_\mu = \mu/\pi$, for six representative boson masses across the LVK frequency band. Blue lines show the fastest-growing $m=1$ level and orange lines the $m=2$ level, including self-gravity. Line shades and styles correspond to the black hole populations of Tab.~\ref{tab:bh_pop_parameters}. The first level dominates at small masses (small $\alpha$ for a fixed black hole mass distribution) and is suppressed at larger masses (large $\alpha$), owing to its rapid depletion on Galactic timescales. The second level grows and depletes more slowly at the same $\alpha$, increasing its relative contribution at larger masses. The $\chi_{\rm max}=0.1$ population does not appear within the plotted range at the three larger masses (bottom row) for the first level and for any mass for the second level. Vertical gray lines denote the strongest existing $95\%$ CL strain upper limit at each bare frequency~\cite{Steltner:2023cfk, McGloughlin:2025eso, KAGRA:2022dwb, LIGOScientific:2026plm}, and horizontal gray lines at $N_{\rm ev}=3$ the threshold for observing at least one signal with $95\%$ probability.}
\label{fig:strain_dist_bhtypes}
\end{figure}

In an actual search, the strain sensitivity is frequency dependent, $h^{\rm CL}(f)$. However, typically, for a given boson mass, the frequency spread of the distribution above is small compared to changes in $h^{\rm CL}$, as shown by the gray horizontal lines in Fig.~\ref{fig:strain_freq_dist} --- neglecting the small changes in sensitivity among neighboring bins. Therefore, it is convenient to also consider the simplified 1d strain distribution, by neglecting the Doppler shift and the boson energy corrections to the continuous wave frequency, taking $\bar{f} \simeq f_\mu$. In this case, after integrating Eq.~\eqref{eq:dfdhdf_disk_2_SSB} over $f$, one finds~\cite{Mirasola:2025car},
\begin{align}
    \label{eq:dfdhdf_disk_nof_SSB}
    \frac{\dd n_h^{\rm disk}}{\dd \log h}
    &= \frac{x_{\rm disk} N_{\rm BH}}{\pi}
    \int \dd M\,\dd\chi\,
    \frac{\dd f_\chi}{\dd \chi}  \frac{\dd f_M}{\dd M}
    \frac{\dd f_\tau}{\dd\tau}\,\tilde{d}_h
    \int \dd\tilde{d}\,
    \frac{1}{\dot{F}(\bar{t})}
    \int_0^\pi \dd\phi\,e^{-\tilde{\rho}} .
\end{align}
The cumulative of this signal strain distribution gives the expected number of observable events above a given strain, $N_{\rm ev}(> h) = \int_h^\infty \dd h'\, (\dd n_h^{\rm disk}/ \dd h')$, shown in Fig.~\ref{fig:strain_dist_bhtypes} for six different boson masses and four choices of black hole populations, for both the $m=1$ and $m=2$ clouds. As expected, lowering the maximum spin allowed for black holes ($\chi_{\rm max}$) decreases the number of events, at all boson masses. The $\chi_{\rm max} = 0.1$ distribution can still have a significant number of events above current sensitivity at intermediate masses for the 1011 level, but shows no signals above $h = 10^{-26}$ for the 2122 level. The choice of black hole mass distribution, which varies between the Salpeter and GWTC-5.0 models, mostly affects the smallest boson masses, for which heavier black holes provide larger $\alpha$ systems and produce more signals. Further choices of black hole population parameters are shown in Fig.~\ref{fig:strain_dist_bhtypes_wIsoPeak} in App.~\ref{app:bhpop_comp}.

App.~\ref{app:bhpop_comp} also shows the effect of including a finite thickness for the spatial disk distribution --- see Fig.~\ref{fig:strain_dist_disk_thickness}. Larger thicknesses decrease the number of expected events at small $\alpha$, when a fraction of the Galactic black hole volume is below threshold. However, we find that even a disk half-height of $z_{\rm max} = 900$ pc does not change our conclusion on the range of vector boson masses excluded. For the same reason, our results are only marginally sensitive to the chosen disk size $r_d = 2.15$ kpc.

\section{Results}
\label{sec:results}

This section combines existing upper limits on continuous wave strains described in Sec.~\ref{sec:CWtemplates}, with our prediction for the Galactic superradiance ensemble continuous wave signal, described in Secs.~\ref{subsec:BHpopulation} and~\ref{subsec:strain_and_freq_dist}, to constrain vector boson parameters. In Sec.~\ref{subsec:setting_constraints}, we describe how we set constraints and present our results. In Sec.~\ref{subsec:BH_spin_status}, we review other constraints on dark photons.

\subsection{Setting constraints on boson parameters}
\label{subsec:setting_constraints}

\begin{figure}[t!]
    \centering
    \includegraphics[width=0.7\linewidth]{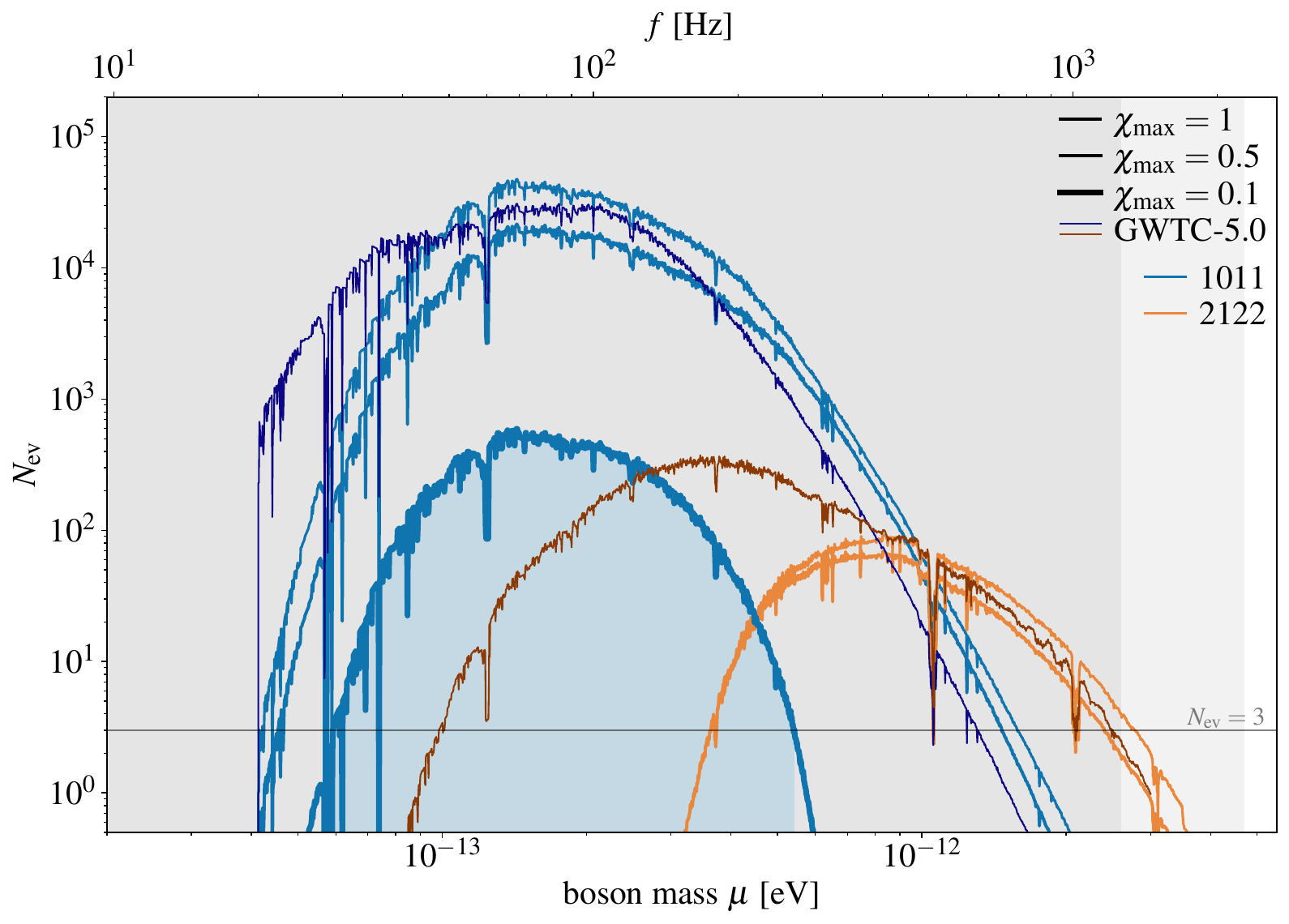}
    \caption{Expected number of continuous wave signals in LVK O3 and O4a searches~\cite{Steltner:2023cfk, McGloughlin:2025eso, KAGRA:2022dwb, LIGOScientific:2026plm} vs.\ boson mass for the $n\ell jm=1011$ (blue) and $n\ell jm=2122$ (orange) levels, for negligible kinetic mixing. We use $8.5\times10^7$ disk black holes with four mass-spin models listed in Tab.~\ref{tab:bh_pop_parameters}: the Salpeter mass distribution $\propto M^{-2.35}$ between $M_{\rm min}=5\,M_\odot$ and $M_{\rm max}=20\,M_\odot$, with flat spin up to (thinnest to thickest) $\chi_{\rm max}=1$, $0.5$ and $0.1$ and one of the LVK black hole population models from the GWTC-5.0, Default BBH (darker shades)~\cite{LIGOScientific:2026ctl}. At each frequency, the most sensitive continuous wave search is used. The top axis shows the approximate GW frequency for each mass. The gray horizontal line marks our adopted exclusion threshold, $N_{\rm ev}=3$. The blue shaded region spans the boson masses excluded by the pessimistic $\chi_{\rm max}=0.1$ population, from its $m=1$ level alone. The darker gray shaded region corresponds to the masses excluded by GW-event spins via levels with $m \leq 2$; the lighter gray shaded region shows those excluded by X-ray binary spins alone (valid for $\varepsilon \lesssim 10^{-12}$), also via $m\leq 2$ and without the near-extremal Cyg X-1 and GRS 1915+105 spins (conservative ranges as discussed in Sec.~\ref{subsec:BH_spin_status}).}
\label{fig:proj_Nev}
\end{figure}

The LVK searches typically provide upper limits on the continuous wave strain compatible with the observation in a set of frequency bins, $\lbrace f_i, h^{\rm CL}_i\rbrace$,\footnote{We denote with $f_i$ the lower edge of the frequency bin, such that the $i$-th bin covers the frequency range $[f_i, f_{i+1})$.} at a given confidence level (CL). At fixed boson mass and coupling $(\dpm, \varepsilon)$, the signal strain-frequency distribution corresponding to a population of black holes [see Eq.~\eqref{eq:dfdhdf_2} for the generic expression and Eq.~\eqref{eq:dfdhdf_disk_2_SSB} for the one from Galactic disk black holes used in this analysis] can be used to estimate the number of expected events above the strain upper limit in a given frequency bin $[f_i,f_{i+1})$ as
\begin{align}
    \label{eq:nev}
    N^i_{\rm ev}(\dpm, \varepsilon; \theta_{\rm bh}) = \int_{\log h^{\rm CL}_i}^{\infty} \dd \log h \int_{f_{i}}^{f_{i+1}} \dd f \frac{\dd n_h^{\rm disk}}{\dd \log h \dd f}(h, f \mid \dpm, \varepsilon; \theta_{\rm bh})\ ,
\end{align}
where $\theta_{\rm bh}$ labels a specific black hole population used to compute the strain-frequency distribution. Given the uncertainties in the black hole population model, we vary $\theta_{\rm bh}$ over a set of different assumptions listed in Tab.~\ref{tab:bh_pop_parameters}. The total number of expected events, for each set of boson parameters and population choice, is given by the sum over frequency bins,
\begin{align}
    \label{eq:nev_tot}
    N_{\rm ev}(\dpm, \varepsilon; \theta_{\rm bh}) = \sum_{i=1}^{n_f} N^i_{\rm ev}(\dpm, \varepsilon; \theta_{\rm bh})
\end{align}
where $n_f$ is the number of frequency bins. The Poisson-statistic limit of observing at least one continuous wave signal with $95\%$ probability is $N_{\rm ev} \geq 3$; we use this as a threshold to exclude the corresponding boson parameters. The resulting expected number of events for negligible kinetic mixing is shown as a function of boson mass in Fig.~\ref{fig:proj_Nev}.

\begin{figure}[t!]
    \centering
    \includegraphics[width=0.7\linewidth]{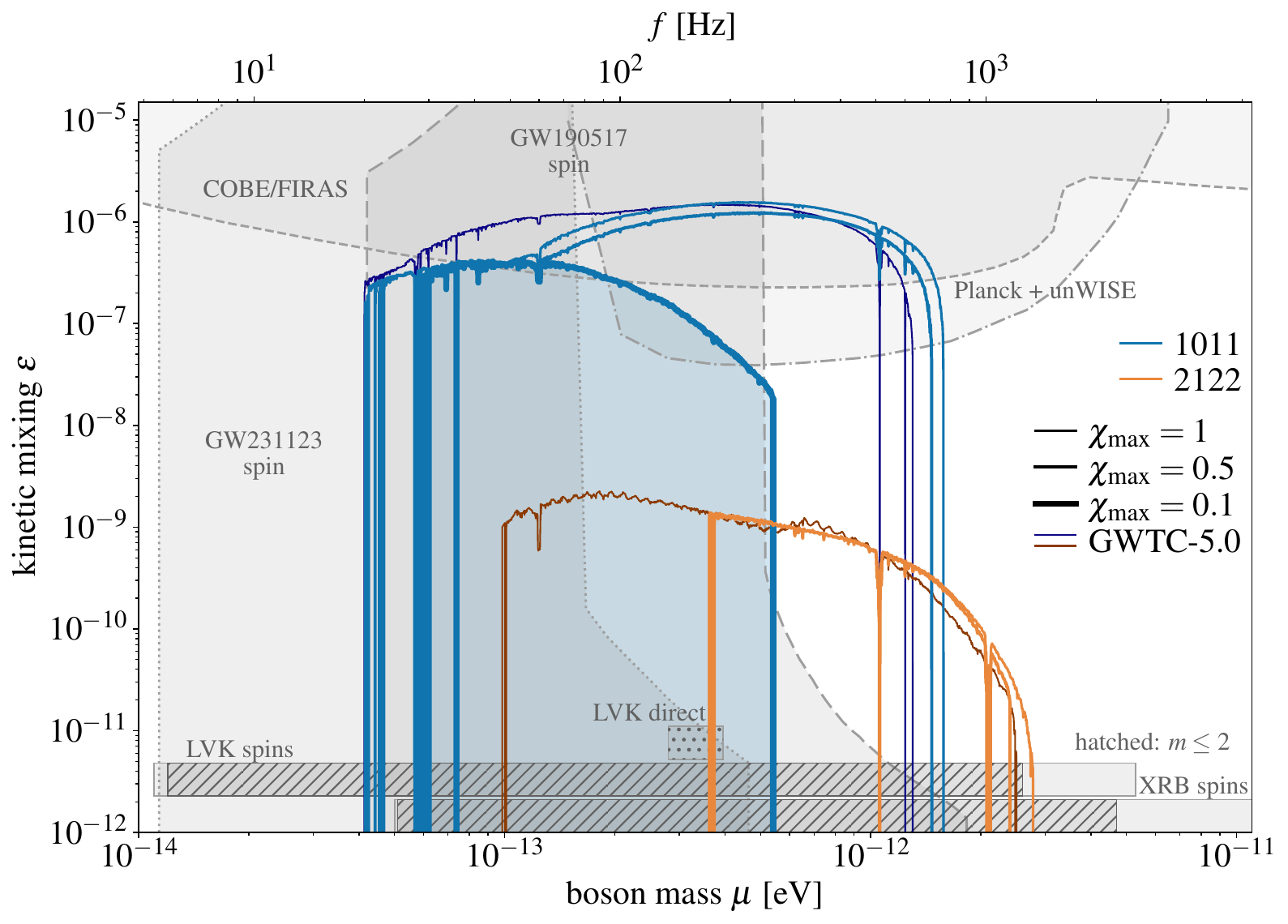}
    \caption{Region of dark photon mass $\mu$ and kinetic mixing coupling $\varepsilon$ with detectable continuous wave signals, using the same black hole population models and color coding as in Fig.~\ref{fig:proj_Nev}. Solid colored lines enclose the regions with $N_{\rm ev}\geq 3$ expected events in existing continuous wave searches~\cite{Steltner:2023cfk, McGloughlin:2025eso,KAGRA:2022dwb,LIGOScientific:2026plm} for vector superradiance clouds in the 1011 level (blue) and 2122 level (orange). The light blue region is the parameter space excluded by the pessimistic $\chi_{\rm max} = 0.1$ population, from its 1011 level alone. Gray shaded regions denote existing constraints on kinetic mixing. Large values of $\varepsilon$ are excluded by the conversion of cosmic microwave background (CMB) photons into dark photons, through spectral distortions (COBE/FIRAS)~\cite{Caputo:2020bdy, Arsenadze:2024ywr, Chluba:2024wui} and anisotropies (Planck+unWISE)~\cite{McCarthy:2024ozh}, while small values of $\varepsilon$ are excluded over specific mass ranges by superradiance bounds from black hole spin measurements of the LVK merger events GW231123 and GW190517, extended to finite kinetic mixing~\cite{Aswathi:2025nxa}. The gray shaded horizontal bands at the bottom denote the excluded range of masses from spin measurements of merger events~\cite{Aswathi:2025nxa, LIGOScientific:2025brd, LIGOScientific:2026hex} (LVK spins) and from X-ray binaries~\cite{Baryakhtar:2017ngi} (XRB spins). In the horizontal bands, the hatched part shows the conservative ranges of Sec.~\ref{subsec:BH_spin_status}, which restrict the spin-down to levels with $m \leq 2$, and, for X-ray binaries, omit Cyg X-1 and GRS 1915+105. The dotted band (LVK direct) shows exclusion from follow-up searches on remnants of GW250114 and GW250207~\cite{LIGOScientific:2026hex}.}
\label{fig:proj_eps}
\end{figure}

Constraining the vector parameter space and assessing the impact of black hole population uncertainties require evaluating
$N_{\rm ev}$ in Eq.~\eqref{eq:nev_tot} for many choices of
$(\mu,\varepsilon)$ and $\theta_{\rm bh}$. To avoid the computational cost of evaluating a high-dimensional integral many times, we use the following approximation. We compute the 2d strain-frequency distribution only once, for a reference choice of black hole population and kinetic mixing value $\varepsilon^{\rm ref}$. Then, we use the computationally efficient 1d distribution from Eq.~\eqref{eq:dfdhdf_disk_nof_SSB} to scan over $\varepsilon$ and choices of $\theta_{\rm bh}$. The relation between the distribution at generic ($\varepsilon, \theta_{\rm bh}$) and the reference one defines the strain-dependent weights $w(h\mid \dpm, \varepsilon; \theta_{\rm bh})$,
\begin{equation}
\label{eq:dndf_weights}
    \frac{\dd n_h^{\rm disk}}{\dd \log h}(h\mid \dpm, \varepsilon; \theta_{\rm bh}) = w(h\mid \dpm, \varepsilon; \theta_{\rm bh}) \frac{\dd n_h^{\rm disk}}{\dd \log h}(h\mid \dpm, \varepsilon^{\rm ref}; \theta^{\rm ref}_{\rm bh}) \ .
\end{equation}
We approximate the joint distribution by reweighting the reference distribution at each strain $h$. This preserves the frequency distribution at fixed strain while allowing the strain distribution to vary with $\varepsilon$ and $\theta_{\rm bh}$. The expected number of events is then
\begin{align}
    \label{eq:nev_general}
    N_{\rm ev}(\dpm, \varepsilon; \theta_{\rm bh}) \simeq \sum_{i=1}^{n_f}\int_{\log h^{\rm CL}_i}^{\infty} \dd \log h\ w(h\mid \dpm, \varepsilon; \theta_{\rm bh}) \int_{f_{i}}^{f_{i+1}} \dd f \frac{\dd n_h^{\rm disk}}{\dd \log h\, \dd f}(h, f \mid \dpm, \varepsilon^{\rm ref}; \theta^{\rm ref}_{\rm bh}).
\end{align}
More rigorously, one could obtain the number of events, for a given search, by integrating the strain-frequency distribution weighted by the detection probability at each strain and frequency bin.

The role of the frequency distribution is particularly simple in the limit where the search covers the full signal bandwidth at fixed boson mass and the strain upper limit is constant across it, $h_i^{\rm CL}=h^{\rm CL}$. In this limit, summing over frequency bins in Eq.~\eqref{eq:nev_general} recovers the one-dimensional strain distribution, giving
\begin{align}
    \label{eq:nev_smoothhCL}
    N_{\rm ev}(\dpm, \varepsilon; \theta_{\rm bh}) =
    \int_{\log h^{\rm CL}}^{\infty}\dd \log h  \frac{\dd n_h^{\rm disk}}{\dd \log h}(h \mid \dpm, \varepsilon; \theta_{\rm bh}) \ .
\end{align}
In practice, the strain upper limits vary across frequency bins, and some bins have no reported limit. We therefore use Eq.~\eqref{eq:nev_general} to account for both the displacement of the signals from $f_\mu$ and their spread across bins.

The reference strain distribution must be nonzero wherever the target distribution contributes to the event count. We take $\varepsilon^{\rm ref}=0$ throughout. For the Salpeter populations, we use the model with $5\leq M/M_\odot\leq20$ and $\chi_{\rm max}=1$ as the reference for all spin cutoffs. For the GWTC-5.0 Default BBH model, which extends to higher black hole masses, we compute a separate reference distribution.

Applying this prescription to the O3 and O4a strain upper limits~\cite{Steltner:2023cfk, McGloughlin:2025eso, KAGRA:2022dwb, LIGOScientific:2026plm} described in Sec.~\ref{sec:CWtemplates}, we obtain the event counts at negligible kinetic mixing shown in Fig.~\ref{fig:proj_Nev} and the exclusion contours in the $(\mu,\varepsilon)$ plane shown in Fig.~\ref{fig:proj_eps}. Our pipeline and pre-computed signal distributions are publicly available --- see Sec.~\ref{sec:conclusions}.

Fig.~\ref{fig:proj_Nev} shows the number of expected events from Eq.~\eqref{eq:nev_general} as a function of dark photon mass $\mu$ at $\varepsilon=0$, for four different choices of black hole populations. We include signals from the first two superradiant levels. The most optimistic predictions come from the GWTC-based model and the Salpeter model with $\chi_{\rm max} = 1$. In these cases, up to tens of thousands of events from the 1011 level alone are above current sensitivity, peaking at $\mu \simeq 1.5 \times 10^{-13}$ eV. For the 1011 level, the Salpeter population with $\chi_{\rm max}=1$ and the GWTC-5.0 Default BBH population give similar low-mass edges, close to the lower end of the search band at $20$~Hz. For the 2122 level, the expected count peaks at nearly 100 events around $\mu\simeq8\times10^{-13}$~eV for the Salpeter population with $\chi_{\rm max}=1$, and at a few hundred events around $\mu\simeq3\times10^{-13}$~eV for the GWTC-5.0 Default BBH population. The latter extends to lower boson masses because it includes black holes heavier than $20\,M_\odot$, for which $\alpha$ is larger at fixed $\mu$ and the 2122 level grows more rapidly. For the Salpeter population, lowering $\chi_{\rm max}$ from 1 to 0.5 roughly halves the peak number of 1011 signals. For $\chi_{\rm max}=0.1$, the peak falls to a few hundred events, and only the 1011 level reaches the exclusion threshold. For this conservative population, the masses satisfying $N_{\rm ev}\geq3$ span $5.9\times10^{-14}$ to $5.4\times10^{-13}\,\mathrm{eV}$, with a few narrow gaps within the shaded range in Fig.~\ref{fig:proj_Nev}, due to weaker strain upper limits at certain frequencies. Additional choices of $\chi_{\rm max}$ are shown in App.~\ref{app:bhpop_comp}, Fig.~\ref{fig:proj_Nev_more}. Among the Salpeter populations considered, only the model with $\chi_{\rm max}=0.05$ predicts fewer than three events at every boson mass. Fig.~\ref{fig:proj_Nev_more} also includes results for a toy population of black hole merger remnants, which we represent as $4\times 10^4$ black holes with a Salpeter mass distribution in the range $[5,20] \ M_\odot$ and flat spin distribution between $[0.6,0.8]$ (see the discussion in Sec.~\ref{subsec:BHpopulation}). The remnants population could produce up to about 30 events from the 1011 cloud. 

In comparison, searches looking for the stochastic GW background from vector clouds using LVK O1 and O2 data exclude vector boson masses $0.8\times10^{-13}\,{\rm eV}\leq\mu\leq6\times10^{-13}\,{\rm eV}$ at 95\% credibility for isolated-black-hole spins uniform in $[0,1]$, and a narrower range around $10^{-13}$\,eV for maximum spins as low as $\sim0.2$~\cite{Tsukada:2020lgt}. The analysis includes both the $m=1$ and $m=2$ levels. Self-gravity could reduce the predicted background at larger boson masses, where the $m=2$ contribution becomes important, although the $m=1$ level generally dominates in the most sensitive part of the LIGO band~\cite{Tsukada:2020lgt}.

Our predictions for the 2122 signals use relativistic GW emission rates and leading-order self-gravity-mediated absorption rates. To estimate the resulting uncertainty in the expected event counts and excluded boson mass range, we increase the self-gravity absorption rate by an $\alpha$-independent factor of two --- see Sec.~\ref{subsec:higher_levels}. For the Salpeter population with $\chi_{\rm max} =1$, this suppresses the number of events by a factor of $\sim 3$ across most of the mass range and reduces the maximum excluded boson mass by a factor of $\sim 1.3$. The low-mass edge remains essentially unchanged, as it is primarily determined by the long growth
timescale of the 2122 level at small $\alpha$. This estimate is likely conservative, particularly for $\mu\lesssim 7\times10^{-13}\,\mathrm{eV}$, where the signals are dominated by systems with $\alpha\lesssim 0.1$, for which we expect smaller relativistic corrections.

Fig.~\ref{fig:proj_eps} shows the regions with $N_{\rm ev}\geq3$ for each of the four black hole populations in Fig.~\ref{fig:proj_Nev}. The light blue shading indicates our conservative exclusion for the Salpeter population with $\chi_{\rm max}=0.1$. For the 1011 level, the range of masses excluded is independent of the kinetic mixing below approximately $10^{-8}$, while the shape at larger values of $\varepsilon$ depends on the typical gravitational coupling $\alpha$ that contributes to the ensemble signal, which determines whether GW or EM dominates the cloud depletion. For the 2122 level, we impose a stronger requirement for $\varepsilon$ not to disrupt the evolution, such that a plasma of charged particles is never produced (Sec.~\ref{sec:kinetic_mixing}). This is why the orange 2122 curves do not reach larger $\varepsilon$; the exclusion likely extends to larger kinetic mixing, which motivates better modeling of the electromagnetic emission from 2122 clouds.

The impact of signal crowding~\cite{Zhu:2020tht} on the sensitivity of continuous wave searches was investigated in Ref.~\cite{Pierini:2022wgc}, which found sensitivity losses of at most a few percent for the boson cloud populations considered there. Although some of our black hole population models predict substantially larger numbers of detectable signals, earlier, less sensitive searches would have been subject to reduced crowding, since the number of detectable signals scales approximately as $N_{\rm ev}\propto (h^{\rm CL})^{-2}$. While dedicated injection studies would be needed to establish the robustness of all the continuous wave search pipelines included here, we consider it unlikely that signal crowding alone could have prevented a detection.

\subsection{Overview of other dark photon constraints}
\label{subsec:BH_spin_status}

There are several other methods to search the dark photon parameter space that we test through continuous waves. These include superradiance searches: black hole spin measurements, targeted GW searches, stochastic GW searches; Ref.~\cite{Aswathi:2026fej} gives an overview of these constraints and their systematic uncertainties. In addition, non-superradiance, cosmological searches can be done by searching for photon-to-dark-photon conversion after recombination and in large-scale structure~\cite{Mirizzi:2009iz, Caputo:2020bdy, Arsenadze:2024ywr, McCarthy:2024ozh}.

Since superradiance extracts a large amount of angular momentum from the black hole, measurements of black hole spins can be used to constrain the boson parameter space~\cite{Arvanitaki:2009fg, Arvanitaki:2010sy, Pani:2012vp, Baryakhtar:2017ngi}. The spins of black holes in X-ray binaries, measured with the continuum-fitting method (reviewed in Ref.~\cite{McClintock:2013vwa}) for Cyg X-1~\cite{Gou:2013dna}, GRS 1915+105~\cite{McClintock:2006xd, Reid:2014ywa}, LMC X-1~\cite{Gou:2009ks}, M33 X-7~\cite{Liu:2008tk, 2010ApJ...719L.109L} and GRO J1655-40~\cite{Shafee:2005ef}, exclude $5\times10^{-14}\lesssim\mu\lesssim2\times10^{-11}$\,eV at $2\sigma$ for a vector without significant kinetic mixing~\cite{Baryakhtar:2017ngi}; Cyg X-1 sets both ends.
The spins of the primary black holes in LVK merger events, GW231123~\cite{LIGOScientific:2025rsn} and GW190517~\cite{LIGOScientific:2020ibl} as analyzed in Ref.~\cite{Aswathi:2025nxa}, GW241011~\cite{LIGOScientific:2025brd}, and GW240515, GW241113 and GW241225\_082815~\cite{LIGOScientific:2026hex}, exclude $1.1\times10^{-14}\lesssim\mu\lesssim5.3\times10^{-12}$\,eV at 90\% confidence for a black hole age of $10^5$\,yr from formation or last spin-up before binary interactions become important, which these analyses neglect;
the lower end is set by GW231123 and the upper end by GW241011. 

The two ends of each excluded range have different dependencies on the measured parameters. The lower end follows from requiring the cloud to grow to saturation, so it depends directly on the assumed black hole age but only weakly on the measured spin; level mixing induced by a binary companion, which can slow down or shut off superradiant growth, does not affect the $\ell=0$ vector level at the perturbative level. The upper end is set by the superradiance condition, so it is sensitive to the measured spin but not to the age. The upper end also relies on spin-down by levels with higher angular momentum (up to $m=5$ for Cyg X-1 and GRS 1915+105~\cite{Baryakhtar:2017ngi}, and, by our estimate, $m=4$ for GW241011). As we show in Sec.~\ref{subsec:higher_levels}, levels with $m\geq3$ are increasingly affected by self-gravity. 

Each type of spin measurement carries its own systematics; Ref.~\cite{Aswathi:2026fej} reviews them in the context of superradiance, and Ref.~\cite{Witte:2024drg} those of X-ray binary spins. Continuum fitting of X-ray binaries assumes that the disk exerts no stress at its inner edge; a nonzero stress can mimic a higher spin by adding dissipation near the inner edge. This affects only the upper end of the exclusion. Earlier simulations find a stress of a few percent that does not grow with spin~\cite{Shafee:2008mm, Penna:2010hu}, and a spin bias that decreases with spin, from $\Delta\chi\sim0.1$--$0.2$ at $\chi=0$ to $\lesssim0.03$ at $\chi=0.9$ for high inclinations~\cite{Kulkarni:2011cy, Zhu:2012vf}. Recent simulations instead find a stress that grows with spin, with the angular momentum of the flow dropping by up to $\approx12\%$ at $\chi=0.9$~\cite{Rule:2026tny}. The continuum fit of M33 X-7 is degenerate between spin and stress~\cite{Mummery:2025tvq}, and at the simulated stress its spin would be $\chi\approx0.5$--$0.7$ instead of 0.84~\cite{Rule:2026tny}, though the authors stress that this is not a spin measurement; this would lower its superradiance threshold, and so the upper end of its exclusion, by 25--50\%. Such refits do not yet exist for the other X-ray binaries used here. Alternative spectral models, such as a warm corona, can also give much lower spins for Cyg X-1, $\chi\lesssim0.1$~\cite{Zdziarski:2024zfg} (see also Ref.~\cite{Zdziarski:2023zuh}). For merger events, the inferred spins depend on waveform modeling~\cite{Aswathi:2026fej}. For example, the high spin of GW241225\_082815 relies on a waveform model used beyond its training range, $\chi\le0.8$~\cite{LIGOScientific:2026hex}. 

These systematics could relax the bounds, but are unlikely to remove them entirely. We estimate the effect by restricting the spin-down to levels with $m\le2$, requiring the exclusion to hold for every waveform model for LVK events where quoted, and dropping the near-extremal spins of Cyg X-1 ($\chi>0.99$ at $2\sigma$, as used in Ref.~\cite{Baryakhtar:2017ngi}), for which fits that include a warm Comptonizing layer on the disk give $\chi\lesssim0.1$~\cite{Zdziarski:2024zfg}, and GRS 1915+105 ($\chi>0.95$). This gives the estimated ``conservative'' ranges $1.2\times10^{-14}\lesssim\mu\lesssim2.6\times10^{-12}$\,eV for LVK merger events and $5.1\times10^{-14}\lesssim\mu\lesssim4.7\times10^{-12}$\,eV for X-ray binaries, where the lower end is set by M33 X-7 and the upper end by GRO J1655-40. Fig.~\ref{fig:proj_eps} shows both the quoted and conservative mass ranges.

Continuous wave searches for vector clouds have so far targeted individual black holes. Follow-up searches of merger remnants, proposed in Refs.~\cite{Arvanitaki:2016qwi, Baryakhtar:2017ngi} and developed in Refs.~\cite{Isi:2018pzk, Jones:2023fzz, Jones:2024fpg}, need few assumptions about the black hole's history, as the merger event provides information on formation time, mass and spin of the newly born black hole but do require more careful signal modeling as it is changing more rapidly close to black hole birth and relies on larger-$\alpha$ clouds. Recent searches disfavor $0.94\times10^{-13}\lesssim\mu\lesssim1.08\times10^{-13}$\,eV and $2.75\times10^{-13}\lesssim\mu\lesssim3.28\times10^{-13}$\,eV from the remnants of GW231123 and GW230814, respectively, at 30\% confidence~\cite{LIGOScientific:2025csr}, and $2.80\times10^{-13}\lesssim\mu\lesssim3.95\times10^{-13}$\,eV from the remnants of GW250114 and GW250207 at more than 90\% confidence~\cite{LIGOScientific:2026hex}. A directed search for the black hole in Cyg X-1 excludes $0.85\times10^{-13}\lesssim\mu\lesssim1.59\times10^{-13}$\,eV at 95\% confidence for an initial spin above 0.5~\cite{LIGOScientific:2025csr}. A cloud radiating today would have spun the black hole down to $\chi\lesssim 0.1$, so this exclusion requires the measured spin to be wrong and the natal spin to be high; if the measured spin is right, spin-down already excludes this range. We compare our results with the O1--O2 stochastic background constraints on vector clouds around extragalactic black holes~\cite{Tsukada:2020lgt} in Sec.~\ref{subsec:setting_constraints}. 

Finally, for kinetically mixed vectors, a search of 34 pulsar-like candidates for luminous dark photon clouds in O3 data disfavors a discrete set of masses between $10^{-13}$ and $10^{-12}$\,eV for $\varepsilon\sim10^{-9}$--$10^{-7}$, subject to assumptions about the black hole population and the cloud's electromagnetic emission~\cite{Mirasola:2025car}. Before this work, all-sky continuous wave searches had been interpreted for vectors only through the detection reach for a single benchmark~\cite{Dergachev:2019wqa} and at a few frequencies~\cite{Mirasola:2025car}.

Independently of superradiance, the kinetic mixing parameter $\varepsilon$ is constrained from above as a function of dark photon mass by the resonant conversion of CMB photons into dark photons. COBE/FIRAS spectral distortions give $\varepsilon\lesssim(2.5$--$7)\times10^{-7}$ for $3\times10^{-14}\lesssim\mu\lesssim2.5\times10^{-12}$\,eV~\cite{Caputo:2020bdy, Arsenadze:2024ywr} (see also Ref.~\cite{Chluba:2024wui}), and patchy screening in \textit{Planck}$\times$\textit{unWISE} gives $\varepsilon\lesssim5\times10^{-8}$ for $3\times10^{-13}\lesssim\mu\lesssim10^{-12}$\,eV~\cite{McCarthy:2024ozh}. Unlike cosmological limits on dark photon dark matter, which plasma nonlinearities invalidate~\cite{Hook:2025pbn}, these rely on the depletion of CMB photons. The GW231123 and GW190517 spin bounds hold throughout the CMB-allowed range for $\mu\lesssim(1.5$--$5)\times10^{-13}$\,eV, where the $m=1$ level sets them, but at higher masses only for $\varepsilon\lesssim10^{-12}$--$10^{-10}$~\cite{Aswathi:2025nxa}; the other merger-event analyses do not consider finite $\varepsilon$. Preliminary estimates suggest that X-ray binary spins may be affected for $\varepsilon\gtrsim10^{-12}$, if the cloud's electromagnetic interactions impact the accretion disk~\cite{Siemonsen:2022ivj}.

\section{Conclusions}
\label{sec:conclusions}

New vector bosons, also known as dark photons, routinely appear in theories beyond the Standard Model and can be searched for with black hole superradiance. In this work, we have studied the ensemble signal of continuous gravitational waves emanating from vector boson clouds around Galactic stellar-mass black holes. These signals are long-lasting, quasi-monochromatic, and visible across the Galaxy even for black hole populations with natal spins as low as 0.1. The goal of our study is to provide a tool to systematically interpret continuous wave upper limits in terms of fundamental vector parameters only---mass and finite kinetic mixing---by integrating over black hole properties. Our population study of the ensemble signal, which could be observed at existing and future detectors, is also valuable in distinguishing a potential new physics signal from the Standard Model signal expected from Galactic neutron stars.

To establish the robustness of the signals, we computed the rates of self-gravity transitions between vector superradiance levels. In the absence of non-gravitational interactions~\cite{Baryakhtar:2020gao, Siemonsen:2022ivj}, gravitational wave emission was thought to be the leading channel for dissipating the large energy density of the cloud after saturation, producing long-lasting quasi-monochromatic GW. Recently, Refs.~\cite{Foster:2026nuz, Boskovic:2026boh} pointed out that the self-gravity potential of the cloud itself induces transitions between different energy states that, for scalar clouds, are more efficient than gravitational wave emission.
Due to the more favorable scaling with $\alpha$ for both GW emission and black hole absorption for vector compared to scalar clouds, and to additional selection rules for vector transitions, the effect of self-gravity on scalar superradiance cannot be naively extended to the vector case. Our Newtonian calculation, the first for vector superradiance, shows that these transitions are too slow to alter the evolution of the fastest-growing state.

We found that self-gravity transitions do alter the evolution after saturation of the second-fastest-growing vector cloud, 2122. Nevertheless, the suppression of its continuous wave signals is not as dramatic as for the leading scalar level, since self-gravity transitions are only moderately faster than gravitational wave emission and do not induce a rapid drop of the saturation occupation number. In the absence of additional interactions, therefore, the 1011 vector superradiance cloud decays mainly through annihilation into GW, while 2122 contributes with a more rapidly falling signal. Both provide a source of quasi-monochromatic continuous waves that could appear in current datasets. 

We do not expect self-gravity mixing with higher superradiance levels and relativistic corrections to significantly affect our conclusions. It would be very interesting to compute and observe the self-gravity effect in numerical simulations. Such simulations would need to focus on the $m\geq2$ levels, without imposing axial symmetry and with dynamical levels, which are difficult to implement simultaneously (see Refs.~\cite{East:2017ovw, East:2018glu, May:2024npn} for nonlinear simulations and stationary solutions of vector clouds including self-gravity).

Our main result is a prediction for resolvable continuous wave signals from dark photon clouds around Galactic black holes, which we then combine with existing LVK continuous wave upper limits to constrain the vector boson mass and kinetic mixing. Assuming a population of $\sim10^8$ Galactic black holes with a flat spin distribution from $0$ to $\chi_{\rm max} = 0.1$ ($1$), we rule out vector boson masses between $5.9\times 10^{-14}$ ($4.4\times 10^{-14}$) and $5.4\times 10^{-13}$ ($2.5\times10^{-12}$) eV, across the 20--2048~Hz range covered by O3 and O4 searches (Fig.~\ref{fig:proj_Nev}). For a vector boson coupled to electromagnetism in these mass ranges, the excluded region extends up to kinetic mixing couplings of approximately $4\times 10^{-7}$ ($10^{-6}$) (Fig.~\ref{fig:proj_eps}). The conservative $\chi_{\rm max}=0.1$ exclusion receives no contribution from the 2122 level, which requires larger black hole spins to grow. Already for $\chi_{\rm max}=0.2$ ($0.3$), however, the 2122 level contributes $\sim10$ ($\sim30$) events at its peak mass, and up to $\sim100$ events for $\chi_{\rm max} = 1$. These signals extend the reach of the 1011 level by up to a factor of two in mass for $\chi_{\rm max}=1$. 

Our results are most affected by the overall number of black holes and the uncertain natal spin distribution, while mass and spatial distributions have less impact, as does the time-dependence of the black hole formation rate. Reducing the number of black holes in the sample by a factor of 10, the smallest mass probed grows only by $20\%$ ($15\%$) and the largest mass probed is reduced by $20\%$ ($45\%$), while the largest kinetic mixing probed is reduced by a factor of 3.4 (1.8). Interestingly, recent and upcoming measurements are just opening up new avenues to observe Galactic black holes, in wide, non-interacting binaries through astrometry and in isolation through microlensing. Current microlensing data are compatible with stellar population models predicting $\sim 10^8$ Galactic black holes~\cite{Lam:2019lza, Lam:2022vuq, 2026arXiv260928420H}, and upcoming results, e.g.\ from Gaia DR5 and the Roman Galactic Bulge Time Domain Survey, will be able to better calibrate our prediction for the expected number of continuous wave events. While the LVK BBH population is not the same as the isolated Galactic one, the mass distribution of the Gaia DR4 black holes in wide binaries is also broadly consistent with that inferred from LVK mergers~\cite{2026arXiv261221890R}, supporting the use of LVK-based populations for Galactic black holes.

 For the spin distribution, while it is unlikely that a majority of Galactic black holes are born with high spins, it is also very unlikely that all black holes have spins below 0.1. About 20\% of black holes in LVK binaries have $\chi>0.5$~\cite{LIGOScientific:2026ctl}, and Ref.~\cite{Adamcewicz:2025phm} finds that most binaries contain two black holes with spins $\chi\approx0.1$, and about 16\% with $\chi\approx0.8$. Furthermore, X-ray binary measurements report mostly high spins~\cite{Reynolds:2020jwt, Draghis:2023vzj}, and recent three-dimensional simulations of black hole formation find that the stochastic infall of material right after collapse spins up black holes to $\chi\sim0.1$--$0.6$, even for non-rotating progenitors~\cite{Burrows:2024wqv, Antoni:2021xzs}. We find the excluded region to completely disappear only if the largest dimensionless black hole spin is taken to be 0.05. The reason is that vector superradiance rates and GW power are such that many of the signals come from $\alpha\lesssim 0.1$ ($0.2$) for 1011 (2122), with a majority arising from $\alpha$ as small as $0.01$, allowing superradiance to take place even for slowly spinning black holes $\chi\gtrsim 4\alpha$. Thus, the range of vector masses we exclude is fairly robust to black hole population assumptions.
 
 Further progress on pinning down the black hole population contributing to continuous wave signals comes from the remnants of past BBH mergers, which generically have high spins. Ref.~\cite{Doctor:2021qfn} infers $\sim 6\times 10^4$ merger remnants per Milky Way-equivalent galaxy, with spins $\chi\approx 0.7$. If a sizable fraction of these remnants were retained by the Milky Way, with age and spatial distributions similar to those of Sec.~\ref{subsec:BHpopulation}, a simplified version of this population (Sec.~\ref{subsec:setting_constraints}) could produce up to $\sim30$ events. Revisiting this estimate with more recent LVK catalogs, and determining how the recoil kicks affect the retention and spatial distribution of remnants in the Galaxy, would be especially interesting and would provide a robust floor on the expected number of signals.

While our largest estimates of up to about $5\times 10^4$ events at $\mu \simeq 1.4\times 10^{-13}$ eV may be optimistic, they indicate how likely current and upcoming searches are to observe a signal. The robustly excluded region largely overlaps with the vector masses disfavored by black hole spin measurements, providing an independent test with different systematic uncertainties. Our understanding of the Galactic black hole population will improve rapidly in the next several years with microlensing, astrometric, and gravitational wave data, which can push the reach to higher boson masses, where spin constraints suffer the most from systematics in measurements.

Future detectors will extend superradiance searches to other black hole and boson masses. LISA observations of massive black hole binary mergers can constrain vector masses between $6\times10^{-19}$ and $2\times10^{-14}$\,eV through spin measurements, while follow-up searches of the merger remnants are sensitive to $\sim3\times10^{-17}$--$3\times10^{-15}$\,eV~\cite{Giannakoudi:2026rks}. Ref.~\cite{Blas:2026jza} very recently forecast $m=1$ signals from extragalactic stellar-mass, intermediate-mass, and supermassive black holes at the substantially improved sensitivities of atom interferometers, LISA, and third-generation detectors. For resolvable signals at LVK frequencies, these extragalactic sources are subdominant to the Galactic ones considered here. 

Our analysis pipeline is available at \href{https://github.com/crimondino/SRCWsignals}{\texttt{SRCWsignals}}, with associated data files on~\href{https://doi.org/10.5281/zenodo.25290265}{Zenodo}. The current files allow for immediate reinterpretation of strain upper limits from any continuous wave search with strain sensitivity down to $10^{-26}$ and using the black hole population types described in this paper. For future, more sensitive searches, the strain distributions can be regenerated efficiently [$\mathcal{O}(100)$ CPU-s per parameter space point for the 2d distribution and $\mathcal{O}(1)$ CPU-s for the 1d on a laptop]. The flexible framework also makes it easy to extend the range of black hole populations provided.

Our knowledge of the gravitational wave sky and of the black holes in our local neighborhood is continuing to improve rapidly with a flood of data. The depth of continuous wave searches provides a unique opportunity to see signals from old vector superradiance clouds, and our understanding of the ensemble signal from the Galaxy can help pinpoint a signal in case of discovery as the strain floor continues to be pushed lower.

\begin{acknowledgments}
We thank Asimina Arvanitaki, Will East, Marios Galanis, Nils Siemonsen, and Olivier Simon for helpful discussions. Claude Code and OpenAI Codex have been used to assist in the calculations and implementation of the code in this work as well as text editing; all results have been validated by the authors, who retain full responsibility. M.\,B. and E.\,H. are supported by the U.\,S. Department of Energy Office of Science under Award Number DE-SC0024375. C.\,M. has received funding from the European Union’s Horizon Europe research and innovation programme under the Marie Skłodowska-Curie grant agreement No 101203529. This work was enabled, in part, by the use of advanced computational, storage, and
networking infrastructure provided by the Hyak supercomputer system at the University of Washington; this resource was funded by the UW student technology fee.
\end{acknowledgments}

\appendix

\section{Derivation of the self-gravity transition rates}
\label{app:auger_rates}

In this appendix, we compute the self-gravity rates for a generic process $a + b \to b' + X$, in which a level $a$ scatters on the density beat of levels $b$ and $b'$ to drive a mode $X$. The main results are presented in Sec.~\ref{subsec:selection_rules}. Our approach follows the derivation for scalar clouds presented in the Supplemental Material of Ref.~\cite{Foster:2026nuz},
which we generalize here to vector clouds. In App.~\ref{app:bound_states}, we review the known bound state solutions for scalars and vectors in the non-relativistic limit. In App.~\ref{subsec:SGpot_selection_rules}, we determine the self-gravity potential $V^{b'b}$ generated by the bound states of the cloud. We use this in App.~\ref{app:driven_solutions} to derive the allowed driven states $X$, given an initial state $a$ and cloud density, and their radial profiles. We use these results to determine the flux carried by $X$, either to infinity (App.~\ref{app:auger_emission}) or into the black hole (App.~\ref{app:auger_absorption}), which we in turn use to compute the self-gravity transition rates $\Gamma_{a\times b}^{b' \times X}$.

\subsection{Bound state solutions}
\label{app:bound_states}

For the scalar field $\phi$ and vector field $A^{\alpha}$ satisfying the Klein--Gordon and Proca equations in a Kerr background, we use the non-relativistic expansion~\cite{Baumann:2019eav}
\begin{align}
\label{eq:scalar_vector_fields_def}
    \phi(t, \vect{r}) & = \frac{1}{\sqrt{2\mu}} \left[ \psi(t, \vect{r}) e^{-i\mu t} + \psi^*(t, \vect{r})e^{i\mu t} \right] \nonumber \\
    A^\alpha  & = \frac{1}{\sqrt{2\mu}} \left[ \psi^\alpha(t, \vect{r}) e^{-i\mu t} + \psi^{\alpha *}(t, \vect{r})e^{i\mu t} \right],
\end{align}
with $\nabla_\alpha A^\alpha = 0$. The quantized bound state solutions are known in the weak-gravity Newtonian limit for both scalar and vector clouds, as they are simply eigenfunctions of a $1/r$ potential with discrete energy levels. The full solution is a superposition of states oscillating at fixed frequencies [see Eqs.~\eqref{eq:psi_scalar} and \eqref{eq:psi_vector}]. The spatial profiles $v(\vect{r}), \vect{v}(\vect{r})$ are the product of hydrogenic wavefunctions $R_{n\ell}$ and spherical harmonics $Y_{\ell m}$, for the scalar, and vector spherical harmonics $\vect{Y}_{\ell, j m}$ for the vector,
\begin{align}
\label{eq:bound_states}
    v_{n \ell m}(\vect{r}) & = R_{n \ell}(r) Y_{\ell m}(\theta, \phi ) \ , \nonumber \\
    \vect{v}_{n \ell j m}(\vect{r}) & =  R_{n \ell}(r) \vect{Y}_{\ell, j m}(\theta, \phi ) \ .
\end{align}
The vector states carry an additional total angular momentum quantum number $j$ and the vector spherical harmonics are explicitly
\begin{align}
    \vect{Y}_{\ell, j m}(\theta,\phi) & = \sum_{m_\ell =-\ell}^{\ell} \sum_{m_s=-1}^1 \langle 1, m_s; \ell, m_\ell | j,m \rangle \vect{\xi}^{m_s} Y_{\ell m_{\ell}}(\theta,\phi) \ ,
\end{align}
where the $\vect{\xi}^{m_s}$ are orthonormal unit vectors for the longitudinal ($m_s=0$) and transverse ($m_s=\pm1$) spin-polarization modes, and the Clebsch--Gordan (CG) coefficients $\langle 1, m_s; \ell, m_\ell | j,m \rangle$ couple the orbital angular momentum $\ell$ and the spin $1$ of the boson to total angular momentum $j$; they are non-zero for $|\ell-1| \leq j \leq \ell+1$ and $m=m_\ell+m_s$. For example, for $\ell=0$, one needs $j=1$ and $m=m_s$.
The full cloud states that contribute to the self-gravity potential are
\begin{align}
    \label{eq:psi_scalar}
    \psi(t, \vect{r}) & = \sum_{n\ell m} c_{n\ell m} e^{-iE_{n\ell m}t} v_{n \ell m}(\vect{r}) = \sum_{n\ell m} c_{n\ell m}R_{n \ell}(r) Y_{\ell m}(\theta, \phi ) \, e^{- i E_{n \ell m} t}, \\
    \label{eq:psi_vector}
     \vect{\Psi}(t, \vect{r}) &= \sum_{n\ell j m} c_{n\ell j m} e^{-iE_{n\ell j m}t} \vect{v}_{n \ell j m}(\vect{r}) = \sum_{n\ell j m} c_{n\ell j m}R_{n \ell}(r) \vect{Y}_{\ell, j m}(\theta, \phi ) \, e^{- i E_{n \ell j m} t}.    
\end{align}

\subsection{Self-gravity potential and selection rules}
\label{subsec:SGpot_selection_rules}

The self-gravity contribution to the perturbative potential term $V(t)$, which provides a correction to the $\alpha/r$ black hole gravitational potential, is 
\begin{equation}
\label{eq:VSG}
 V(t,\vect{r})=\mu\left[\Phi_{\rm SG}(t,\vect{r})-\vect{r}\cdot\nabla\Phi_{\rm SG}(t, 0)\right],
\end{equation} 
where the second term accounts for the acceleration of the reference frame, when anchoring it to the black hole location, since the black hole is now gravitationally pulled by the cloud~\cite{Foster:2026nuz, Boskovic:2026boh} (i.e., this accounts for recoil of the black hole). The cloud potential $\Phi_{\rm SG}$ is given by the Green's function solution to the Poisson equation
\begin{equation}
\label{eq:poisson_SG_potential}
 \nabla^2\Phi_{\rm SG}=4\pi G\mu \rho,\qquad
 \Phi_{\rm SG}(t,\vect{r})=-G\mu\int\dd^3\vect{r}'\,
 \frac{\rho(t, \vect{r}')}{|\vect{r}-\vect{r}'|},
\end{equation}
where the cloud's number density is either $\rho = |\psi|^2$ or $\rho = \vect{\Psi}^\dagger \cdot \vect{\Psi}$ for a scalar or vector\footnote{For the vector, in flat space-time and in the non-relativistic limit, the energy density is $T^{00} = (\vect{E}^2 + \vect{B}^2 + \mu^2 A_0^2 + \mu^2 \vect{A}^2)/2 \simeq \mu^2 \vect{A}^2 = \mu \vect{\Psi}^\dagger \cdot \vect{\Psi}$.} cloud, respectively.\footnote{The cloud density oscillates at frequencies set by the differences between the various energy levels, $\Delta\omega_{bb'} \simeq (\alpha^2\mu/2)\,(1/n_{b'}^2 - 1/n_b^2)$ at leading order, while the cloud characteristic radius scales as $r_{\rm cloud} \sim n^2/(\alpha\mu)$. Therefore, $|\Delta\omega_{bb'}|\, r_{\rm cloud} \sim \alpha \ll 1$ and we can assume the density to change slowly compared to the cloud's light-crossing time.} We can expand the potential by using the properties of spherical harmonics to rewrite its angular part as
\begin{equation}
\label{eq:product_YY_CG}
    Y_{\ell m}(\theta, \phi ) Y^*_{\ell' m'}(\theta, \phi )  = (-1)^{m'}\sum_{L M} \sqrt{\frac{(2\ell+1)(2\ell'+1)}{4\pi(2L+1)}} \langle \ell, 0; \ell', 0 | L, 0 \rangle \langle \ell, m; \ell', -m' | L, M \rangle Y_{L M}(\theta, \phi ). 
\end{equation}
Using the shorthand notation for the states $b^{(\prime)} \equiv n^{(\prime)}\ell^{(\prime)}m^{(\prime)}$ (scalar) and $b^{(\prime)} \equiv n^{(\prime)}\ell^{(\prime)}j^{(\prime)}m^{(\prime)}$ (vector), the expanded density for the scalar cloud is
\begin{align}
\label{eq:psi_sq_scalar_expansion}
    |\psi(t, \vect{r})|^2 & = \sum_{b^\prime b}c_{b^\prime}^* c_be^{-i(\omega_{b}-\omega_{b^\prime})t} \sum_{LM} n_{LM}^{b^\prime b}(r) Y_{LM}(\theta,\phi) \ ,
\end{align}
where
\begin{equation}
\label{eq:psi_sq_scalar_expansion_coefs}
    n_{LM}^{b^\prime b}(r) \equiv R^*_{n' \ell'}(r)  R_{n \ell}(r) (-1)^{m'}\sqrt{\frac{(2\ell+1)(2\ell'+1)}{4\pi(2L+1)}} \langle \ell, 0; \ell', 0 | L, 0 \rangle \langle \ell, m; \ell', -m' | L, M \rangle,
\end{equation}
and for a vector cloud is
\begin{align}
\label{eq:psi_sq_vector_expansion}
    \vect{\Psi}^\dagger \cdot \vect{\Psi}(t, \vect{r}) & = \sum_{b^\prime b}c_{b^\prime}^* c_be^{-i(\omega_{b}-\omega_{b^\prime})t} \sum_{LM} n_{LM}^{b^\prime b}(r) Y_{LM}(\theta,\phi) \ ,
\end{align}
where
\begin{align}
\label{eq:psi_vector_Coefs}
    n_{LM}^{b'b}(r) &\equiv R^*_{n'\ell'}(r)\, R_{n\ell}(r)
    \sum_{m_\ell,\, m_{\ell'},\, m_s}
    \langle 1, m_s; \ell, m_\ell | j, m \rangle
    \langle 1, m_s; \ell', m_{\ell'} | j', m' \rangle \nonumber \\
    &\quad \times (-1)^{m_{\ell'}}
    \sqrt{\frac{(2\ell+1)(2\ell'+1)}{4\pi(2L+1)}}\,
    \langle \ell, 0; \ell', 0 | L, 0 \rangle
    \langle \ell, m_\ell; \ell', -m_{\ell'} | L, M \rangle . 
\end{align}

From the definitions of the $n_{LM}^{b^\prime b}$ coefficients, we can infer the corresponding selection rules in each case. Given a particular combination of states $b^\prime b$, non-vanishing CG coefficients require
\begin{align}
\label{eq:selection_rules_SGpotential} 
&\text{\textbf{Scalar}} \qquad\qquad
&&\text{\textbf{Vector}} \nonumber \\
&\ell+\ell'+L \quad \text{even}
&&\ell+\ell'+L \quad \text{even} \nonumber\\
&M = m-m'
&&M = m-m' = m_\ell-m_{\ell'} \nonumber\\
&|\ell'-\ell| \le L \le \ell'+\ell
&&|\ell'-\ell| \le L \le \ell'+\ell \nonumber \\
&&&|j'-j| \le L \le j'+j.
\end{align}
For scalars, these are the rules derived for quartic mixing in Ref.~\cite{Baryakhtar:2020gao}; for vectors, they parallel those for tidal perturbations of vector clouds~\cite{Baumann:2019ztm}. The vector case includes selection rules for both the orbital and total angular momenta. This follows from the fact that only states with the same spin polarization $m_s$ mix with each other: at fixed spin projection $m_s$, the two orbital angular momenta $\ell$  and $\ell'$ need to sum to $L$; on the other hand, after summing over spin polarizations, states with total angular momenta $j$ and $j'$ also need to add up to $L$.\footnote{Formally, the condition $|j'-j| \le L \le j'+j$ can be obtained directly from combining the CG coefficients in Eq.~\eqref{eq:psi_vector_Coefs}.}
Tab.~\ref{tab:density-multipoles} shows the non-vanishing multipoles $LM$ for the first few different combinations of scalar and vector states contributing to the density. Due to the additional total angular momentum selection rule for the vector, the first few vector states shown source one fewer $L$ mode compared to the scalar case.
\begin{table}[t]
\centering
\setlength{\tabcolsep}{10pt}
\begin{tabular}{|c|c|c|c|}
\hline
\multicolumn{2}{|c|}{\textbf{Scalar}} &
\multicolumn{2}{c|}{\textbf{Vector}} \\
\cline{1-2}\cline{3-4}
Density states & $(L,M)$ & Density states & $(L,M)$ \\
\hline
$211\!\times211^*$ & $(0,0),\ (2,0)$ &
$1011\!\times1011^*$ & $(0,0)$ \\

$211\!\times322^*$ & $(1,-1),\ (3,-1)$ &
$1011\!\times2122^*$ & $(1,-1)$ \\

$322\!\times322^*$ & $(0,0),\ (2,0),\ (4,0)$ &
$2122\!\times2122^*$ & $(0,0),\ (2,0)$ \\

$211\!\times433^*$ & $(2,-2),\ (4,-2)$ &
$1011\!\times3233^*$ & $(2,-2)$ \\

$\ldots$ & $\ldots$ & $\ldots$ & $\ldots$ \\
\hline
\end{tabular}
\caption{Density multipoles sourced by selected pairs of scalar and vector cloud states. Each row lists the contribution of the ordered product $b\times b'^*$, with $M=m_b-m_{b'}$ and frequency `beat' $\Delta\omega_{bb'} = \omega_b - \omega_{b'}$; the contribution from the c.c. leads to a `beat' with opposite signs, $-M, -\Delta\omega_{bb'}$. The density $(L, M)$ modes source the corresponding self-gravity potential multipoles in the expansion of Eq.~\eqref{eq:VSG_expansion}. As discussed in Sec.~\ref{subsec:selection_rules}, different-state products ({\it e.g.}, $211\!\times322^*$ or $1011\!\times2122^*$) source self-gravity transitions, while same-state
products ({\it e.g.}, $211\!\times211^*$ or $1011\!\times1011^*$) contribute to the shifts in the cloud's energy levels.}
\label{tab:density-multipoles}
\end{table}

To get the full self-gravity potential $\Phi_{\rm SG}$ that enters in Eq.~\eqref{eq:VSG}, we also need to expand $1/|\vect{r}-\vect{r}'|$ in spherical harmonics,
\begin{equation}
 \frac{1}{|\vect{r}-\vect{r}'|} =4\pi\sum_{L'M'}\frac{1}{2L'+1} \frac{r_<^{L'}}{r_>^{L'+1}}Y_{L'M'}(\theta,\phi)Y_{L'M'}^*(\theta',\phi'),
\end{equation}
where $r_{<(>)}$ is the smaller (larger) of $r$ and $r'$. Using Eqs.~\eqref{eq:psi_sq_scalar_expansion}--\eqref{eq:psi_vector_Coefs} and the orthonormality of spherical harmonics, the self-gravity potential becomes
\begin{align}
\label{eq:PhiSG_expansion}
 \Phi_{\rm SG}(t,\vect{r}) = \sum_{b^\prime b}c_{b^\prime}^* c_be^{-i(\omega_{b}-\omega_{b^\prime})t} \sum_{LM} a_{LM}^{b^\prime b}(r) Y_{LM}(\theta,\phi) \ ,
\end{align}
where
\begin{equation}
\label{eq:a_LM_def}
    a_{LM}^{b^\prime b}(r) =  -\frac{4\pi G\mu}{2L+1} \left[\int_0^r \dd r'  n_{LM}^{b^\prime b}(r') \frac{(r')^{L+2}}{r^{L+1}} + \int_r^\infty \dd r' n_{LM}^{b^\prime b} (r') \frac{r^{L}}{(r')^{L-1}}\right] \ .
\end{equation}
As noted in Refs.~\cite{Foster:2026nuz, Boskovic:2026boh}, the black hole recoil term in Eq.~\eqref{eq:VSG}, which corresponds to the gradient of the cloud potential at the origin, only contributes to the dipole term $L=1$, since all the other coefficients in the expansion vanish at $r=0$,
\begin{align}
\label{eq:BH_recoil_term}
    \vect{r}\cdot \nabla\Phi_{\rm SG}(t, 0) & = r  \sum_{b^\prime b}c_{b^\prime}^* c_be^{-i(\omega_{b}-\omega_{b^\prime})t} \sum_{LM} \left[\frac{\dd a_{LM}^{b^\prime b}(\tilde{r})}{\dd \tilde{r}} \right]_{\tilde{r}\rightarrow 0} Y_{LM}(\theta, \phi) \nonumber \\
    & =  -\frac{4\pi G\mu}{3} \sum_{b^\prime b}c_{b^\prime}^* c_be^{-i(\omega_{b}-\omega_{b^\prime})t} \sum_{LM} \delta_{L1} r \int_0^{\infty}\dd r' n_{1M}^{b^\prime b}(r') Y_{1M}(\theta, \phi).
\end{align}
Taking Eqs.~\eqref{eq:PhiSG_expansion} and \eqref{eq:BH_recoil_term},  the perturbative self-gravity potential appearing in the Hamiltonian [Eq.~\eqref{eq:VSG}] reads
\begin{equation}
V(t,\vect{r})
= \sum_{b^\prime b}c_{b^\prime}^*c_b\,
  e^{-i(\omega_b-\omega_{b^\prime})t}V^{b^\prime b}(\vect{r}),
\label{eq:VSG_expansion}
\end{equation}
where
\begin{equation}
\label{eq:Vbbp_app}
V^{b^\prime b}(\vect{r})
\equiv \sum_{LM} V_{LM}^{b^\prime b}(r)Y_{LM}(\theta,\phi)
\qquad \text{ and } \qquad V_{LM}^{b^\prime b}(r)
= \mu\left[
a_{LM}^{b^\prime b}(r)
+ \delta_{L1}\frac{4\pi G\mu}{3}\,r
  \int_0^\infty \dd r'\,n_{1M}^{b^\prime b}(r')
\right],
\end{equation}
where $a_{LM}^{b^\prime b}(r)$ is given in Eq.~\eqref{eq:a_LM_def} and $n_{1M}^{b^\prime b}(r')$ is given in Eq.~\eqref{eq:psi_sq_scalar_expansion_coefs} for the scalar and Eq.~\eqref{eq:psi_vector_Coefs} for the vector.

\subsection{\texorpdfstring{Solutions for the driven state $X$}{Solutions for the driven state X}}
\label{app:driven_solutions}
 
To obtain the profile of the driven wave $X$ in the Newtonian regime, we go back to the Schr\"odinger equation including the self-gravity potential determined in App.~\ref{subsec:SGpot_selection_rules}. We would like to determine the resulting perturbation to the cloud state $\psi_0(t, \vect{r}) = \sum_a c_a e^{-i E_a t} v_a(\vect{r})$ (with $\psi_0 \rightarrow \vect{\Psi}_0$ and $v_a(\vect{r}) \rightarrow \vect{v}_a(\vect{r})$ for the vector), which sums over the bound states of Eq.~\eqref{eq:bound_states}. Here the complex mode amplitudes $c_a$ are treated as static. As in Sec.~\ref{subsec:selection_rules}, we use $\omega_a = \mu + E_a$ to denote the total energy, where $\mu$ is the rest mass energy and $E_a$ is the energy relative to the rest mass. The state $\psi = \psi_0 + \delta \psi$ satisfies the Schr\"odinger equation
\begin{equation}
    (i \partial_t - H_0)\psi =  V[\psi] \psi,
\end{equation}
with the unperturbed Hamiltonian $H_0 = -\nabla^2/(2\mu) - \alpha/r$ in the Newtonian limit and $V[\psi]$ the self-gravity potential. Treating both $\delta \psi$ and $V$ as perturbations and working at leading order,
\begin{equation}
    (i \partial_t - H_0) \delta \psi = V[\psi_0] \psi_0.
\end{equation}
The term on the right can be treated as a time-dependent source for the perturbation $\delta \psi$, explicitly given in terms of the bound states as
\begin{equation}
    V[\psi_0] \psi_0 (t, \vect{r}) = \sum_{a} \sum_{b,b'} c_{a} c^*_{b'}c_{b} e^{-i(E_{a}+ E_{b}-E_{b'})t} V^{b' b}(\vect{r}) v_a(\vect{r}) \equiv \sum_{a} \sum_{b,b'} c_{a} c^*_{b'}c_{b} e^{-i(E_{a}+ E_{b}-E_{b'})t} S^{b'b}_a(\vect{r}),
\end{equation}
where $V^{b' b}(\vect{r})$ is defined in Eq.~\eqref{eq:Vbbp_app}. The source therefore contains many frequency modes at each $E_a+E_b-E_{b^\prime}$ combination that will drive corresponding responses at those frequencies. Decomposing the driven wave into spatial and temporal pieces, we write
\begin{equation}
\label{eq:driven_wave_decomposed}
    \delta\psi_X = D e^{-iE_x t} X(\vect{r}) \ ,
\end{equation}
where the driven frequency is $\omega_x = \mu + E_x = \omega_a+\omega_b-\omega_{b^\prime}$ and the normalization has been taken to be $D = c_{a} c^*_{b'}c_{b}$. Then the Schr\"odinger equation becomes
\begin{equation}
\label{eq:inhomogeneous_X_app}
    (E_x - H_0) X(\vect{r}) = S^{b'b}_a(\vect{r}) + (1-\delta_{ab})S^{b'a}_b(\vect{r}).
\end{equation}
Notice that the two source terms related by $a\leftrightarrow b$ need to be taken into account when $a\neq b$, since they have the same driving frequency. Here we have assumed that the occupation of each cloud state evolves slowly compared to the response of the driven wave ($\dot{c}_a = \dot{D} = 0$), such that $X(\vect{r})$ is determined by the solution to a fixed drive amplitude. In this limit, the spatial profile of the driven wave $X(\vect{r})$ is given by solutions to the inhomogeneous Eq.~\eqref{eq:inhomogeneous_X_app}.
 
The source term appearing on the right-hand side of the equation can be decomposed as
\begin{align}
    S^{b'b}_a(\vect{r})  &= \sum_{LM} V_{LM}^{b^\prime b}(r)\, R_{n_a\ell_a}(r)\, Y_{LM}(\theta,\phi) \,Y_{\ell_a m_a}(\theta,\phi) && \text{for a scalar,}  \label{eq:S_scalar} \\
    S^{b'b}_a(\vect{r}) & = \sum_{LM} V_{LM}^{b^\prime b}(r)\, R_{n_a\ell_a}(r)\,Y_{LM}(\theta,\phi)\, \vect{Y}_{\ell_a,j_a m_a}(\theta,\phi) && \text{for a vector,}\label{eq:S_vector}
\end{align}
where the individual modes of the potential radial profile $V_{LM}^{b^\prime b}(r)$ are given in Eq.~\eqref{eq:Vbbp_app} and need to be evaluated with the appropriate density modes $n_{LM}^{b'b}$ for scalar or vector clouds, given in Eqs.~\eqref{eq:psi_sq_scalar_expansion_coefs} and \eqref{eq:psi_vector_Coefs}, respectively. From Eq.~\eqref{eq:S_vector} we see that the scalar potential acts componentwise on the incoming state $\vect{v}_a$ in the fixed spin basis, preserving $m_s$ in each term of the source. 
To treat the scalar and vector cases in parallel, we label the angular channels of the driven mode by a collective index $\zeta$, with orthonormal angular functions $\mathcal{Y}_\zeta(\theta,\phi)$:
\begin{align}
    \zeta &\equiv \ell_x, & \mathcal{Y}_\zeta &\equiv Y_{\ell_x m_x} && \text{for a scalar,}  \label{eq:S_lx_scalar} \\
    \zeta &\equiv (\ell_x, j_x), & \mathcal{Y}_\zeta &\equiv \vect{Y}_{\ell_x, j_x m_x} && \text{for a vector.}\label{eq:S_lx_vector}
\end{align}
Using Eq.~\eqref{eq:product_YY_CG} to combine the product of two spherical harmonics in Eqs.~\eqref{eq:S_scalar} and \eqref{eq:S_vector} into a single spherical harmonic and using $Y_{\ell m} = (-1)^m Y^*_{\ell -m}$, the source terms become
\begin{equation}
\label{eq:S_channel}
    S^{b'b}_a(\vect{r}) = \sum_{\zeta} \big[S^{b'b}_a(r)\big]_{\zeta}\, \mathcal{Y}_{\zeta}(\theta,\phi), \qquad
    \big[S^{b'b}_a(r)\big]_{\zeta} = \sum_{LM} \mathcal{C}^{\,\zeta}_{a,LM}\, V_{LM}^{b^\prime b}(r)\, R_{n_a\ell_a}(r),
\end{equation}
with angular coefficients
\begin{align}
   \mathcal{C}^{\,\zeta}_{a,LM}  = {}& \sqrt{\frac{(2L+1)(2\ell_a+1)}{4\pi(2\ell_x+1)}}\, \langle L, 0; \ell_a, 0 | \ell_x, 0 \rangle\, \langle L, M; \ell_a, m_a | \ell_x, m_x \rangle && \text{for a scalar,}  \label{eq:S_coeff_scalar} \\
   \mathcal{C}^{\,\zeta}_{a,LM}  = {}& (-1)^{1+\ell_a+L+j_x}\sqrt{\frac{(2L+1)(2\ell_a+1)(2j_a+1)}{4\pi}}\, \begin{Bmatrix}
    1 & \ell_a & j_a \\
    L & j_x & \ell_x
    \end{Bmatrix} \nonumber \\
    & \times \langle L,0;\ell_a,0 | \ell_x,0\rangle\,
    \langle j_a,m_a;L,M | j_x,m_x\rangle  && \text{for a vector,}\label{eq:S_coeff_vector}
\end{align}
where in the expansion of the vector spherical harmonics we used the Wigner-6j symbol to rewrite products of CG coefficients. From Eqs.~\eqref{eq:S_coeff_scalar} and \eqref{eq:S_coeff_vector} we can read off the respective selection rules for the driven mode $X$, which follow from the CG coefficients,
\begin{align}
\label{eq:selection_rules_source}
&\text{\textbf{Scalar}} \qquad\qquad
&&\text{\textbf{Vector}} \nonumber \\
&\ell_a+L+\ell_x \quad \text{even}
&&\ell_a+L+\ell_x \quad \text{even} \nonumber\\
&m_x = m_a+M
&&m_x = m_a+M \nonumber\\
&|L-\ell_a| \le \ell_x \le L+\ell_a
&&|L-\ell_a| \le \ell_x \le L+\ell_a \nonumber \\
&&&|j_a-L| \le j_x \le j_a +L.
\end{align}
The resulting allowed channels for the lowest scalar and vector levels are listed in Tab.~\ref{tab:auger_rates}. The angular momentum projection of the driven mode is fixed by $m_x = m_a + M$, so we can expand
\begin{equation}
\label{eq:X_expansion}
    X(\vect{r}) = \frac{G\mu^2}{\alpha}\,\frac{1}{a_0^{3/2}}\sum_{\zeta} \frac{u_{\zeta}(x)}{x}\, \mathcal{Y}_{\zeta}(\theta,\phi), \qquad x \equiv \frac{r}{a_0},
\end{equation}
where $a_0 \equiv 1/(\alpha\mu)$ is the size of the cloud and the prefactor makes the reduced radial functions $u_{\zeta}(x)$ dimensionless. Even though the radial operator only depends on $\ell_x$ in the Newtonian limit, the vector radial profile carries an additional total angular momentum index because the source term depends on $j_x$.\footnote{In the Newtonian limit, at leading order in $\alpha$, since the black hole gravitational potential is spherically symmetric, the vector solutions can also be factorized into radial and angular functions, as is done to determine the superradiant bound eigenstates~\cite{Baryakhtar:2017ngi}.} Collecting both source combinations in each channel, we likewise define the dimensionless source [Eq.~\eqref{eq:S_channel} with $R_{n\ell}(r) \to a_0^{3/2}R_{n\ell}(r)$ and $V_{LM}^{b'b}(r) \to (a_0/G\mu^2)\,V_{LM}^{b'b}(r)$],
\begin{equation}
\label{eq:S_hat}
    \hat S_\zeta(x) \equiv \frac{a_0^{3/2}}{G\mu^3\alpha}\left\{\big[S^{b'b}_a(r)\big]_\zeta + (1-\delta_{ab})\big[S^{b'a}_b(r)\big]_\zeta\right\}.
\end{equation}
The radial functions $u_{\zeta}(x)$ then satisfy
\begin{equation}
\label{eq:coulomb_inhomogeneous}
    \left[\frac{1}{2}\frac{\dd^2}{\dd x^2} + \frac{1}{x} - \frac{\ell_x(\ell_x+1)}{2x^2} + \epsilon \right]  u_{\zeta}(x)  = x\, \hat S_{\zeta}(x), \qquad \epsilon \equiv \frac{E_x}{\alpha^2\mu}.
\end{equation}

\begin{table}[t]
\begin{tabular}{|c|c|c|c|c|}
\hline
Initial state $a$ & Density states $b\!\times b'^*$ &
Potential & Allowed $X$ channels &
$E_x/(\mu\alpha^2)$ \\
\hline
\multicolumn{5}{|l|}{\textbf{Scalar}}  \\
$n\ell m$ & $n\ell m \!\times n\ell m^*$ & $(L, M)$ & $(\ell_x,m_x)$ & \\
$211$ & $211\!\times n22^*$ \; ($n\ge3$) &
$(1,-1),\ (3,-1)$ & $\boldsymbol{(0,0)},\ (2,0),\ (4,0)$ &
$-1/4+1/(2n^2)$ \\
$322$ & $322\!\times211^*$ &
$(1,+1),\ (3,+1)$ & $(3,3),\ (5,3)$ & $+1/72$ \\
$211$ & $211\!\times433^*$ &
$(2,-2),\ (4,-2)$ & $\boldsymbol{(1,-1)},\ (3,-1),\ (5,-1)$ & $-7/32$ \\
$322$ & $322\!\times433^*$ &
$(1,-1),\ (3,-1),\ (5,-1)$ &
$\boldsymbol{(1,1)},\ (3,1),\ (5,1),\ (7,1)$ & $-23/288$ \\
$211$ & $211\!\times311^*$ &
$(0,0),\ (2,0)$ & $\boldsymbol{(1,1)},\ (3,1)$ &
$-7/36^{\rm SR}$ \\
$\ldots$ & $\ldots$ & $\ldots$ & $\ldots$  & $\ldots$ \\
\hline
\multicolumn{5}{|l|}{\textbf{Vector}} \\
$n\ell j m$ & $n\ell j m \!\times n\ell j m^*$ & $(L, M)$ & $(\ell_x,j_x,m_x)$ & \\
$1011$ & $1011\!\times n122^*$ \; ($n\ge2$) &
$(1,-1)$ &
$\boldsymbol{(1,0,0)},\ (1,1,0),\ (1,2,0)$ &
$-1+1/(2n^2)$ \\
$2122$ & $2122\!\times1011^*$ &
$(1,+1)$ & $(2,3,3)$ & $+1/4$ \\
$1011$ & $1011\!\times3233^*$ &
$(2,-2)$ &
$\boldsymbol{(2,1,-1)},\ (2,2,-1),\ (2,3,-1)$ & $-17/18$ \\
$2122$ & $2122\!\times3233^*$ &
$(1,-1),\ (3,-1)$ &
\begin{tabular}[t]{@{}c@{}}
$\boldsymbol{(0,1,1)}$ \\
$(2,1,1),\ (2,2,1),\ (2,3,1)$ \\
$(4,3,1),\ (4,4,1),\ (4,5,1)$
\end{tabular}
& $-7/36$ \\
$1011$ & $1011\!\times2111^*$ &
$(1,0)$ & $\boldsymbol{(1,1,1)},\ (1,2,1)$ &
$-7/8^{\rm SR}$ \\
$3233$ & $3233\!\times2122^*$ &
$(1,+1),\ (3,+1)$ & $(3,4,4),\ (5,4,4),\ (5,5,4),\ (5,6,4)$ &
$+1/72$ \\
$3233$ & $3233\!\times1011^*$ &
$(2,+2)$ & $(4,5,5)$ &
$+7/18$ \\
$\ldots$ & $\ldots$ & $\ldots$ & $\ldots$  & $\ldots$ \\
\hline
\end{tabular}
\caption{Summary of the self-gravity transitions that transfer an initial state $a$ into a driven mode $X$ through a density sourced by $b$ and $b'$. The positive or negative sign of the driven mode energy $E_x$ determines whether the wave decays ($E_x < 0$) or propagates ($E_x > 0$) away from the system. Bound modes are absorbed at the black hole horizon, with absorption rates $\Gamma_{\rm abs} \propto \alpha^{4\ell_x+7}(\omega_x - m_x \Omega_{\rm BH})$ for a scalar and $\propto \alpha^{2\ell_x+2j_x+7}(\omega_x - m_x \Omega_{\rm BH})$ for a vector; states with the lowest $\ell_x, j_x$ values are therefore absorbed most efficiently and are highlighted in bold in the $4^{\rm th}$ column. Depending on the black hole spin, states with $m_x>0$ can superradiate instead of being absorbed if $(\omega_x - m_x \Omega_{\rm BH})<0$. The superscript SR on the value of $E_x$ denotes that the state is superradiant for the black hole spin at the parent level saturation.}
\label{tab:auger_rates}
\end{table}
 
Following the approach of Ref.~\cite{Foster:2026nuz}, we write the solution to Eq.~\eqref{eq:coulomb_inhomogeneous} as a superposition of responses to a point source via a Green's function $\mathcal{G}_{\ell_x}$,
\begin{align}
    u_\zeta(x) &= \int_0^\infty \dd x'\, \mathcal{G}_{\ell_x}(x,x')\, x' \hat S_\zeta(x'), \label{eq:greens_sup}\\
    \delta(x-x') &= \left[\frac{1}{2}\frac{\partial^2}{\partial x^2} + \frac{1}{x} - \frac{\ell_x(\ell_x+1)}{2x^2} + \epsilon \right] \mathcal{G}_{\ell_x}(x,x'), \label{eq:greens_def}
\end{align}
where $\mathcal{G}_{\ell_x}$ obeys the same boundary conditions as $u_\zeta$. To solve for the Green's function, we require that the solution be regular at the origin. At large $x$, where the source vanishes and Eq.~\eqref{eq:coulomb_inhomogeneous} reduces to its homogeneous form, we require $u_\zeta$ to be purely outgoing for $E_x>0$ and decaying for $E_x<0$. Therefore $\mathcal{G}_{\ell_x}$ is built of two pieces: a regular-at-the-origin piece, $v^{\rm reg}_{\ell_x}$, and a piece that captures the large-$x$ behavior, $v^{\infty}_{\ell_x}$:
\begin{equation}
\label{eq:greens_sol}
    \mathcal{G}_{\ell_x}(x,x') =2
    \begin{cases}
        \dfrac{v^{\infty}_{\ell_x}(x')}{\mathcal{W}_{\ell_x}}\, v^{\rm reg}_{\ell_x}(x), & x<x', \\[10pt]
        \dfrac{v^{\rm reg}_{\ell_x}(x')}{\mathcal{W}_{\ell_x}}\, v^{\infty}_{\ell_x}(x), & x>x',
    \end{cases}
    \qquad
    \mathcal{W}_{\ell_x} = v^{\rm reg}_{\ell_x} \frac{\dd v^{\infty}_{\ell_x}}{\dd x} - \frac{\dd v^{\rm reg}_{\ell_x}}{\dd x}\, v^{\infty}_{\ell_x},
\end{equation}
where $\mathcal{W}_{\ell_x}$ is the Wronskian and is $x$-independent. The normalizations $2v^{[\infty/\rm reg]}_{\ell_x}(x')/\mathcal{W}_{\ell_x}$ are fixed by demanding continuity at $x=x'$ and a jump in the first derivative. We treat the two cases $E_x>0$ and $E_x<0$ separately in the next two sections, solving for the functions $v^{[\infty/\rm reg]}_{\ell_x}$ in each case and using these to find $u_\zeta(x)$ according to Eq.~\eqref{eq:greens_sup}.

\subsection{\texorpdfstring{Emission ($E_x > 0$)}{Emission (Ex > 0)}}
\label{app:auger_emission}
 
For the emission channel, we are looking for outgoing solutions of Eq.~\eqref{eq:coulomb_inhomogeneous} with positive energy relative to the rest mass. For these energies, Eq.~\eqref{eq:greens_def} is the radial part of the Coulomb wave equation when $x\neq x'$.  Defining $k \equiv \sqrt{2\epsilon}$, the solutions entering Eq.~\eqref{eq:greens_sol} are,
 \begin{align}
\label{eq:greens_emission}
    v^{\rm reg}_{\ell_x} = F_{\ell_x}\!\left(-\tfrac{1}{k}, kx\right) \qquad \text{ and }  
    \qquad v^{\infty}_{\ell_x} = H^{+}_{\ell_x}\!\left(-\tfrac{1}{k}, kx\right) \ ,
\end{align}
giving $\mathcal{W}_{\ell_x} = -k$. Here $F_{\ell}$ is the regular Coulomb function and $H^+_{\ell} = G_{\ell} + iF_{\ell}$ is the outgoing combination with the irregular Coulomb function $G_{\ell}$. Using this together with Eq.~\eqref{eq:greens_sol} one finds that the radial solution according to Eq.~\eqref{eq:greens_sup} is
\begin{align}
\label{eq:amp_emission}
    u_\zeta(x\to\infty) \simeq -\frac{2I_\zeta}{k}\, H^{+}_{\ell_x}\!\left(-\tfrac{1}{k}, kx\right), \qquad 
    I_\zeta \equiv \int_0^\infty \dd x\, F_{\ell_x}\!\left(-\tfrac{1}{k}, kx\right)\, x \hat S_\zeta(x) \ .
\end{align}

For the remainder of this section, we specialize to the vector case; the scalar version of this calculation is done in Refs.~\cite{Foster:2026nuz, Boskovic:2026boh}. The total power radiated to infinity in the asymptotically flat spacetime is given by the time-averaged energy flux,
\begin{equation}
    P_\infty = \lim_{r\to\infty} r^2 \int \dd\Omega\, \langle T^{0r} \rangle,
\end{equation}
where $T^{0i} = (\vect{E}\times\vect{B})^i + \mu^2 A^0 A^i$ for a massive vector field. Recalling that the driven field is $\vect{A}(t,\vect{r}) = [D\,X(\vect{r})\,e^{-i\omega_x t}+{\rm c.c.}]/\sqrt{2\mu}$, using the Lorenz condition $\partial_t A^0 + \nabla\cdot\vect{A} = 0$, and taking the
outgoing radial solution given by Eq.~\eqref{eq:amp_emission} for $X(\vect{r})$ in Eq.~\eqref{eq:X_expansion}, it can be shown that to leading order in $1/r$ and $\alpha$,
\begin{equation}
    \langle T^{0r} \rangle \simeq |D|^2\, {\rm Im}(X^* \cdot \partial_r X) \simeq \alpha\mu k\, |D|^2 |X|^2,
\end{equation}
which matches the result for a scalar field~\cite{Foster:2026nuz}. Since each emitted particle carries energy $\simeq\mu$, the number flux at infinity is
\begin{equation}
    \dot{N}_\infty = \frac{P_\infty}{\mu} = \lim_{r\to\infty} r^2 \int \dd\Omega\, \alpha k\, |D|^2 |X|^2 = N_a N_b N_{b'}\, G^2\mu^5\, \frac{4}{k} \sum_\zeta |I_\zeta|^2 \equiv N_a N_b N_{b'}\, \Gamma_{a\times b}^{b' \times \infty},
\end{equation}
where we used Eqs.~\eqref{eq:X_expansion} and \eqref{eq:amp_emission}, $|v^\infty_{\ell_x}|\to 1$ at large $x$, the orthonormality of the $\mathcal{Y}_\zeta$, and $|c_{n\ell jm}|^2 = N_{n\ell jm}$ to restore the normalization of the driven wave [see Eq.~\eqref{eq:driven_wave_decomposed}], $|D|^2 = N_a N_b N_{b'}$. The sum runs over all allowed channels $\zeta$. Writing $G\mu^2 = \alpha^2/(GM^2)$, the rate becomes
\begin{equation}
\label{eq:emission_rate_generic_app}
    \Gamma_{a\times b}^{b' \times \infty} \simeq c_{\rm em}\, \frac{\mu \alpha^4}{(GM^2)^2}, \qquad c_{\rm em} \equiv \frac{4}{k}\sum_\zeta |I_\zeta|^2,
\end{equation}
where $c_{\rm em}$ is the process-specific emission coefficient used in Sec.~\ref{sec:auger_vector}.

\subsection{\texorpdfstring{Absorption ($E_x < 0$)}{Absorption (Ex < 0)}}
\label{app:auger_absorption}
 
The absorption channel corresponds to driven states falling into the black hole with negative energy relative to the rest mass, $E_x<0$. For these energies, the homogeneous version of Eq.~\eqref{eq:coulomb_inhomogeneous} corresponds to Whittaker's equation. Defining $\beta \equiv \sqrt{-2\epsilon}$ and $\nu \equiv 1/\beta$, its solutions are the Whittaker functions of the first and second kind, $M_{\nu,\ell_x+1/2}$ and $W_{\nu,\ell_x+1/2}$, respectively. The Green's function satisfying Eq.~\eqref{eq:greens_def} is therefore composed of
\begin{equation}
\label{eq:whittaker_radial_sols}
    v^{\rm reg}_{\ell_x} = M_{\nu,\,\ell_x+\frac12}(2\beta x) \qquad \text{ and } \qquad 
    v^{\infty}_{\ell_x} = W_{\nu,\,\ell_x+\frac12}(2\beta x).
\end{equation}
The corresponding Wronskian is $\mathcal{W}_{\ell_x} = -2\beta\,(2\ell_x+1)!/\Gamma(\ell_x+1-\nu)$. Inserting these solutions into Eq.~\eqref{eq:greens_sol}, and using the fact that $M_{\nu,\ell_x+1/2}(2\beta x) \approx (2\beta x)^{\ell_x+1}$ for $2\beta x \ll 1$, one finds that the radial solution [see Eq.~\eqref{eq:greens_sup}] is
\begin{equation}
     u_\zeta(x\to 0) \simeq A_\zeta\, x^{\ell_x+1}, \qquad
    A_\zeta = -\frac{2(2\beta)^{\ell_x}\,\Gamma(\ell_x+1-\nu)}{(2\ell_x+1)!} \int_0^\infty \dd x\, W_{\nu,\,\ell_x+\frac12}(2\beta x)\, x \hat S_\zeta(x). 
    \label{eq:amp_absorption}
\end{equation}
 
For the remainder of this section, we specialize to the vector case. To determine the absorption rate of the driven state, we build on the calculation of the instability rate for vector superradiance carried out in Ref.~\cite{Baumann:2019eav}. This instability rate corresponds to the imaginary part of the state's energy and is determined by solving the radial equation in three overlapping regions from the horizon outwards and matching the solutions in their overlaps. In the far zone, the radial equation is the hydrogenic one [i.e., Eq.~\eqref{eq:coulomb_inhomogeneous} with zero on the right-hand side], so the wave is naturally described by its orbital angular momentum $\ell$. In the near zone, the field's behavior approaches that of a massless vector field governed by the Teukolsky equation, which depends on the spin $s$ of the field, so the wave is well described by its total angular momentum $j$ rather than by $\ell$; an intermediate zone interpolates between the two. Matching the leading-order coefficients in $\alpha$ wherever adjacent zones overlap determines the energy, whose imaginary part gives the instability rate~\cite{Baumann:2019eav}:
\begin{equation}
\label{eq:instability_rate}
    \text{Im}(\omega_{n\ell jm}) = 2\tilde{r}_+ C_{n\ell j}\, g_{jm}\,(m\Omega_{\rm BH} - \omega_{n\ell jm})\,\alpha^{2\ell+2j+5}\,, \qquad \text{for } j = \ell \pm 1, \ell\,,
\end{equation}
where the horizon factor is
\begin{equation}
    g_{jm} \equiv \prod_{i=1}^{j}\left(i^2\left(1-\chi^2\right) + \left(m\chi - 2\tilde{r}_+\alpha\frac{\omega_{n\ell jm}}{\mu}\right)^2\right),
\end{equation}
and
\begin{equation}
    C_{n\ell j} \equiv \frac{2^{2\ell+2j+1}(n+\ell)!}{n^{2\ell+4}(n-\ell-1)!}\left[\frac{\ell!}{(\ell+j)!(\ell+j+1)!}\right]^2\left[1+\frac{2\,(1+\ell-j)\,(1-\ell+j)}{\ell+j}\right]^2.
\end{equation}
For $\alpha \ll 1$, $C_{n\ell j}$ can be factored into two pieces,
\begin{equation}
\label{eq:C_nlj_short}
    C_{n\ell j} = \lvert a_{n\ell}\rvert^2 K_{\ell j} \ .
\end{equation}
Here, $\lvert a_{n\ell} \rvert^2$ is the squared dimensionless amplitude of the far-zone radial solution, and $K_{\ell j}$ is a factor that comes out of the matching and depends only on the angular quantum numbers. For superradiance without self-gravity, the far-zone radial solution is the radial hydrogen wavefunction, which behaves as $R_{n\ell}(r) \simeq a_0^{-3/2}\, a_{n\ell}\, (r/a_0)^{\ell}$ when $r \ll a_0$, with
\begin{equation}
    \lvert a_{n\ell} \rvert^2 = \left(\frac{2}{n}\right)^{2\ell+3} \frac{(n+\ell)!}{2n\,(n-\ell-1)!\,\left[(2\ell+1)!\right]^2} \ .
\end{equation}
This factorization holds to leading order in $\alpha$, and it remains valid for any perturbation on top of the Coulomb potential, as long as the perturbation is small enough not to modify the radial equations, and therefore the solutions, in the near and intermediate zones. In that case, the perturbation only changes the far-zone solution, and hence $\lvert a_{n\ell}\rvert^2$, while $K_{\ell j}$ is unchanged. Since the Coulomb potential is already dropped in the near and intermediate regions, a conservative requirement is that the perturbation be smaller than the Coulomb potential in those regions. For self-gravity, the potential near the center of the cloud is roughly $-GM_c\mu/a_0\sim-(M_c/M)\,\alpha^2\mu$; this demands that $(M_c/M)\,\alpha^2\mu\lesssim\alpha/r \Rightarrow (M_c/M)r\lesssim a_0$. Since $r\ll a_0$ in the relevant regions, this is automatically satisfied for $M_c\lesssim M$, so the factorization in Eq.~\eqref{eq:C_nlj_short} holds throughout the regime of interest.
 
To get the absorption rate for the driven wave from the instability rate in Eq.~\eqref{eq:instability_rate}, we replace $\lvert a_{n\ell} \rvert^2$ in Eq.~\eqref{eq:C_nlj_short} with the squared amplitude of the absorbed state $X$ [see Eq.~\eqref{eq:driven_wave_decomposed}], $\lvert D\rvert^2 (G\mu^2/\alpha)^2\lvert A_\zeta\rvert^2$, where the prefactor comes from the choice of normalization in Eq.~\eqref{eq:X_expansion} and $A_\zeta$ is as given in Eq.~\eqref{eq:amp_absorption}. We also multiply by $-2$, since $\Gamma_{n\ell jm}$ in Ref.~\cite{Baumann:2019eav} corresponds to Im($\omega_{n\ell jm}$), so that the black hole absorbs a state at a rate $\Gamma_{n\ell jm} = -2\text{Im}(\omega_{n\ell jm})$. Using $|D|^2 = N_a N_b N_{b'}$ and $G\mu^2 = \alpha^2/(GM^2)$, the driven wave $X$ is absorbed at a rate $N_aN_bN_{b'}\,\Gamma_{a\times b}^{b' \times {\rm BH}}$, with
\begin{equation}
    \Gamma_{a\times b}^{b' \times {\rm BH}} = \frac{\mu\alpha^4}{(GM^2)^2}\, 4\tilde r_+ \sum_{\zeta} K_{\ell_xj_x}\,g_{j_xm_x}\,\frac{\omega_x-m_x\Omega_{\rm BH}}{\mu}\,\alpha^{2\ell_x+2j_x+3}\,\lvert A_\zeta\rvert^2,
\label{eq:GammaH}
\end{equation}
where $g_{j_x m_x}$ is evaluated at the driven frequency $\omega_x$, and $K_{\ell j}$ can be solved for by rearranging Eq.~\eqref{eq:C_nlj_short}:
\begin{equation}
    K_{\ell j} = 2^{2j-1} \left[ \frac{\ell! \ (2\ell+1)!}{(\ell+j)! \ (\ell+j+1)!}\right]^2\left[1+\frac{2(1+\ell-j)(1-\ell+j)}{\ell+j}\right]^2.
\end{equation}
For cross-scattering ($a \neq b$), the occupation numbers then evolve as $\dot N_{b'}=-\dot N_a=-\dot N_b=\Gamma_{a\times b}^{b' \times {\rm BH}}\,N_aN_bN_{b'}$, while for self-scattering ($a=b$), $\dot N_{b'}=\Gamma_{a\times a}^{b' \times {\rm BH}}\,N_a^2N_{b'}$ and $\dot N_a=-2\,\Gamma_{a\times a}^{b' \times {\rm BH}}\,N_a^2N_{b'}$.
 
The dominant channels are $(\ell_x,j_x)=(0,1)$ and $(1,0)$. For these channels, the rate becomes
\begin{equation}
\label{eq:absorption_rate_generic_app}
    \Gamma_{a\times b}^{b' \times {\rm BH}} \simeq c_{\rm abs}\, \frac{\tilde r_+\,\mu\,\alpha^{9}}{(GM^2)^2}, \qquad c_{\rm abs} \equiv 4 K_{\ell_xj_x}\,g_{j_xm_x}\,\frac{\omega_x-m_x\Omega_{\rm BH}}{\mu}\,\lvert A_\zeta\rvert^2,
\end{equation}
where $c_{\rm abs}$ is the process-specific absorption coefficient used in Sec.~\ref{sec:auger_vector}.

\section{Superradiance cloud time evolution}
\label{app:time-evolution}

In this appendix, we present the main equations required to account for kinetic mixing for the $m=1$ level (App.~\ref{app:kinetic_mixing-time-evolution}) and self-gravity effects for the $m=2$ level (App.~\ref{app:2122-time-evolution}) in the time evolution of the superradiance clouds. For each case, we give the time-evolution function $F(t)$ introduced in Eq.~\eqref{eq:define_mass_F}, together with the two quantities that enter the event density distributions of Eqs.~\eqref{eq:dfdhdf_disk_2_SSB} and~\eqref{eq:dfdhdf_disk_nof_SSB}: $\bar t$, the time elapsed since the start of the emission phase at which a cloud at distance $d$ produces the observed strain $h$ [i.e., $F(\bar t)=d_h/d$]; and $\dot F(\bar t)$, its time derivative evaluated at that time.

\subsection{Level 1011 with kinetic mixing}
\label{app:kinetic_mixing-time-evolution}

As described in Sec.~\ref{sec:kinetic_mixing}, for finite kinetic mixing the 1011 cloud can source a charged plasma and emit electromagnetic radiation with the luminosity of Eq.~\eqref{eq:EM_lum}, depleting on a timescale $\tau_{\rm EM}(\varepsilon)=M_c/L_{\rm EM}$. Both electromagnetic and GW emission play a role in the depletion of the cloud, and the full evolution is given by Eq.~\eqref{eq:Mceq_finiteeps}, with $\taugw \equiv \tau_{{\rm GW},1}$ defined in Sec.~\ref{subsec:rates_and_evolution}. Throughout this subsection, $t$ is measured from the saturation of the 1011 level, at black hole age $\tau_i=\tausr^{1011}$ (see Tab.~\ref{tab:vector-emission-intervals}).

The cloud mass is approximately given by $M_c(t)=\mu N_1(t)$; therefore, the time evolution that is needed to predict the continuous wave signals follows from Eq.~\eqref{eq:Mcevo_finiteeps},
\begin{equation}
    \frac{\dd M_c}{\dd t}
    =-\frac{M_c^2}{\taugw M_c^s}
     -\frac{M_c}{\tau_{\rm EM}},
    \qquad M_c(0)=M_c^s \ .
\end{equation}
The time-evolution function $F(t)$ is then
\begin{equation}
\label{eq:F_GW_EM}
    F(t, \varepsilon) = e^{t/\tau_{\rm EM}} + \frac{\tau_{\rm EM}}{\taugw}(e^{t/\tau_{\rm EM}}-1) \ ,
\end{equation}
where the $\varepsilon$ dependence of $F$ comes from $\tau_{\rm EM}$ [see the discussion below Eq.~\eqref{eq:EM_lum}]. Using this $F(t)$ and following the steps outlined in Sec.~\ref{subsec:strain_and_freq_dist}, we find
\begin{equation}
\label{eq:tbar_Fdot-GW-kinteic}
    \bar{t} = \tau_{\rm EM} \ln \left[\frac{\frac{d_h}{d} \taugw + \tau_{\rm EM}}{\taugw+\tau_{\rm EM}} \right]
    \qquad \qquad \dot F(\bar t) = \frac{1}{\taugw}\left(1 + \frac{d_h \taugw}{d\ \tau_{\rm EM}} \right).
\end{equation}
In the limit of small kinetic mixing,
$\tau_{\rm EM} \gg (d_h/d)\taugw$, we recover the
GW-only evolution, with
$\bar{t} \simeq \taugw(d_h/d-1)$ and
$\dot{F}(\bar{t}) \simeq 1/\taugw$. Substituting the expression for $\dot F(\bar t)$ given in Eq.~\eqref{eq:tbar_Fdot-GW-kinteic} into Eq.~\eqref{eq:dfdhdf_disk_nof_SSB} gives the strain distribution for the $1011$ level with finite kinetic mixing. The distance integration bounds are given by Eq.~\eqref{eq:d_range}, using Eqs.~\eqref{eq:F_GW_EM} and \eqref{eq:tbar_Fdot-GW-kinteic}. The upper limit on the spin-up rate, which enters the bounds, is in this case given by
\begin{equation}
\label{eq:fdot_d_dark_photon}
     \left( \frac{d^2}{d_h^2} +  \frac{d}{d_h}\frac{\taugw}{\tau_{\rm EM}} \right) \leq \frac{\dot{f}_{\rm max}}{f_\mu\Delta_c^s}\taugw \qquad \rightarrow \qquad d \leq \frac{d_h}{2} \left[\sqrt{\frac{\taugw^2}{\tau_{\rm EM}^2} + 4 \frac{\dot{f}_{\rm max}\taugw }{f_\mu\Delta_c^s} } - \frac{\taugw}{\tau_{\rm EM}}\right].
\end{equation}

\subsection{Level 2122 with self-gravity}
\label{app:2122-time-evolution}

As described in Sec.~\ref{subsec:rates_and_evolution}, after saturation, the first $m=2$ vector level (2122) reaches equilibrium with the first $m=3$ level (3233) through mixing mediated by self-gravity. Both self-gravity processes and GW emission play a role in the depletion of the cloud, and the full evolution is given by Eq.~\eqref{eq:Na_dot}, with $\tau_{\rm SG}$ and $\taugw \equiv \tau_{{\rm GW},2}$ defined in Sec.~\ref{subsec:rates_and_evolution}. Throughout this subsection, $t$ is measured from the onset of the balanced phase, at black hole age $\tau_i=\tausr^{2122}+\tau_{\rm eq}^{2\leftrightarrow3}$ (see Tab.~\ref{tab:vector-emission-intervals}).

The cloud mass is approximately given by $M_c(t) = \mu N_2(t)$; therefore, the time evolution that is needed to predict the continuous wave signals in Sec.~\ref{sec:CWs} follows from Eq.~\eqref{eq:Na_dot},
\begin{equation}
    \frac{\dd M_c}{\dd t}
    =-\frac{M_c^2}{\taugw M_c^s}
     -\frac{M_c^3}{\tau_{\rm SG}(M_c^s)^2},
    \qquad M_c(0)=M_c^s \ .
\end{equation}
The time-evolution function $F(t)$ obeys
\begin{equation}
    \dot F(t)=\frac{1}{\taugw}+\frac{1}{\tau_{\rm SG}F(t)},
    \qquad F(0)=1 ,
\end{equation}
with implicit solution
\begin{equation}
    \frac{t}{\taugw}
    = F(t)-1-\frac{\taugw}{\tau_{\rm SG}}
      \ln\!\left[\frac{\tau_{\rm SG}F(t)+\taugw}
                       {\tau_{\rm SG}+\taugw}\right],
    \label{eq:vector_SG_implicit}
\end{equation}
which, with $F=N_2^s/N_2$, also gives the time at which the cloud has reached a certain occupation number. Alternatively, the full solution for the 2122 cloud occupation number can be written explicitly in terms of the $-1$ branch of the Lambert W function, $W_{-1}$, as
\begin{equation}
\label{eq:scalar_auger_implicit}
    N_2(t) = \frac{N_2^s\,\tau_{\rm SG}/\tau_{\rm GW}} {
    -W_{-1}\!\left[
    -\left(1+\frac{\tau_{\rm SG}}{\tau_{\rm GW}}\right)
    \exp\!\left(
    -1-\frac{\tau_{\rm SG}}{\tau_{\rm GW}}
    -\frac{t\,\tau_{\rm SG}}{\tau_{\rm GW}^2}
    \right)\right]-1},
\end{equation}
where $-W_{-1} \geq 1$. Following the steps of Sec.~\ref{subsec:strain_and_freq_dist}, we find:
\begin{align}
\label{eq:tbar_Fdot_SG}
    \bar t &=
    \taugw\left(\frac{d_h}{d}-1\right)
    -\frac{\taugw^2}{\tau_{\rm SG}}
     \ln\!\left[\frac{\tau_{\rm SG}d_h/d+\taugw}
                      {\tau_{\rm SG}+\taugw}\right], \nonumber\\
    \dot F(\bar t)&=\frac{1}{\taugw}+\frac{d}{\tau_{\rm SG}d_h}.
\end{align}
Substituting this $\dot F(\bar t)$ into Eq.~\eqref{eq:dfdhdf_disk_nof_SSB} gives the strain distribution for 2122 clouds depleted by GW emission and self-gravity mixing. The integration bounds for the distance are given by Eq.~\eqref{eq:d_range}, using Eqs.~\eqref{eq:vector_SG_implicit} and \eqref{eq:tbar_Fdot_SG}, and the upper limit on the spin-up rate is
\begin{equation}
    \label{eq:fdot_vector_auger}
    \frac{1}{\taugw}\left(\frac{d}{d_h}\right)^2
    +\frac{1}{\tau_{\rm SG}}\left(\frac{d}{d_h}\right)^3
    \leq \frac{\dot{f}_{\rm max}}{f_\mu\Delta_c^s}.
\end{equation}
The left-hand side is increasing for $d\geq0$, so its unique positive crossing of the bound sets the spin-up distance cut.

\section{GW waveforms for the 1011 and 2122 levels}
\label{app:higher_multipoles}

In this appendix, we describe the gravitational waveforms emitted by the 1011 and 2122 clouds and compare them with the quadrupolar template assumed by continuous wave searches. Throughout this appendix, we denote the cloud's angular quantum numbers by $\ell_{\rm SR}$ and $m_{\rm SR}$, reserving $\ell$ and $m$ for the GW multipoles. Since $m=2m_{\rm SR}$, the 1011 and 2122 levels emit gravitational waves with $m=2$ and $m=4$, respectively.

Following Ref.~\cite{Siemonsen:2022yyf}, far from the source, at polar inclination $\iota$ and azimuthal angle $\varphi$, the two GW polarizations emitted by a superradiance cloud can be expanded in spin-weighted spherical harmonics, ${}_{-2}Y_{\ell m}(\iota, \varphi) = {}_{-2}S_{\ell m}(\iota) e^{im\varphi}$,\footnote{Normalized as $\int_{-1}^{1} \dd \cos\iota\, {}_{-2}S^{*}_{\ell m}(\iota)\, {}_{-2}S_{\ell m}(\iota) = 1$.} as
\begin{align}
\label{eq:Htot}
    H_{+} & = \frac{1}{r} \sum_{\ell \geq m} |h_{\ell m}| \left[{}_{-2}S_{\ell m}(\iota) + (-1)^\ell {}_{-2}S_{\ell -m}(\iota) \right] \cos \left[\phi(t) - m\varphi - \tilde{\phi}_{\ell m} \right] \equiv h_+(h_0, \iota)\cos \Phi (t), \nonumber  \\
    H_{\times} & = \frac{1}{r} \sum_{\ell \geq m} |h_{\ell m}| \left[{}_{-2}S_{\ell m}(\iota) - (-1)^\ell {}_{-2}S_{\ell -m}(\iota) \right] \sin \left[\phi(t) - m\varphi - \tilde{\phi}_{\ell m}\right] \equiv h_\times(h_0, \iota) \sin \left[ \Phi (t) +\delta(\iota) \right],
\end{align}
where the phase $\phi(t) = 2\int_0^t \omega(t') \dd t'$ is set by twice the cloud's oscillation frequency and the amplitudes $|h_{\ell m}|$ are proportional to the cloud's mass.
The quantities on the right-hand side are defined to compare directly with the standard waveform used in continuous wave searches (see Sec.~\ref{sec:CWtemplates}). When multiple $\ell \geq m$ modes mix, the emitted signal deviates from the assumed waveform in two ways: the polar dependence is no longer the quadrupolar one of Eq.~\eqref{eq:pol_templ}, and the different phase offsets $\tilde{\phi}_{\ell m}$ shift the relative phase of the two polarizations away from $\pi/2$ by an angle $\delta$. 

In the small-$\alpha$ limit, the $\ell = m$ mode dominates~\cite{Siemonsen:2022yyf}, and Eq.~\eqref{eq:Htot} takes the form of the standard template of Eq.~\eqref{eq:CWtemplate}, with $\delta = 0$ and
\begin{align}
\label{eq:pol_templ_anym}
    h_{+/\times}(h_0, \iota) & = \left( \frac{|h_{m m}|}{r}\sqrt{\frac{5}{2}}\right)\sqrt{\frac{2}{5}}\left[{}_{-2}S_{m m}(\iota) \pm (-1)^m {}_{-2}S_{m -m}(\iota) \right] \equiv h_0 \sqrt{\frac{2}{5}}\left[{}_{-2}S_{m m}(\iota) \pm (-1)^m {}_{-2}S_{m -m}(\iota) \right] \nonumber \\
    \Phi(t) & = \phi(t) - m\varphi - \tilde{\phi}_{m m},
\end{align}
where the factor $\sqrt{2/5}$ recovers the conventional normalization of Eq.~\eqref{eq:pol_templ}, and the constant phase shift can be absorbed into $\Phi_0$ in Eq.~\eqref{eq:PhiSSB}. For the first level, $m_{\rm SR}=1$ ($m=2$), Eq.~\eqref{eq:pol_templ_anym} reproduces Eq.~\eqref{eq:pol_templ} exactly, while for the second level, $m_{\rm SR}=2$ ($m=4$), it gives the hexadecapolar pattern
\begin{align}
\label{eq:pol_templ_m4}
    h_{+}^{m_{\rm SR}=2}(\iota) & = h_0\frac{3}{2}\sqrt{\frac{7}{5}}\,\frac{1-\cos^4\iota}{2}, \qquad
    h_{\times}^{m_{\rm SR}=2}(\iota) = h_0\frac{3}{2}\sqrt{\frac{7}{5}}\cos\iota\,(1-\cos^2\iota).
\end{align}
Using \texttt{SuperRad}~\cite{Siemonsen:2022yyf, May:2024npn} and including higher multipoles, we verify that the polarization amplitudes and relative phase offset agree well with the single-mode predictions for $\alpha\lesssim 0.2$ ($0.3$) for the $m_{\rm SR}=1$ ($2$) level, while significant deviations from the respective quadrupolar and hexadecapolar patterns arise at larger couplings.

Despite the discrepancy between the waveform template used in continuous wave searches and the superradiance emission at large $\alpha$ and for the $m_{\rm SR}=2$ level, we argue in App.~\ref{app:waveform_mismatch} that the existing searches do not lose sensitivity to the signal in a completely blind search, when the source parameters $\lbrace h_0, \iota, \psi, \Phi_0 \rbrace$ are treated as unknown in the analysis. Rather, the issue in this case would arise in the event of a positive detection, leading to the wrong {\it best-fit} solution for the source parameters. For the interpretation of the upper limit on the continuous wave strain, one has to be cautious about the average over the polar angle, which can potentially differ from the quadrupolar case. However, as we show in App.~\ref{app:UL_interpretation}, in most cases the average over $\cos\iota$ actually leads to the same result, and in the most extreme cases it can deviate by at most a few percent. We first review the continuous wave template in App.~\ref{app:CWtemplate_details}.

\subsection{Continuous wave template}
\label{app:CWtemplate_details}

The arguments of Apps.~\ref{app:waveform_mismatch} and~\ref{app:UL_interpretation} rely on how the template depends on the source parameters, which we make explicit here. The template of Eq.~\eqref{eq:CWtemplate} is defined in the SSB frame, which fixes the source's line-of-sight direction $\hat{n}$ and polarization angle $\psi$. The beam pattern functions are
\begin{align}
    \label{eq:beam_pattern_fnc}
    F_{+} (\hat{n}, \psi; t_d) & = A_+(\hat{n}; t_d) \cos 2\psi + A_{\times}(\hat{n}; t_d) \sin 2\psi, \nonumber \\
    F_{\times} (\hat{n}, \psi; t_d) & = - A_{+}(\hat{n}, t_d) \sin 2\psi + A_{\times}(\hat{n}, t_d) \cos 2\psi ,
\end{align}
where the detector-specific functions $A_{+, \times}(\hat{n}, t_d)$ oscillate at the Earth's sidereal frequency and twice that~\cite{Astone:2010zz, LIGOScientific:2011msu}.

The small effective signal spin-down (or spin-up) rate as well as non-relativistic and relativistic corrections due to signal propagation from the source to the observer are taken into account in modeling the phase time evolution. We denote by $t_{\rm SSB}$ the arrival time measured in the SSB reference frame. The signal phase evolution, starting from a reference time $t_0$, is given by
\begin{align}
    \label{eq:PhiSSB}
    \frac{\Phi^{\rm SSB}(t_{\rm SSB})}{2\pi} & = \frac{\Phi_0}{2\pi} + \int_{t_0}^{t_{\rm SSB}} f(t') \dd t' \simeq \frac{\Phi_0}{2\pi} + f_0 (t_{\rm SSB} - t_0) + \frac{\dot{f}_0}{2}  (t_{\rm SSB} - t_0)^2, 
\end{align} 
where the last expression represents a second-order Taylor expansion that accounts for a small frequency derivative at the source, either intrinsic or from a possible local acceleration. The phase measured at the detector is given in terms of Eq.~\eqref{eq:PhiSSB}, as $\Phi(t_d) = \Phi^{\rm SSB}(t_{\rm SSB}(t_d))$, and the relation between the time at the SSB, $t_{\rm SSB}$, and the time at the detector, $t_d$, accounts for the relative motion of the detector on Earth with respect to the SSB, as
\begin{equation}
    \label{eq:tauSSB}
    t_{\rm SSB}(t_d) = t_d + \vec{r}(t_d) \cdot \hat{n} + \Delta_{E_\odot} - \Delta_{S_\odot}.
\end{equation}
Here $\vec{r}(t_d)$ is the position vector of the detector in the SSB frame and the corresponding term represents the vacuum delay between the arrival time at the observatory and the SSB (R{\o}mer delay); 
$\Delta_{E_\odot}$ is the relativistic Einstein delay due to the combined effect of gravitational redshift and time dilation caused by the motions of the Earth and other Solar System bodies; and $\Delta_{S_\odot}$ denotes the Shapiro delay, caused by propagation of the signal through curved spacetime near the Sun.

\subsection{Waveform reparameterization}
\label{app:waveform_mismatch}
Here we show how a blind search that looks for a continuous wave template such as the one described in Sec.~\ref{sec:CWtemplates} with free source parameters $\lbrace h_0, \iota, \psi, \Phi_0 \rbrace$ is also sensitive to signals that differ from it, including signals expected from superradiance clouds at higher levels or in the large gravitational coupling regime, as long as some choice of these parameters maps the true signal onto the template. Using Eq.~\eqref{eq:beam_pattern_fnc}, a signal with arbitrary polarization amplitudes $h_{+,\times}(h_0, \iota)$ and relative phase offset $\delta$ can be written as
\begin{align}
    \label{eq:CWsignal}
    h^{\rm true}(t_d) & =
    \begin{pmatrix}
        \cos \Phi(t_d) & \sin \Phi(t_d)
    \end{pmatrix}
    \begin{pmatrix}
        \cos \Phi_0 & \sin \Phi_0 \\
        -\sin \Phi_0 & \cos \Phi_0
    \end{pmatrix}
    \begin{pmatrix}
        1 & \sin \delta \\
        0 & \cos \delta
    \end{pmatrix}
    \begin{pmatrix}
        h_{+} & 0 \\
        0 & h_{\times}
    \end{pmatrix}
    \begin{pmatrix}
        \cos 2\psi & \sin 2 \psi \\
        -\sin 2 \psi & \cos 2\psi
    \end{pmatrix}
    \begin{pmatrix}
        A_{+} (\hat{n}; t_d) \\
        A_{\times} (\hat{n}; t_d)
    \end{pmatrix} \nonumber \\
     & \equiv \vec{\Phi}(t_d) \ R_{\Phi_0} \ N_{\delta} \ D_h(h_0, \iota) \ R_{2\psi}\ \vec{A}(\hat{n}; t_d),
\end{align}
where $R_a$ denotes a clockwise rotation by an angle $a$. The standard template has $N_\delta^{\rm templ} = \mathbb{1}$ and $D_h^{\rm templ}(h_0, \iota) = h_0\, {\rm diag}\!\left[(1+\cos^2\iota)/2,\ \cos\iota\right]$. The vectors $\vec{\Phi}(t_d)$ and $\vec{A}(\hat{n}; t_d)$ carry all the dependence on $\lbrace f, \dot{f}, \hat{n} \rbrace$, which determines how the data are processed and must match the template; the remaining four parameters enter only through the matrix product. The true signal is therefore indistinguishable from a template signal with parameters $\lbrace \tilde{h}_0, \tilde{\iota}, \tilde{\psi}, \tilde{\Phi}_0 \rbrace$ if
\begin{equation}
\label{eq:matrix_equiv}
    R_{\tilde{\Phi}_0} \ D^{\rm templ}_h(\tilde{h}_0, \tilde{\iota}) \ R_{2\tilde{\psi}} = R_{\Phi_0} \ N_{\delta} \ D_h(h_0, \iota) \ R_{2\psi}
\end{equation}
has a solution. Using $R_a^{-1} = R_a^T = R_{-a}$, this becomes
\begin{equation}
\label{eq:matrix_eq}
    R_{\theta} \ D^{\rm templ}_h(\tilde{h}_0, \tilde{\iota}) = N_{\delta} \ D_h(h_0, \iota) \ R_{\gamma} \equiv C,
\end{equation}
with $\theta \equiv \tilde{\Phi}_0-\Phi_0$ and $\gamma \equiv 2\psi - 2\tilde{\psi}$. The right-hand side satisfies
\begin{align}
\label{eq:quad_templ}
    C^T C & = R^T_{\gamma} \begin{pmatrix}
        h_{+}^2 & h_{+} h_{\times} \sin\delta \\
        h_{+} h_{\times} \sin\delta & h_{\times}^2
    \end{pmatrix} R_{\gamma} \equiv R^T_{\gamma} K R_{\gamma},
\end{align}
while the left-hand side gives $C^T C = {\rm diag}[(h^{\rm templ}_{+})^2, (h^{\rm templ}_{\times})^2]$. A solution therefore requires the rotation by $\gamma$ to diagonalize $K$, which fixes $\tilde{\psi}$ through
\begin{equation}
    \tan(4\psi-4\tilde{\psi}) = \tan2\gamma = -\frac{2 h_{+} h_{\times} \sin\delta}{h_{+}^2 - h_{\times}^2},
\end{equation}
and identifies the eigenvalues of $K$ with the squared template amplitudes,
\begin{equation}
    [h^{\rm templ}_{+, \times}(\tilde{h}_0, \tilde{\iota})]^2 = \frac{h_+^2 + h_\times^2 \pm \sqrt{(h_+^2 - h_\times^2)^2 + 4 h_+^2 h_\times^2 \sin^2\delta}}{2}.
\end{equation}
Both eigenvalues are non-negative, since ${\rm Tr}\, K = h_+^2 + h_\times^2$ and $\det K = (h_+ h_\times \cos \delta)^2$, and the solution satisfies $h^{\rm templ}_{+} \geq |h^{\rm templ}_{\times}|$, as required by Eq.~\eqref{eq:pol_templ}. A choice of $(\tilde{h}_0, \tilde{\iota})$ therefore always exists.\footnote{The only exception is $h_{+} = h_\times = 0$, which requires $\tilde{h}_0 = 0$, since no angle $\iota$ makes both quadrupolar polarizations vanish.} Finally, Eq.~\eqref{eq:matrix_eq} fixes $\tilde{\Phi}_0$ through
\begin{equation}
    \tan (\tilde{\Phi}_0-\Phi_0) = \frac{C_{12}}{C_{22}} = \frac{h_{+}\tan\gamma + h_\times \sin\delta}{h_\times \cos\delta}.
\end{equation}
A blind continuous wave search is therefore equally sensitive to the non-quadrupolar emission of superradiance clouds at large $\alpha$ or in the $m_{\rm SR} = 2$ level. In the case of a detection, however, the best-fit parameters would not correspond to the true source parameters unless the correct template were used in the fit.

\subsection{Interpretation of the strain upper limit}
\label{app:UL_interpretation}

Having established that blind continuous wave searches do not lose sensitivity to more generic, non-quadrupolar emission, we now want to consider how the upper limit on the strain amplitude $h_0$, which is obtained for a quadrupolar template, can be translated to the case of a more generic template.

For most searches, the upper limit on the strain, $h^{\rm CL}_0$, is derived using signal-injection and recovery simulations. A mock signal sample is injected in the data for a set of different $h_0$ values and $h^{\rm CL}_0$ is determined as the threshold amplitude for which a set fraction of the injected signals is properly recovered --- with the fraction determined by the desired CL of, {\it e.g.}, 90\% or 95\%. In this procedure, the injected signals are quadrupolar, with source parameters $\lbrace f, \dot{f}, \hat{n}, h_0, \iota, \psi, \Phi_0 \rbrace$, usually taken to be uniformly distributed within their allowed range. Given the computational cost of these simulations, we cannot repeat the same procedure for each template that deviates from quadrupolar. However, we can rely instead on the analytical prescription for deriving the upper limits $h^{\rm CL}_0$ for the FrequencyHough analysis pipeline~\cite{Astone:2014esa}, which has been validated against signal injection simulations~\cite{dicesare2021allsky}.

In the analytical derivation of App.~B of Ref.~\cite{Astone:2014esa}, the average over source parameters is carried out explicitly.
There it is shown that the strain upper limit scales as
\begin{equation}
    h_0^{\rm CL} \propto \frac{1}{\sqrt{\langle (h_{+}/h_0)^2 + (h_{\times}/h_0)^2 \rangle}},
\end{equation}
where the average is taken over $\cos\iota$. For the superradiant cloud signals in the small-$\alpha$ limit, where a single $\ell=m$ mode dominates, we can compute this average explicitly. Using the expression in Eq.~\eqref{eq:pol_templ_anym} for a generic $m$, we get
\begin{align}
\label{eq:cosiota_avg}
    \left\langle \left(\frac{h_{+}}{h_0}\right)^2 + \left(\frac{h_{\times}}{h_0}\right)^2  \right\rangle & = \frac{1}{2}  \int_{-1}^{1} \dd \cos\iota\ \frac{4}{5} \left[ ({}_{-2}S_{m m})^2 + ({}_{-2}S_{m -m})^2 \right] = \frac{4}{5},
\end{align}
which simply follows from the normalization of the $S_{\ell m}$ functions. Since this average is independent of the multipole mode $m$, the strain upper limit $h_0^{\rm CL}$ will be the same for clouds that are emitting in a pure $\ell=m$ mode, such as superradiance clouds in the small-$\alpha$ limit. For larger values of the gravitational coupling, the emission mixes different $\ell$ modes and the amplitude of each polarization and its dependence on the polar angle $\iota$ can differ significantly from the pure quadrupolar or hexadecapolar templates. Nevertheless, using \texttt{SuperRad}, we find that the root-mean-square strain amplitude $\sqrt{\langle h_+^2+h_\times^2\rangle}$ deviates from the single-mode prediction by at most $1.3\%$ for $m_{\rm SR}=1$ and $3\%$ for $m_{\rm SR}=2$, over the range of couplings explored, up to $\alpha=0.4$ and $\alpha=0.9$, respectively.

In this work, we therefore apply existing strain upper limits on emission from superradiance clouds in the first and second levels and we do not exclude large-$\alpha$ systems. The latter do not give appreciable contributions to the $m_{\rm SR} =1$ signals, since at large $\alpha$ clouds deplete quickly and most Galactic black holes are old enough that their clouds no longer emit appreciably today. The $m_{\rm SR} =2$ level takes longer to grow and has a longer lifetime, so it allows us to account for signals from large-$\alpha$ systems, which, for a fixed black hole mass distribution, probe higher boson masses.

\section{Black hole mass distribution from LVK merger rates}
\label{app:BBH_mergers}

\begin{figure}[t!]
    \centering 
    \includegraphics[width=\textwidth]{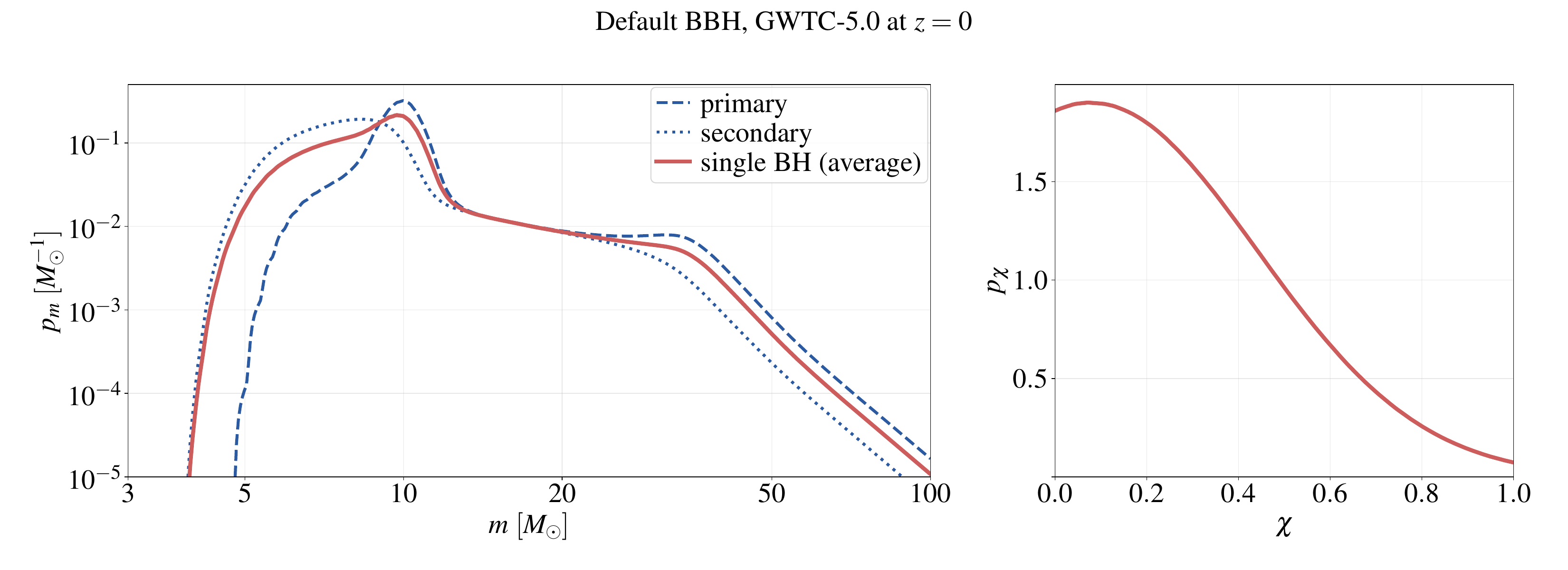}
    \caption{Normalized mass (left panel) and spin (right panel) distributions for the Default BBH GWTC-5.0 population model evaluated at $z=0$~\cite{LIGOScientific:2026ctl}. The single black hole mass distribution (solid red) is obtained by averaging the primary (dashed blue) and secondary (dotted blue) merging black hole probability densities, as described in the text [see Eqs.~\eqref{eq:dR_dm2} and \eqref{eq:avg_mass_prob}]. The full mass range $[3, 100]\ M_{\odot}$ and spin range $[0, 1]$ are considered, which include low masses and spins that are not well measured, but still represent physical regions of black hole parameters.}
    \label{fig:default_bbh_mass_spin}
\end{figure}

Here we describe how we obtain the mass and spin distributions for our population of Galactic black holes based on the measured BBH merger rates from the latest LVK population study from the Gravitational-Wave Transient Catalog 5.0 (GWTC-5.0)~\cite{LIGOScientific:2026ctl}. We consider two population models: {\it Default BBH}~\cite{Talbot:2018cva, LIGOScientific:2025pvj} and {\it Isolated Peak}~\cite{Godfrey:2023oxb, LIGOScientific:2025pvj}. The first one assumes a single population, while the second one fits mass and spin rates with two independent merger populations: one whose primary mass peaks at $m_1 \sim 10\ M_\odot$, and a continuum. These models assume independently and identically distributed spin magnitudes for the primary and secondary black holes.
Ref.~\cite{LIGOScientific:2026ctl} provides the following differential merger rates at a given redshift $z$,
\begin{equation}
    \frac{\dd \mathcal{R}}{\dd m_1}(m_1, z), \qquad \qquad \frac{\dd \mathcal{R}}{\dd q}(q, z), \qquad \qquad \frac{\dd \mathcal{R}}{\dd \chi}(\chi, z),
\end{equation}
for the primary mass $m_1$, the mass ratio $q$ and the spin $\chi$. Since we are using black holes in our Galaxy, we evaluate the distributions at $z=0$ and we will drop the redshift dependence below, for simplicity. When normalized by the total merger rate, these distributions give the probability densities
\begin{equation}
\label{eq:normalized_merger_rate}
    p_x(x) = \frac{1}{\int \dd x' \frac{\dd \mathcal{R}}{\dd x'}} \frac{\dd \mathcal{R}}{\dd x},
\end{equation}
where $x$ represents one of the variables $\lbrace m_1, q, \chi \rbrace$ (or the secondary mass $m_2$). Since the black hole spins are independent, $p_\chi(\chi)$ provides the black hole spin distribution that we need. For the mass distribution, on the other hand, we would like to consider the combined primary and secondary mass distributions, not to be biased towards high masses. We infer the secondary mass distribution from the mass ratio differential rate as follows. Given the conditional probability density  of the mass ratio $q$ for a merger whose primary mass is $m_1$, $p(q|m_1)$,
the differential rate of mergers with primary in $\dd m_1$ and mass ratio in $\dd q$ is
\begin{equation}
    \frac{\dd^2 \mathcal{R}}{\dd m_1 \dd q} = \frac{\dd \mathcal{R}}{\dd m_1} p(q|m_1), 
\end{equation}
where $p(q|m_1)$ is normalized to 1 for each $m_1$. The {\it Default BBH} model fits the mass ratio conditional probability with a power law~\cite{LIGOScientific:2025pvj},
\begin{equation}
    p(q|m_1) \propto q^{\beta_q} S(m_1 q|m_{2,{\rm low}}, \delta_{m,2}),
\end{equation}
where we omit the normalization for simplicity, and $S$ is a tapering function defined in App.~B3 of Ref.~\cite{LIGOScientific:2025pvj}, which ensures a smooth turn-on of the distribution in the range $(m_{2,{\rm low}}, m_{2,{\rm low}} + \delta_{m,2}]$. Changing variables from $q$ to $m_2 = q m_1$, with
$\dd q = \dd m_2/m_1$ at fixed $m_1$, we obtain
\begin{equation}
\label{eq:merger_rates}
    \frac{\dd^2 \mathcal{R}}{\dd m_1 \dd m_2}
    = \left. \frac{1}{m_1}
    \frac{\dd^2 \mathcal{R}}{\dd m_1 \dd q}
    \right|_{q = m_2/m_1}
    = \frac{1}{m_1} \frac{\dd \mathcal{R}}{\dd m_1}
    p\left(\frac{m_2}{m_1}\middle|m_1\right).
\end{equation}
The secondary mass differential merger rate is then given by integrating Eq.~\eqref{eq:merger_rates} over $m_1$,
\begin{equation}
\label{eq:dR_dm2}
    \frac{\dd \mathcal{R}}{\dd m_2} = m_2^{\beta_q} S(m_2 |m_{2,{\rm low}}, \delta_{m,2}) \int_{m_2}^\infty \dd m_1 \frac{\dd \mathcal{R}}{\dd m_1} \frac{1}{\int_0^{m_1} \dd m_2' (m_2')^{\beta_q} S(m_2'|m_{2,{\rm low}}, \delta_{m,2})}.
\end{equation}
After normalizing the individual mass differential merger rates using Eq.~\eqref{eq:normalized_merger_rate}, we find the averaged mass probability density as 
\begin{align}
\label{eq:avg_mass_prob}
    p_M(M) = \frac{p_{m_1}(M)+p_{m_2}(M)}{2}.
\end{align}
Fig.~\ref{fig:default_bbh_mass_spin} shows the mass and spin distributions $p_M(M)$ and $p_\chi(\chi)$ for the Default BBH GWTC-5.0 population model, which are used as $\dd f_M/\dd M$ and $\dd f_\chi/\dd \chi$ in the computation of the predicted continuous wave strain distributions in Eqs.~\eqref{eq:dfdhdf_disk_2_SSB} and \eqref{eq:dfdhdf_disk_nof_SSB}.

\begin{figure}[t!]
    \centering 
    \includegraphics[width=\textwidth]{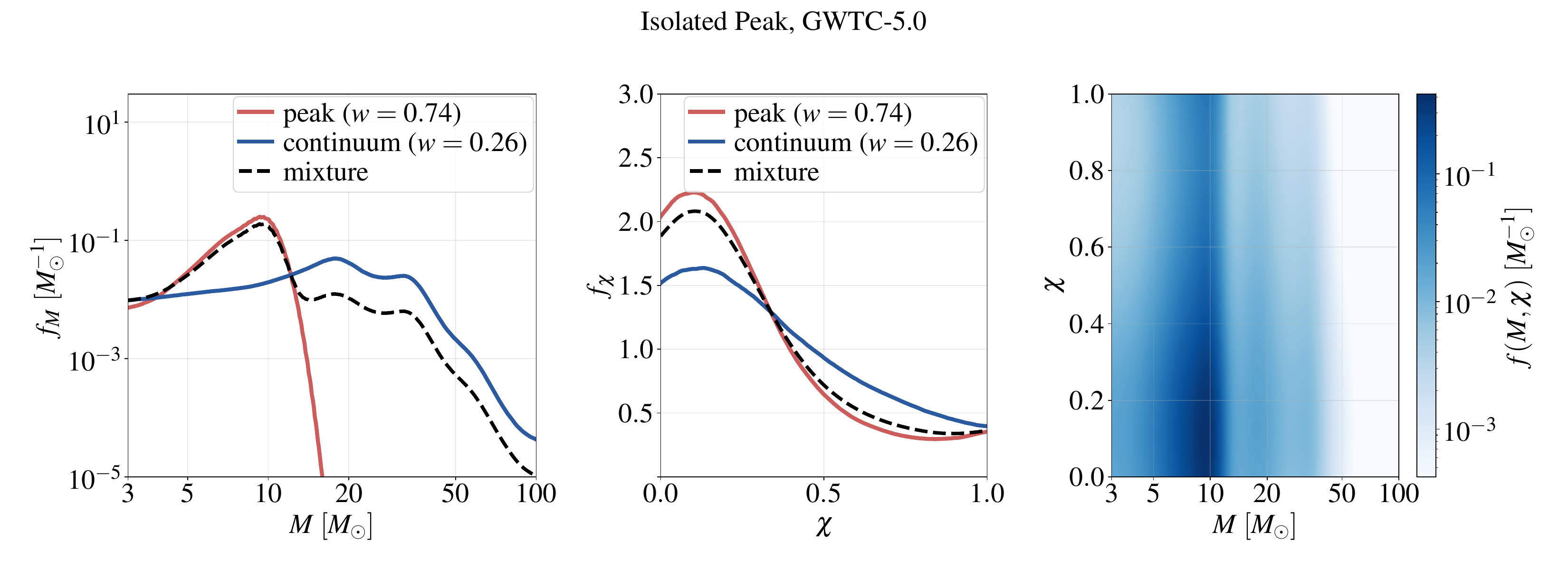}
    \caption{Mass and spin distributions for the Isolated Peak population from GWTC-5.0~\cite{LIGOScientific:2026ctl}. In this example, 74\% of black holes in this population come from a subpopulation with a peak mass at $10\,M_{\odot}$, and 26\% come from the continuum subpopulation. The dashed lines in the left and middle panels show the mass and spin distributions, respectively, for the combined population. Although the mass and spin are independent within each subpopulation, combining the subpopulations introduces a correlation between the two, which is illustrated in the right panel.}
    \label{fig:isopeak_bbh_mass_spin}
\end{figure}

The Isolated Peak model infers separable components for the mass and spin distributions for each of the two merger subpopulations, but
the rates provided in Ref.~\cite{LIGOScientific:2026ctl} are instead the marginal distributions conditioned on $m_2 > 3\ M_\odot$,
\begin{equation}
    p(q|m_2 > 3\,M_\odot)
    \propto p(q) \int \dd m_1\, p(m_1)
    \Theta(q m_1-3\,M_\odot).
\end{equation}
For each posterior sample and each subpopulation $s$ (peak or continuum),
we reconstruct the joint probability density
\begin{equation}
    p_s(m_1,q) = A_s(m_1) B_s(q)\,
    \Theta(qm_1-3\,M_\odot),
\end{equation}
where the functions $A_s$ and $B_s$ are determined numerically by requiring that the marginal distributions reproduce those provided in Ref.~\cite{LIGOScientific:2026ctl}. Changing variables from $q$ to $m_2$ as above, we obtain
\begin{equation}
    p_{m_2,s}(m_2) =
    \int_{m_2}^{\infty} \frac{\dd m_1}{m_1}\,
    p_s\left(m_1,\frac{m_2}{m_1}\right).
\end{equation}
We then average the primary and secondary mass distributions using Eq.~\eqref{eq:avg_mass_prob} to obtain the single black hole mass
distribution for each subpopulation. Finally, for each posterior sample, we combine the two subpopulations to obtain the joint mass and spin distribution
\begin{equation}
    \label{eq:isopeak_mass_spin}
    \frac{\dd f_{\chi M}}{\dd M\,\dd\chi}
    \propto \sum_{s=\mathrm{peak,cont}} w_s\,
    p_{M,s}(M)\,p_{\chi,s}(\chi),
\end{equation}
where $w_s$ is the fraction of mergers associated with each subpopulation, obtained by integrating the corresponding primary mass differential merger rate. Although mass and spin are independent within each subpopulation, their combination introduces a correlation between the two. We normalize the joint distribution over $M\in[3,100]\,M_\odot$ and $\chi\in[0,1]$, and adopt the pointwise median over posterior samples.

The main text only shows results for the Default BBH model, but the Isolated Peak model is also supported in our code. The comparison of continuous wave signals predicted with the Default BBH and Isolated Peak models is shown in Fig.~\ref{fig:strain_dist_bhtypes_wIsoPeak} in App.~\ref{app:bhpop_comp}, showing no significant difference between the two.

\section{Additional black hole population comparisons}
\label{app:bhpop_comp}

In this appendix, we show some of the same results presented in the main text, but for different black hole population choices and comment on how these choices affect our conclusions.

\begin{figure}[t!]
    \centering
    \includegraphics[width=\textwidth]{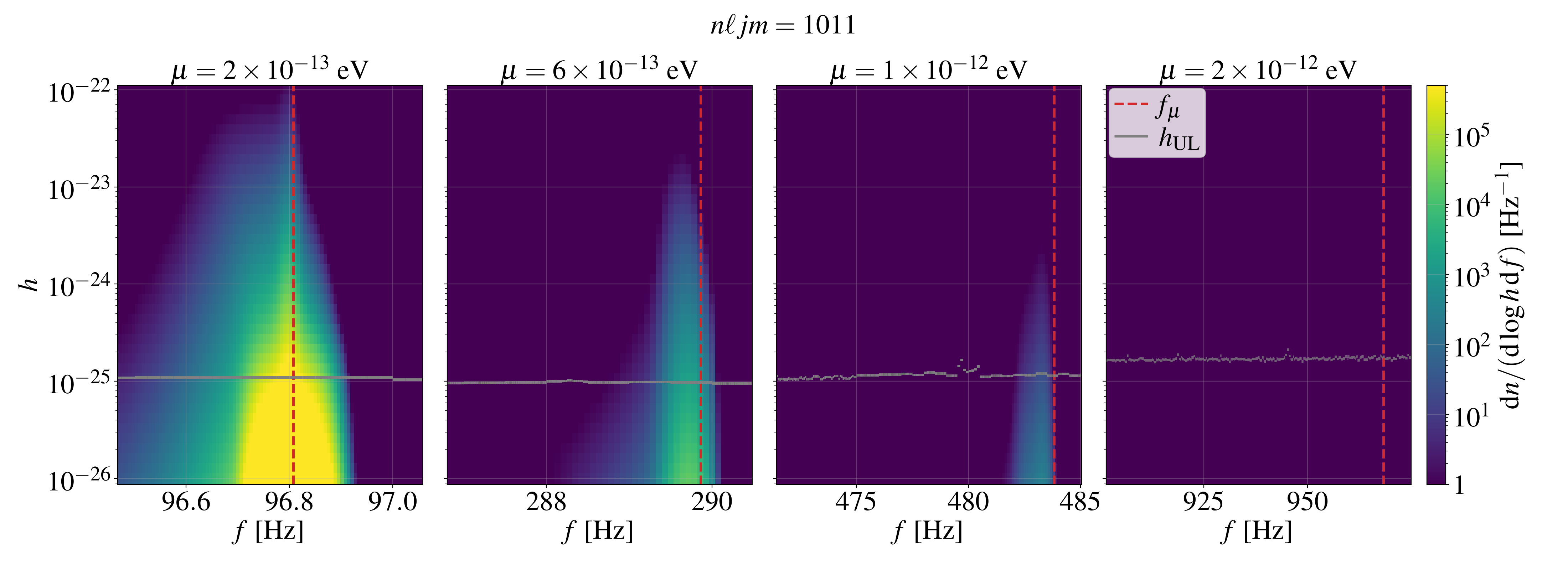}
    \includegraphics[width=\textwidth]{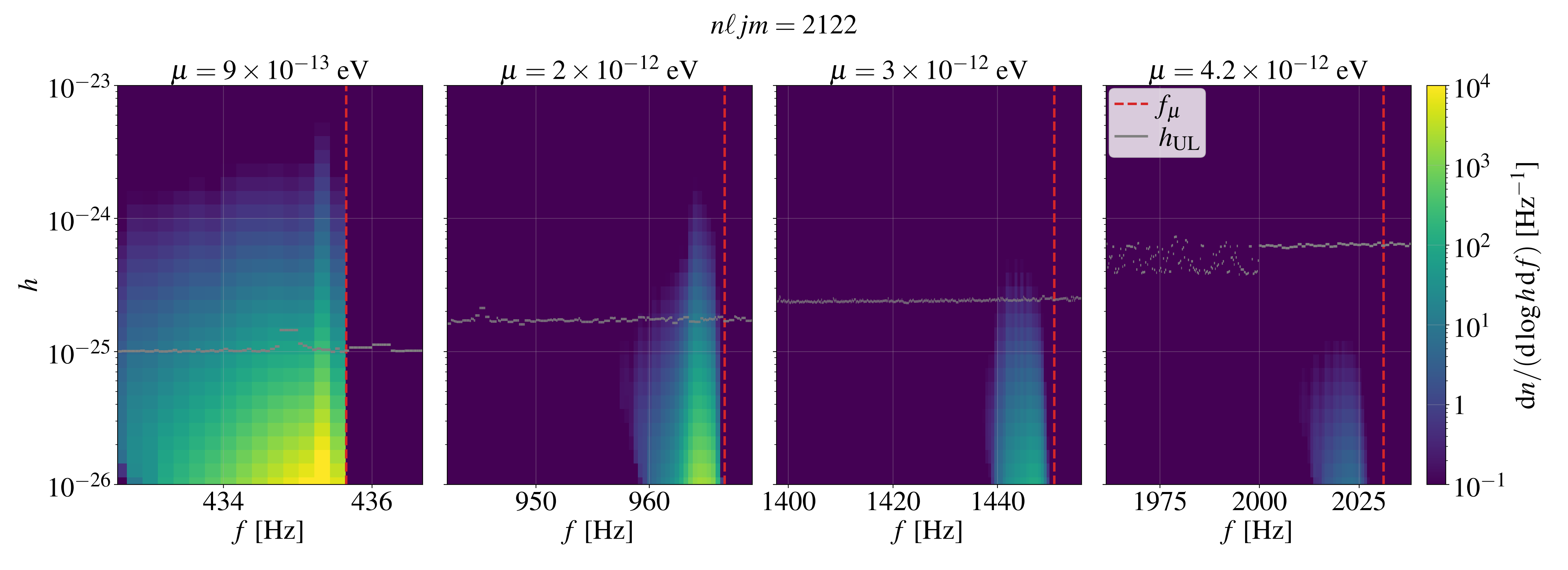}
    \caption{Same as Fig.~\ref{fig:strain_freq_dist}, but for the Default BBH, GWTC-5.0 black hole population (see Tab.~\ref{tab:bh_pop_parameters} and App.~\ref{app:BBH_mergers}) instead of the Salpeter black hole population with $\chi_{\rm max} = 1$ shown in the main text. The vertical red dashed line denotes the bare frequency $f_\mu = \mu/\pi$, while the horizontal gray segments indicate the strongest strain upper limit in each frequency bin. At fixed boson mass, the frequency spread arises from both Doppler broadening and gravitational corrections to the boson's energy.  The BBH population extends to heavier black holes, giving a larger frequency spread in the expected signals. The distributions in the bottom row were obtained with a lower frequency resolution (with mild effect on the total number of events obtained upon integration).}
    \label{fig:strain_freq_dist_lvk}
\end{figure}

In Fig.~\ref{fig:strain_freq_dist}, we presented event density distributions as a function of strain $h$ and frequency $f$ [see Eq.~\eqref{eq:dfdhdf_disk_2_SSB}] for signals from a Salpeter black hole population with $\chi_{\rm max} = 1$. Here, we illustrate how an LVK-informed choice for the black hole population alters these density distributions. Fig.~\ref{fig:strain_freq_dist_lvk} shows the 2d distributions for the Default BBH, GWTC-5.0 black hole population (see Tab.~\ref{tab:bh_pop_parameters}) from the first two superradiant levels, each for the same four vector boson masses as in Fig.~\ref{fig:strain_freq_dist}. The 2122 distributions include depletion by self-gravity; kinetic mixing is not included. The Default BBH population extends to heavier black holes (see Fig.~\ref{fig:default_bbh_mass_spin}), which at fixed boson mass form larger-$\alpha$ clouds. Compared to Fig.~\ref{fig:strain_freq_dist}, this gives a larger frequency spread in the expected signals, extending to lower frequencies. On the other hand, the lower fraction of highly spinning black holes in Default BBH slightly penalizes the larger masses compared to the Salpeter population with $\chi_{\rm max}=1$ shown in Fig.~\ref{fig:strain_freq_dist}.

\begin{figure}[t!]
    \centering
    \includegraphics[width=\textwidth]{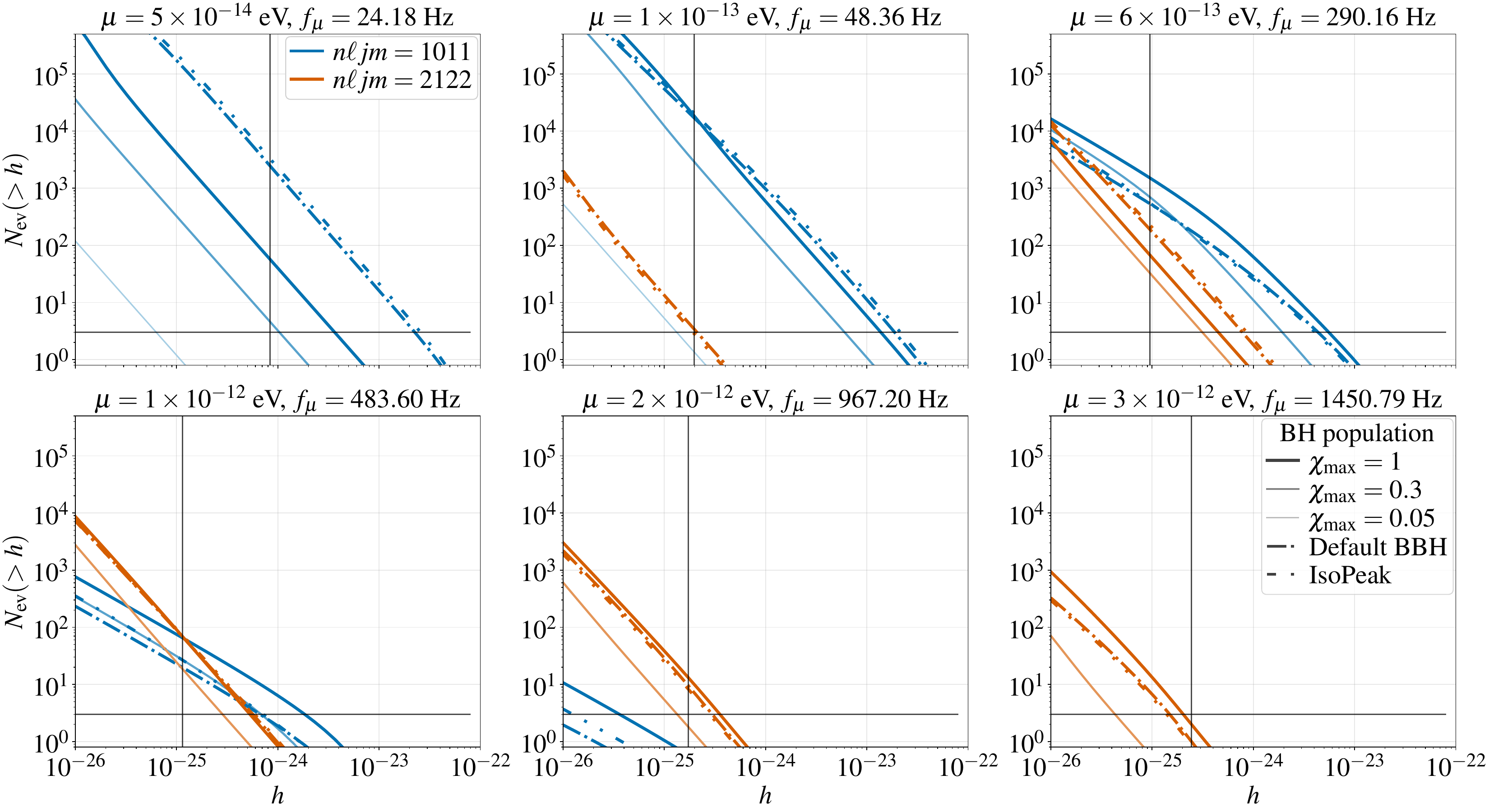}
    \caption{Same as Fig.~\ref{fig:strain_dist_bhtypes}, but for different sets of black hole populations, including the GWTC-5.0 Isolated Peak distribution, which includes two subpopulations with different mass and spin distributions---see App.~\ref{app:BBH_mergers}. The two populations from LVK mergers give very similar predictions and we therefore include only one of them in the main results (Default BBH, labeled GWTC-5.0 in the figures of Sec.~\ref{sec:results}). Vertical gray lines denote the strongest existing $95\%$ CL strain upper limit at each bare frequency~\cite{Steltner:2023cfk, McGloughlin:2025eso, KAGRA:2022dwb, LIGOScientific:2026plm}, and horizontal gray lines at $N_{\rm ev}=3$ the threshold for observing at least one signal with $95\%$ probability.}
    \label{fig:strain_dist_bhtypes_wIsoPeak}
\end{figure}

The effect of the black hole population on the number of events at a fixed boson mass is more readily observable in the 1d distribution as a function of strain. In Fig.~\ref{fig:strain_dist_bhtypes_wIsoPeak}, we show the cumulative event density distribution above a given strain $h$ [see Eq.~\eqref{eq:dfdhdf_disk_nof_SSB}] for the first (blue) and second (orange) superradiant levels, for different black hole populations. The equivalent figure in the main text, Fig.~\ref{fig:strain_dist_bhtypes}, shows the cumulative distribution for Salpeter black hole populations with $\chi_{\rm max} = \{ 1, 0.5, 0.1\}$. In Fig.~\ref{fig:strain_dist_bhtypes_wIsoPeak}, we consider black hole populations with maximum spins as low as 0.05. We also show the cumulative event distributions for the GWTC-5.0 Default BBH and Isolated Peak populations (see App.~\ref{app:BBH_mergers}). As in Fig.~\ref{fig:strain_dist_bhtypes}, lowering the maximum spin decreases the number of events at all boson masses, while the heavier black holes of the GWTC-5.0 populations produce more signals at the smallest boson masses. We point out that the two cumulative distributions for the GWTC-5.0 black hole populations exhibit very similar behavior; we therefore only include the Default BBH population in the main text discussions (in the main text, we refer to this population as GWTC-5.0 for brevity). We also highlight that even for maximum spins as low as 0.3, the 2122 level still produces signals above current sensitivity at $\mu \sim 10^{-12}$~eV.

\begin{figure}[t!]
    \centering
    \includegraphics[width=\textwidth]{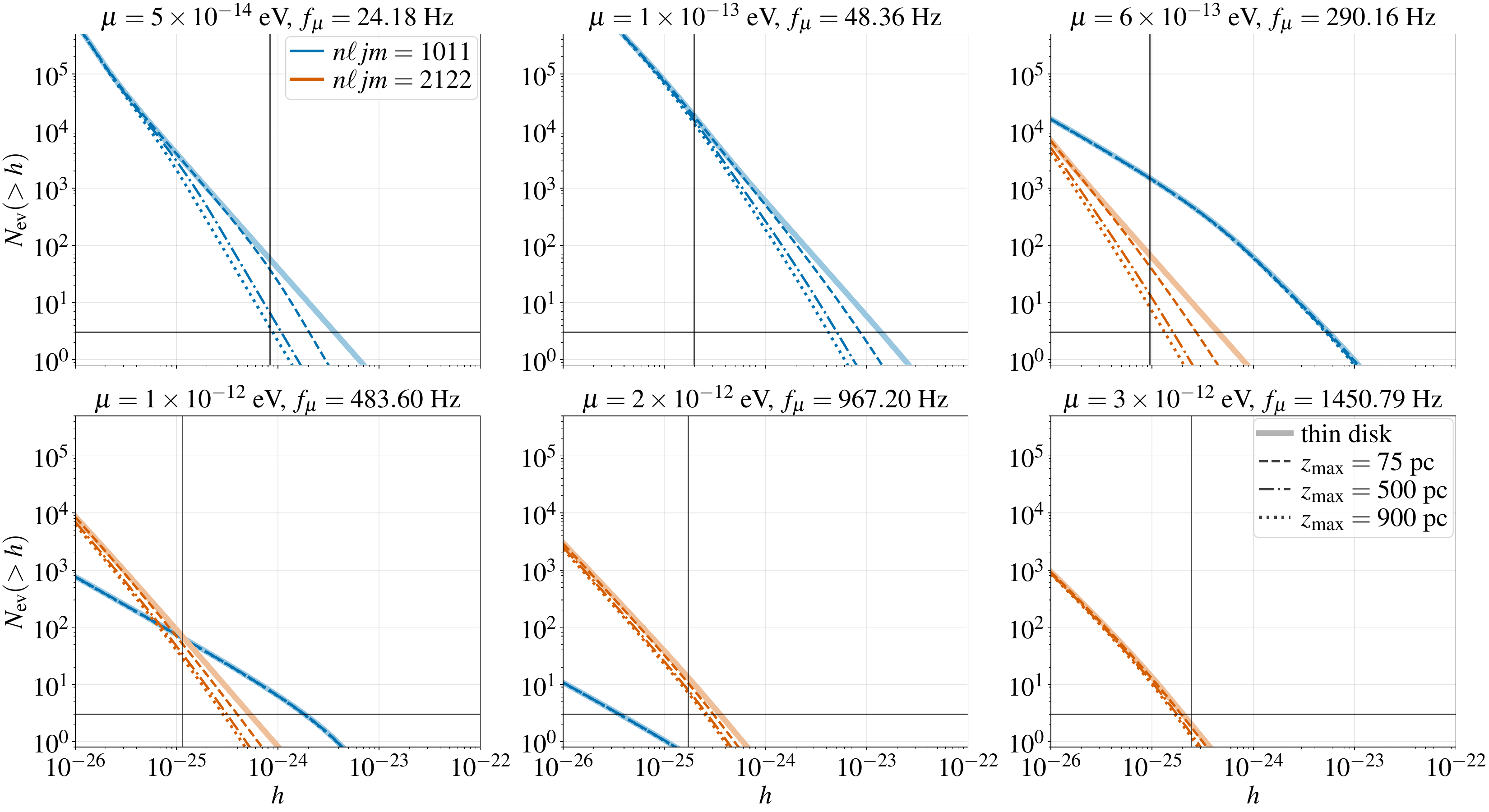}
    \caption{Cumulative density distribution as a function of strain for events from a Salpeter black hole population with $\chi_{\rm max} = 1$. Here we include a finite thickness for the Galactic disk for the population of black holes used, for three different half-height values of $z_{\rm max}$, as labeled. A finite disk thickness places the nearby sources farther away, which lowers the event count mainly at the low-mass (small-$\alpha$) end of each level. Vertical gray lines denote the strongest existing $95\%$ CL strain upper limit at each bare frequency~\cite{Steltner:2023cfk, McGloughlin:2025eso, KAGRA:2022dwb, LIGOScientific:2026plm}, and horizontal gray lines at $N_{\rm ev}=3$ the threshold for observing at least one signal with $95\%$ probability.}
    \label{fig:strain_dist_disk_thickness}
\end{figure}

We can also see how the cumulative distribution is affected by the spatial distribution of the black hole population. Recall that the main text results use the thin-disk approximation in describing the Galactic disk [see Eq.~\eqref{eq:spatial_disk}]. This leads to the simplified 2d event density distribution given in Eq.~\eqref{eq:dfdhdf_disk_2_SSB}. The more general 2d distribution for a population of black holes in a Galactic disk with half-height $z_{\rm max}$ is given in Eq.~\eqref{eq:dfdhdf_disk_SSB}. In Fig.~\ref{fig:strain_dist_disk_thickness}, we present the cumulative distributions for the number of events from the Salpeter black hole population with $\chi_{\rm max} = 1$ (also shown in Fig.~\ref{fig:strain_dist_bhtypes} by the darkest curve in each panel), but including a finite thickness for the Galactic disk. We illustrate the effect of finite thickness in the spatial distribution for three different half-height values of $z_{\rm max} = \{ 75, 500, 900 \} $ pc; these choices are representative values for the stellar disk, and estimates for stellar remnants without natal kicks and black holes with kicks from Ref.~\cite{Sweeney:2022fxx}. The finite disk thickness can have a non-negligible impact on the number of expected events when the bulk of the signals is dominated by small-$\alpha$ systems, at the lower end of the mass range covered by each level. In this case, only the closest signals are detectable. A finite disk thickness increases the average distance, therefore lowering the number of signals above threshold. Including heavier black holes lowers the value of boson mass at which thickness becomes important. In practice, for this black hole population, the range of excluded masses (see Fig.~\ref{fig:proj_eps}) does not change: the lower edge around $5\times 10^{-14}$ eV is set by the 1011 level and even the largest thickness shown here still gives more than 3 events, as shown in the top left panel. The lower edge of the region covered by the 2122 signals would be affected at around $6\times 10^{-13}$ eV, but this value sits well within the region excluded by the 1011 signals. The upper mass edge (larger-$\alpha$ systems) is less affected by the change in spatial distribution. We expect the finite disk thickness to have a slightly stronger impact for black hole populations with low maximum natal spin, which can only access smaller gravitational couplings and therefore produce weaker signals.

\begin{figure}[t!]
    \centering
    \includegraphics[width=
    \textwidth]{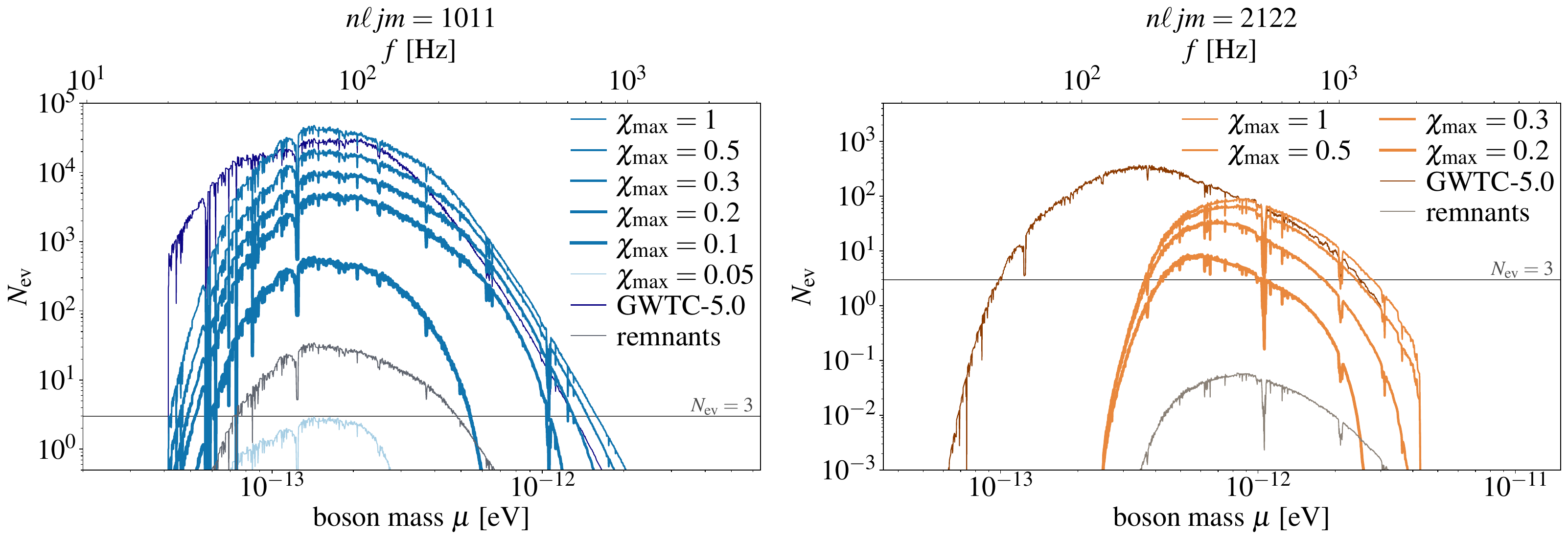}
    \caption{Same as Fig.~\ref{fig:proj_Nev}, but showing more black hole population choices. Expected number of continuous wave signals vs.\ boson mass for the $m=1$ (left panel) and $m=2$ (right panel) levels, for signals from various black hole populations. We show results for various Salpeter distributions with maximum spin $\chi_{\rm max}$ indicated in the legend. Results for the $m=2$ level of the $\chi_{\rm max}=0.05$ and 0.1 distributions are not shown, as they produce far fewer than $10^{-3}$ events. The results for the Default BBH GWTC-5.0 population are shown in darker shades. The gray curves correspond to a toy merger-remnant population of $4\times10^4$ black holes (see text). The gray horizontal line indicates the threshold $N_{\rm ev}=3$ corresponding to the Poisson-statistic limit of observing at least one continuous wave signal with $95\%$ probability.}
    \label{fig:proj_Nev_more}
\end{figure}

Finally, the expected number of events as a function of vector boson mass is shown in Fig.~\ref{fig:proj_Nev_more} for more choices of black hole populations, including the Default BBH, GWTC-5.0 population as well as the guaranteed population of black holes from merger events. We treat the remnant population as a toy model of $4\times 10^4$ black holes with a Salpeter mass distribution in the range $[5,20] \ M_\odot$ and flat spin distribution between $[0.6,0.8]$ (see the discussion in Sec.~\ref{subsec:BHpopulation}). The left panel shows that for black hole populations with maximum spin as low as 0.05, the 1011 signals peak just below the $N_{\rm ev}=3$ threshold, making these populations accessible with modest improvements in sensitivity. The right panel shows that the 2122 level contributes above the $N_{\rm ev}=3$ threshold only for $\chi_{\rm max}\gtrsim 0.2$. The merger remnant population, despite containing only $\sim 4\times10^4$ black holes, produces up to $\sim 30$ events from the 1011 level between $\sim 7.5\times10^{-14}$ and $5\times10^{-13}$~eV.

In summary, the excluded mass range presented in the main text, and in particular in Fig.~\ref{fig:proj_eps}, is fairly robust to the black hole population choices and the thin-disk approximation. The expected number of events depends most strongly on the natal spin distribution, which is also among the least well constrained black hole properties. Even so, populations with maximum spins as low as $\chi_{\max}=0.1$ still produce enough detectable signals from the 1011 level to exclude a range of vector masses; the exclusion disappears only for $\chi_{\max}\simeq0.05$.

\clearpage
\bibliography{bib}

\end{document}